\documentclass[a4paper,11pt]{article}
\pdfoutput=1 

\usepackage{jheppub} 

\usepackage{amstext,amsbsy,amscd,bbm,epsfig,lscape,color}
\usepackage[T1]{fontenc} 
\usepackage[english]{babel}
\usepackage{graphicx}			    	
\usepackage{slashed}
\usepackage{caption}
\usepackage{amsmath}
\usepackage{amsthm}
\usepackage{amsfonts}
\usepackage{amssymb}
\usepackage{mathtools}
\usepackage{hyperref}
\usepackage{tikz}
\usepackage{subfig}
\newcommand{\diagramPanel}[1]{%
  \includegraphics[page=#1,trim=48bp 48bp 48bp 48bp]{plots/diagrams.pdf}\space}
\usepackage{placeins}
\usepackage{verbatim}
\usepackage[OT2,OT1]{fontenc}
\newcommand\cyr{%
\renewcommand\rmdefault{wncyr}%
\renewcommand\sfdefault{wncyss}%
\renewcommand\encodingdefault{OT2}%
\normalfont
\selectfont}
\DeclareMathAlphabet\mathbfcal{OMS}{cmsy}{b}{n}
\DeclareTextFontCommand{\textcyr}{\cyr}

\newcommand{\bgamma}{{\boldsymbol \gamma}}
\newcommand{\bdelta}{{\boldsymbol \delta}}
\newcommand{\brho}{{\boldsymbol \rho}}
\newcommand{\bsigma}{{\boldsymbol \sigma}}

\newcommand{\bSigma}{{\boldsymbol \Sigma}}

\usetikzlibrary{shapes.misc}
\tikzset{cross/.style={cross out, draw=black, minimum size=2*(#1-\pgflinewidth), inner sep=0pt, outer sep=0pt},
	cross/.default={5pt}}

\newcommand{\ba}{\begin{array}}
\newcommand{\ea}{\end{array}}

\newcommand{\req}[1]{Eq.~\eqref{#1}}
\newcommand{\res}[1]{Section~\ref{#1}}

\newcommand{\Dslash}{\relax{\kern+.25em / \kern-.70em D}}

\newcommand{\Real}{\relax{\mathsf{\Gamma\kern-.35em R}}}
\newcommand{\Int}{\relax{\mathsf{Z\kern-.40em Z}}}

\newcommand{\half}{{\scriptstyle{{1\over 2}}}}

\newcommand{\ihalf}{{\scriptstyle{{i\over 2}}}}

\newcommand{\MSbar}{{\overline{\rm MS}}}

\newcommand{\gbar}{\kern1pt\overline{\kern-1pt g\kern-0pt}\kern1pt}
\newcommand{\mbar}{\kern2pt\overline{\kern-1pt m\kern-1pt}\kern1pt}
\newcommand{\obar}[1]{\kern3pt\overline{\kern-2pt #1\kern-0pt}\kern1pt}
\newcommand{\gren}{g_{\rm R}}

\newcommand{\abar}{\kern1pt\overline{\kern-1pt a\kern-0.5pt}\kern1pt}

\newcommand{\cN}{{\cal N}}
\newcommand{\cO}{{\cal O}}

\newcommand{\cQ}{{\cal Q}}

\newcommand{\cX}{{\cal X}}

\newcommand{\cZ}{{\cal Z}}

\newcommand{\vy}{\mathbf{y}}
\newcommand{\vz}{\mathbf{z}}

\title{Renormalisation of $\Delta F = 2$ operators in the chirally rotated Schr\"odinger functional: a one-loop analysis}

\author[a]{Mattia Dalla Brida,}
\author[b]{Augusto Mellini,}
\author[b]{Mauro Papinutto,}
\author[c]{Francesco Scardino,}
\author[d,e]{and Pol Vilaseca}

\affiliation[a]{Dipartimento di Fisica, Universit\`a di Milano-Bicocca, and
INFN, Sezione di Milano-Bicocca, Piazza della Scienza 3, I-20126 Milano, Italy}
\affiliation[b]{Dipartimento di Fisica, Università di Roma “La Sapienza", and INFN, Sezione di
Roma,\\Piazzale Aldo Moro 2, I-00185 Roma, Italy}
\affiliation[c]{Department of Physics, School of Mathematics and Natural Sciences, Bergische Universit\"at Wuppertal, Gau\ss stra\ss e 20, 42119 Wuppertal, Germany}
\affiliation[d]{King, Xbox Game Studios, 08018 Barcelona, Spain}
\affiliation[e]{INFN, Sezione di Roma, Piazzale Aldo Moro 2, I-00185 Roma, Italy}

\emailAdd{mattia.dallabrida@unimib.it}
\emailAdd{mauro.papinutto@roma1.infn.it}
\emailAdd{scardino@uni-wuppertal.de}
\emailAdd{pol.vilaseca.mainar@gmail.com}

\abstract{We study at one loop in perturbation theory the renormalisation of the complete basis of parity-odd $\Delta F=2$ four-quark operators with Wilson fermions in the chirally rotated Schr\"odinger functional ($\chi$SF). In this setup renormalisation conditions can be imposed on three-point functions, and automatic $O(a)$ improvement removes bulk $O(a)$ effects, making $\chi$SF schemes well suited for a non-perturbative determination of the operators' running up to high energies. We compute the tree-level continuum limits and the one-loop finite parts of the four-fermion, boundary-to-boundary and boundary-to-bulk correlation functions entering a broad family of $\chi$SF renormalisation conditions, at two values of the spatial twist. From the tabulated results one can construct the one-loop renormalisation matrices of any scheme in this family and, through the matching to a reference scheme, the corresponding next-to-leading-order (NLO) anomalous dimensions. We illustrate the procedure for one scheme, for which we give the NLO anomalous dimensions with $N_f=3$ and the one-loop cutoff effects of its step-scaling functions. The code used in this work is publicly available and can be used to generate the correlators for other kinematical choices.}

\begin{document}
\addtocontents{toc}{\protect\enlargethispage{4\baselineskip}}
	
	\definecolor{c969696}{RGB}{150,150,150}
	\maketitle	
	\flushbottom

\section{Introduction}

Four-quark operators with $\Delta F=2$ describe the mixing of neutral
mesons ($K^0$--$\bar K^0$, $D^0$--$\bar D^0$ and
$B^0_{d,s}$--$\bar B^0_{d,s}$) in the low-energy effective weak
Hamiltonian. In the Standard Model (SM) only one operator contributes, and
its matrix elements enter, for instance, indirect CP violation in the kaon
sector and the $B$-meson mass differences. In beyond-the-SM (BSM) models
the complete basis of five operators arises. Short-distance physics,
including possible new interactions, is encoded in Wilson coefficients
computed perturbatively at high energies, typically in the $\MSbar$
scheme~\cite{Buchalla:1995vs}. Long-distance QCD effects are contained in the hadronic matrix elements of these operators, which are intrinsically non-perturbative. Lattice QCD provides the framework to determine them from first principles, with systematically improvable uncertainties~\cite{FlavourLatticeAveragingGroupFLAG:2024oxs}.

To combine the two, the matrix elements must be renormalised and evolved
to the scale and scheme of the Wilson coefficients. On the lattice, the
bare matrix elements are renormalised non-perturbatively at hadronic
scales in an intermediate scheme that can be defined at finite lattice
spacing. Ideally, the renormalisation group (RG) running in this scheme is
then computed non-perturbatively up to very high energies, for instance by
finite-volume step scaling. There the conversion to $\MSbar$ and to
renormalisation group invariant (RGI) operators can be done where
perturbation theory is fully under control, and its reliability can be
studied systematically~\cite{DallaBrida:2016uha,DallaBrida:2018rfy,Campos:2018ahf,Plasencia:2021eon,Dimopoulos:2018zef}.

With Wilson fermions this programme is complicated for the parity-even
operators $Q_k^\pm$. The explicit breaking of chiral symmetry makes them
mix with operators of different chirality through finite subtraction
coefficients (see Sec.~\ref{sec:4qop}). Lattice regularisations that
preserve chiral symmetry, such as overlap or domain-wall fermions, avoid
these subtractions~\cite{Boyle:2017skn}. Their cost, however, makes it
impractical to reach very high energies, even with step scaling~\cite{Arthur:2011cn}.
With Wilson fermions one can instead use the parity-odd operators
$\cQ_k^\pm$, which renormalise without subtractions~\cite{Donini:1999sf}
and, in twisted-mass setups, give access to the physical $\Delta F=2$
matrix elements~\cite{Frezzotti:2000nk,Pena:2004gb,Frezzotti:2004wz}.
Finite-volume Schr\"odinger functional (SF) schemes allow their running to
be followed up to high energies~\cite{Dimopoulos:2018zef}. In the standard
SF, however, correlation functions of parity-odd operators with two
boundary sources vanish. Renormalisation conditions then require
four-point functions with an additional spectator
quark~\cite{Palombi:2005zd}, whose Monte Carlo estimates tend to be noisy. 
Moreover, the $O(a)$ improvement of four-quark operators with Wilson fermions 
involves a large number of counterterms. Since their coefficients are not 
known in practice, the continuum extrapolations are affected by linear cutoff
effects.

The chirally rotated SF ($\chi$SF)~\cite{Sint:2010eh,b2016chiral} removes
both difficulties. With chirally rotated boundary conditions, parity-odd
four-quark operators have non-vanishing correlation functions with only two
boundary sources. Renormalisation conditions can therefore be imposed on
three-point functions, which are expected to be less noisy. In addition,
once the bare mass and the boundary coefficient $z_f$ are tuned, bulk
$O(a)$ effects are absent by automatic $O(a)$ improvement. Only the usual
$O(a)$ boundary effects of the SF remain, and they are removed by boundary
counterterms, as in the standard SF. 

In this paper we prepare the ground
for a fully non-perturbative computation of the renormalisation and RG
running of all $\Delta F=2$ four-quark operators by introducing appropriate
$\chi$SF renormalisation schemes. To connect them with $\MSbar$ schemes at
high energies and with RGI operators, the scheme matching factors must
still be computed perturbatively~\cite{Ppp2018}. We compute the required
correlation functions at one loop and present their continuum finite
parts. These provide the numerical building blocks for the matching
factors and the next-to-leading-order (NLO) anomalous dimensions in the
$\chi$SF schemes described below. In the continuum limit, a unitary setup
with $\chi$SF boundary conditions for all quarks and a mixed setup with SF
sea quarks and $\chi$SF valence quarks, as used for instance in
refs.~\cite{Plasencia:2021eon,CamposPlasencia:2023tensor}, define the same
renormalisation schemes. The matching coefficients and NLO anomalous
dimensions derived here therefore apply to both. Since at one loop the
correlators contain no closed fermion loops, the two setups coincide also at
finite lattice spacing, so that the one-loop cutoff effects are the same as
well. The number of
sea flavours enters only through the $\beta$-function
coefficients, the conversion between the coupling schemes and the
reference anomalous dimensions.

Our main aim is to make these correlator inputs available so that readers can construct and compare their own renormalisation schemes. The individual correlators and their tree-level limits can be recombined within the reported operator and flavour conventions and for the selected kinematical parameters. Each choice of normalisation and renormalisation conditions must have a non-singular tree-level limit. Admissible changes of scheme can then be implemented algebraically from the tabulated results. For other choices of the kinematical parameters, the correlators can be generated with the code used in this work, which we make publicly available on \href{https://github.com/Zhao911/ChiSF_wilson_4F}{GitHub}.

The structure of the paper is as follows. In \res{sec:4qop} we provide a short review of the renormalisation properties of the
complete basis of $\Delta F=2$ four-quark operators. Section~\ref{sec:ChiSFsetup} introduces the $\chi$SF correlators. In Sec.~\ref{sec:admchisf} we explain how their one-loop coefficients determine NLO anomalous dimensions, and in Sec.~\ref{sec:lattice} we introduce the lattice setup and define the renormalisation schemes. Section~\ref{sec:PTexp_corr} develops the perturbative expansion and the continuum fits. The numerical finite parts and tree-level limits are collected in Tables~\ref{tab:rrr} and~\ref{tab:bilinear_results}. Section~\ref{sec:correlator_results} discusses the extrapolations, with the complete set of plots in Appendix~\ref{app:correlator_plots}. Section~\ref{sec:ssf_theory} outlines the theoretical step-scaling construction and how its one-loop cutoff effects can be removed. Section~\ref{sec:worked_scheme} works through the construction of one scheme, from the tabulated correlators to its NLO anomalous dimensions and the one-loop cutoff effects of its step-scaling functions. Appendix~\ref{app:tree_cubic} derives a cubic cutoff term in the free boundary correlator, Appendix~\ref{app:counterterm_inputs} gives the dependence of the results on the counterterm coefficients, and Appendix~\ref{app:worked_inputs} collects the matching inputs for the worked example. We conclude in Sec.~\ref{sec:conclusions}.

\section{Renormalisation of four-quark operators}
\label{sec:4qop}

The mixing under renormalisation of four-quark operators that do not require subtraction of lower-dimensional operators has been determined in full generality in~\cite{Donini:1999sf}. The absence of subtractions is guaranteed by using a formalism in which the operators are built from four different quark flavours. A complete set of Lorentz-invariant
operators is:
\begin{gather}
\label{eq:rel_ops}
\ba{l@{}l@{}l@{\hspace{20mm}}l@{}l@{}l}
Q_1^\pm &\,\,=\,\,& \cO^\pm_{\rm VV+AA}\,, \quad &\cQ_1^\pm &\,\,=\,\,& \cO^\pm_{\rm VA+AV}\,,\\[1.0ex]
Q_2^\pm &\,\,=\,\,& \cO^\pm_{\rm VV-AA}\,, \quad &\cQ_2^\pm &\,\,=\,\,& \cO^\pm_{\rm VA-AV}\,,\\[1.0ex]
Q_3^\pm &\,\,=\,\,& \cO^\pm_{\rm SS-PP}\,, \quad &\cQ_3^\pm &\,\,=\,\,& \cO^\pm_{\rm PS-SP}\,,\\[1.0ex] 
Q_4^\pm &\,\,=\,\,& \cO^\pm_{\rm SS+PP}\,, \quad &\cQ_4^\pm &\,\,=\,\,& \cO^\pm_{\rm PS+SP}\,,\\[1.0ex] 
Q_5^\pm &\,\,=\,\,& -2\cO^\pm_{\rm TT}\,,    \quad &\cQ_5^\pm &\,\,=\,\,& -2\cO^\pm_{\rm T\tilde{T}}\,,
\ea
\end{gather}
where
\begin{gather}
\label{eq:gen_4f}
\cO^\pm_{\Gamma_1\Gamma_2} = \frac{1}{2}\left[
(\bar\psi_1\Gamma_1\psi_2)(\bar\psi_3\Gamma_2\psi_4)\,\pm\,
(\bar\psi_1\Gamma_1\psi_4)(\bar\psi_3\Gamma_2\psi_2)
\right]\,,
\end{gather}
$\cO^\pm_{\Gamma_1\Gamma_2+\Gamma_3\Gamma_4}\equiv\cO^\pm_{\Gamma_1\Gamma_2}+\cO^\pm_{\Gamma_3\Gamma_4}$
(and analogously with a minus sign),
and the labelling ${\rm V}\to\gamma_\mu$, ${\rm A}\to\gamma_\mu\gamma_5$, ${\rm S}\to\mathbf{1}$,
${\rm P}\to\gamma_5$, ${\rm T}\to\sigma_{\mu\nu}$,
${\rm \tilde{T}}\to\widetilde\sigma_{\mu\nu}\equiv\half\varepsilon_{\mu\nu\rho\tau}\sigma_{\rho\tau}$ is adopted,
with $\sigma_{\mu\nu}=\ihalf [\gamma_\mu,\gamma_\nu]$ (Lorentz indices are summed over without any restriction).
We use Euclidean Dirac matrices with $\gamma_5=\gamma_0\gamma_1\gamma_2\gamma_3$
and $\varepsilon_{0123}=-1$, so that $\widetilde\sigma_{\mu\nu}=\gamma_5\sigma_{\mu\nu}$.
For an antisymmetric tensor the unrestricted sum counts each independent
pair twice. The operator-$5$ normalisation can equivalently be written as
\begin{align}
\mathcal Q_5^\pm
&=-4\sum_{\mu<\nu}\mathcal O^\pm_{\sigma_{\mu\nu}\widetilde\sigma_{\mu\nu}}
=+4\sum_{\mu<\nu}\mathcal O^\pm_{(i\sigma_{\mu\nu})(i\widetilde\sigma_{\mu\nu})}.
\label{eq:tensor_normalisation}
\end{align}
The second form uses anti-Hermitian tensor matrices. The two factors of
$i$ account for the opposite prefactor. The same identity applies to
$Q_5^\pm$ with $\widetilde\sigma$ replaced by $\sigma$.
In Eq.~(\ref{eq:gen_4f}) round parentheses indicate spin and colour scalars, and subscripts are flavour labels.
Note that operators $Q_k^\pm$ are parity-even, and $\cQ_k^\pm$ are parity-odd.

In the following we will assume a mass-independent renormalisation scheme.
Renormalised operators can be written as
\begin{gather}
\label{eq:ren_relativistic}
\begin{split}
\hat Q_k^\pm = Z_{kl}^{\pm}(\delta_{lm}+\Delta_{lm}^{\pm}) Q_m^\pm\,,
\qquad
\hat\cQ_k^\pm = \cZ_{kl}^{\pm}(\delta_{lm}+\mbox{\textcyr{D}}_{lm}^{\pm})\cQ_m^\pm\,,
\end{split}
\end{gather}
(summations over $l,m$ are implied), where the matrices $Z,\cZ$ are scale-dependent and reabsorb
logarithmic divergences, while $\Delta,\mbox{\textcyr{D}}$ are (possible) finite subtraction coefficients
that only depend on the bare coupling. They have the generic structure
\begin{gather}
\label{eq:ren_pattern}
Z=\left(\ba{ccccc}
Z_{11} & 0 & 0 & 0 & 0 \\
0 & Z_{22} & Z_{23} & 0 & 0 \\
0 & Z_{32} & Z_{33} & 0 & 0 \\
0 & 0 & 0 & Z_{44} & Z_{45} \\
0 & 0 & 0 & Z_{54} & Z_{55}
\ea\right)\,,\qquad
\Delta=\left(\ba{ccccc}
0 & \Delta_{12} & \Delta_{13} & \Delta_{14} & \Delta_{15} \\
\Delta_{21} & 0 & 0 & \Delta_{24} & \Delta_{25} \\
\Delta_{31} & 0 & 0 & \Delta_{34} & \Delta_{35} \\
\Delta_{41} & \Delta_{42} & \Delta_{43} & 0 & 0 \\
\Delta_{51} & \Delta_{52} & \Delta_{53} & 0 & 0
\ea\right)\,,
\end{gather}
and similarly in the parity-odd sector. If chiral symmetry is preserved by the regularisation,
both $\Delta$ and $\mbox{\textcyr{D}}$ vanish. The main result of~\cite{Donini:1999sf} is
that $\mbox{\textcyr{D}}=0$ even when a lattice regularisation that breaks chiral symmetry
explicitly through the Wilson term is employed, due to the presence of
residual discrete flavour symmetries.
In particular, the left-left operators $\cO_{\rm VA+AV}^\pm$ that mediate Standard Model-allowed transitions renormalise multiplicatively, while operators that appear as effective interactions in extensions of the
Standard Model do always mix. The use of twisted mass Wilson regularisations
leads to a setup in which the matrix elements of $\Delta F = 2$ four-quark operators between single particle states (e.g. $\bar K^0 -K^0$ matrix elements) can be computed in terms of operators that renormalise, in mass independent renormalisation schemes, with the same pattern as $\cQ_k^\pm$, $k=1,\ldots,5$~\cite{Frezzotti:2000nk,Pena:2004gb,Frezzotti:2004wz}.

\section{The \texorpdfstring{$\chi$SF}{chiSF} setup}

\label{sec:ChiSFsetup}
We start from the standard SF setup as described in~\cite{Sint:1993un,Luscher:1996sc}, to which the reader
is referred for a detailed account. We will work on a finite space-time volume with spatial extent $L$ and time extent $T$. 
In order to generalise to the $\chi$SF case, we introduce a fermion flavour doublet $\psi = \begin{pmatrix}  \psi_u \\ \psi_d \end{pmatrix}$. When more flavours are needed, this doublet is replicated in the valence sector, and we call the copies replicas. The labels $u$ and $d$ specify the chiral boundary-condition type of a field, while the numbered indices label distinct replicas. Repeated $u$ or $d$ labels therefore do not denote the same valence field and introduce no same-flavour Wick contractions~\cite{b2016chiral}. In the standard SF setup, the fields satisfy periodic boundary conditions in space:
\begin{equation}
 \psi(x+L\hat{\bf k})=\psi(x),\qquad \bar\psi(x+L\hat{\bf k})=\bar\psi(x), \qquad k=1,2,3,
\end{equation}
while in time:
  \begin{align}
	{\renewcommand{\arraystretch}{1.2}%
\begin{array}{@{}l@{\quad}l@{}}
     P_+\psi(x)\vert_{x_0=0} =0
     & \quad P_-\psi(x)\vert_{x_0=T} =0\\
   \bar \psi(x)P_-\vert_{x_0=0} = 0   
    & \quad \bar \psi(x)P_+\vert_{x_0=T} = 0
 \end{array}}
 \qquad
 P_\pm \equiv \frac12(1\pm \gamma_0)\,.
 \label{eq:boundary_conditions}
\end{align}

Following~\cite{Sint:2010eh}, the $\chi$SF setup is defined by imposing on $\psi$ the following boundary conditions in the time direction:
  \begin{align}
  {\renewcommand{\arraystretch}{1.2}%
	\begin{array}{@{}l@{\quad}l@{}}
     \tilde{Q}_+\psi(x)\vert_{x_0=0} =0
     & \quad \tilde{Q}_-\psi(x)\vert_{x_0=T} =0\\
   \bar \psi(x)\tilde{Q}_+\vert_{x_0=0} = 0   
    & \quad \bar \psi(x)\tilde{Q}_-\vert_{x_0=T} = 0
 \end{array}}
 \qquad
 \tilde{Q}_\pm \equiv \frac12(1\pm i\gamma_0\gamma_5\tau^3)\,,
 \label{eq:boundary_conditions_cont}
\end{align}
(where $\tau^{i}$ are the Pauli matrices) and periodic ones in space. 
The $\chi$SF boundary conditions can be derived from the standard SF boundary conditions by applying a non-anomalous chiral flavour rotation on the fermion doublet as follows:
  \begin{equation}
{\renewcommand{\arraystretch}{1.2}%
\begin{array}{@{}l@{}}
  \psi^{\rm SF}= R(\pi/2)\psi^{\chi\rm SF}\\
  \bar\psi^{\rm SF}= \bar\psi^{\chi\rm SF} R(\pi/2)\end{array}}
  \qquad\qquad
  R(\alpha)=
\exp\left(i\dfrac{\alpha}{2}\gamma_5\tau^3\right).
\label{eq:rotation}
\end{equation}
Since the rotation $R(\alpha)$ is an exact symmetry of the massless continuum
action, both standard and chirally rotated setups are equivalent in the continuum.
A dictionary relating correlation functions in both setups can be established through the mapping
\begin{equation}
 \langle\mathcal{O}[\psi,\overline{\psi}]\rangle_{\chi\textrm{\small SF}}=
 \langle\mathcal{O}[R(-\pi/2)\psi,\overline{\psi}R(-\pi/2)]\rangle_{\textrm{\small SF}}.
\label{eq:corr_rel}
\end{equation}
Once the theory is implemented on the lattice with Wilson fermions, the above relations hold among renormalised 
correlation functions up to cutoff effects.

The boundary conditions in Eq.~\eqref{eq:boundary_conditions_cont} are invariant under the rotated version of 
parity\footnote{$P_{5}:\psi(x)\rightarrow i\gamma_{0}\gamma_{5}\tau^{3}\psi(\widetilde{x}),\quad 
P_{5}:\overline{\psi}(x)\rightarrow -\overline{\psi}(\widetilde{x})i\gamma_{0}\gamma_{5}\tau^{3},\quad
\widetilde{x}=(x_{0},-{\bf x})$} 
$P_{5}$,
i.e. $[\widetilde{Q}_{\pm},\gamma_{0}\gamma_{5}\tau^{3}]=0$.
This is particularly useful when discretising the space-time volume (with lattice spacing $a$). The $P_{5}$ transformation can in fact be used to distinguish between $P_{5}$-even and $P_{5}$-odd correlation functions and invoke the mechanism
of automatic $O(a)$ improvement~\cite{Sint:2010eh}: on the lattice, all bulk $O(a)$ discretisation effects are absent from $P_{5}$-even correlation functions, while these are contained in the $P_{5}$-odd observables which are thus pure lattice artefacts.
%


In the following we define a set of standard SF correlation functions of the $\Delta F = 2$, four-fermion parity-even (PE) operators relevant to 
neutral-meson mixing. These are connected to $\chi$SF correlation functions of parity-odd (PO) four-fermion operators
by rotating the fields according to Eq.~\eqref{eq:corr_rel}.
We start by defining two types of three-point correlation functions in the standard SF,
with distinct valence flavours indicated by the numbered indices:
\begin{equation}
F_{i}^{\pm}(x_{0})=\langle O_{5}^{'21}Q_{i}^{\pm,1234}(x_{0})O_{5}^{43} \rangle,\qquad
K_{i}^{\pm}(x_{0})={1\over3}\sum_{k=1}^{3}\langle O_{k}^{'21}Q_{i}^{\pm,1234}(x_{0})O_{k}^{43} \rangle,
\label{eq:SF_4f_corrs}
\end{equation}
where $i\in[1,5]$ labels the basis of PE operators in Eq.~\eqref{eq:rel_ops} and where
$O_{5}$, $O'_{5}$, $O_{k}$ and $O'_{k}$ are standard SF boundary fermion bilinears:
\begin{align}
O^{\alpha\beta}_5 &= \int {\rm d}^3\vy {\rm d}^3\vz\ \bar\psi_\alpha(0_+,\vy)P_+\gamma_5\psi_\beta(0_+,\vz)\,,\\
O'^{\alpha\beta}_5 &= \int {\rm d}^3\vy {\rm d}^3\vz\ \bar\psi_\alpha(T_-,\vy)P_-\gamma_5\psi_\beta(T_-,\vz)\,,\\
O^{\alpha\beta}_k &= \int {\rm d}^3\vy {\rm d}^3\vz\ \bar\psi_\alpha(0_+,\vy)P_+\gamma_k\psi_\beta(0_+,\vz)\,,\\
O'^{\alpha\beta}_k &= \int {\rm d}^3\vy {\rm d}^3\vz\ \bar\psi_\alpha(T_-,\vy)P_-\gamma_k\psi_\beta(T_-,\vz)\,,
\end{align}
where $\alpha,\beta$ are flavour indices and the time arguments $0_+$ and $T_-$ indicate that the fields are 
located infinitesimally away from the boundaries at $x_0 = 0,\, T$~\footnote{Notice that $\gamma_5$ and $\gamma_k$ 
are spin matrices that anticommute with $\gamma_0$, so that the boundary bilinears do not vanish.}.
Throughout this work we assign the chiral types $(u,u,u,d)$ to the ordered
valence flavours $(1,2,3,4)$. In particular, the upper source has types $uu$
and the lower source has types $du$. With $R_u(\pi/2)=(1+i\gamma_5)/\sqrt{2}$
and $R_d(\pi/2)=(1-i\gamma_5)/\sqrt{2}$, Eq.~\eqref{eq:rotation} acts on a
bilinear as $\bar\psi_a\Gamma\psi_b\mapsto
\bar\psi_a R_a(\pi/2)\Gamma R_b(\pi/2)\psi_b$. Applied to the basis
in Eq.~\eqref{eq:rel_ops}, this gives
\begin{align}
Q_{1}^{\pm,uuud}&\longmapsto -i\mathcal{Q}_{1}^{\pm,uuud},&
Q_{2}^{\pm,uuud}&\longmapsto -i\mathcal{Q}_{2}^{\mp,uuud},\nonumber\\
Q_{3}^{\pm,uuud}&\longmapsto +i\mathcal{Q}_{3}^{\mp,uuud},&
Q_{4}^{\pm,uuud}&\longmapsto +i\mathcal{Q}_{4}^{\pm,uuud},\nonumber\\
Q_{5}^{\pm,uuud}&\longmapsto +i\mathcal{Q}_{5}^{\pm,uuud}.&&
\label{eq:uuud_rotation}
\end{align}
The label $\pm$ in Eq.~\eqref{eq:gen_4f}, which gives the symmetry of the
operator under the exchange $\psi_2\leftrightarrow\psi_4$, is reversed for
$Q_2$ and $Q_3$ because, under the rotation, the direct and exchange terms
of Eq.~\eqref{eq:gen_4f} acquire opposite phases ($\mp i$ for $Q_2$,
$\pm i$ for $Q_3$), while for $Q_1$, $Q_4$ and $Q_5$ they acquire the same
phase. No phase is absorbed
into the definition of the parity-odd operators.

Using the chirally rotated boundary sources, we define the four-fermion
correlation functions in the $\chi$SF by
\begin{equation}
{\mathcal G}_{i}^{\pm}(x_{0})=\langle \mathcal{O}_{5}^{'uu}\mathcal{Q}_{i}^{\pm,uuud}(x_{0})\mathcal{O}_{5}^{du} \rangle,\qquad
{\mathcal L}_{i}^{\pm}(x_{0})={1\over3}\sum_{k=1}^{3}\langle \mathcal{O}_{k}^{'uu}\mathcal{Q}_{i}^{\pm,uuud}(x_{0})\mathcal{O}_{k}^{du} \rangle.
\label{eq:XSF_4f_corrs}
\end{equation}
Here $\mathcal{O}_{5}^{\alpha\beta}$, $\mathcal{O}_{5}^{'\alpha\beta}$, $\mathcal{O}_{k}^{\alpha\beta}$ and $\mathcal{O}_{k}^{'\alpha\beta}$
are the boundary fermion bilinears obtained by rotating the SF sources
above~\cite{b2016chiral}. In particular, their spin matrices are
$R_\alpha P_+\gamma_{5,k}R_\beta$ at the lower boundary and
$R_\alpha P_-\gamma_{5,k}R_\beta$ at the upper boundary, with the rotations
evaluated at $\pi/2$. The symbols $uu$ and $du$ retain the ordered replica
indices $21$ and $43$, respectively.
In the massless continuum theory the corresponding SF--$\chi$SF relations are
\begin{align}
(F_1^\pm,K_1^\pm)&=-i(\mathcal G_1^\pm,\mathcal L_1^\pm),&
(F_2^\pm,K_2^\pm)&=-i(\mathcal G_2^\mp,\mathcal L_2^\mp),\nonumber\\
(F_3^\pm,K_3^\pm)&=+i(\mathcal G_3^\mp,\mathcal L_3^\mp),&
(F_{4,5}^\pm,K_{4,5}^\pm)&=+i(\mathcal G_{4,5}^\pm,\mathcal L_{4,5}^\pm).
\label{eq:uuud_correlator_rotation}
\end{align}
The common argument $x_0$ is suppressed here. On the lattice these continuum
relations apply to renormalised correlators up to cutoff effects. In what
follows the exchange-sector superscript is omitted when the same expression
applies separately to both sectors. All four-fermion correlators use the
$uuud$ assignment in Eq.~\eqref{eq:XSF_4f_corrs}.

We also consider the following boundary-to-boundary and boundary-to-bulk correlation functions, 
\begin{align}
&g_{1}^{12}=-{1\over2}\langle \mathcal{O'}_{5}^{21}\mathcal{O}_{5}^{12}\rangle,\qquad
&l_{1}^{12}=-{1\over6}\sum_{k=1}^{3}\langle \mathcal{O'}_{k}^{21}\mathcal{O}_{k}^{12}\rangle,\nonumber\\
&g_{\widetilde{V}}^{12}(x_{0})=-{1\over2}\langle\widetilde V_{0}^{12}(x_{0})\mathcal{O}_{5}^{21}\rangle, \qquad
&l_{\widetilde{V}}^{12}(x_{0})=-{1\over6}\sum_{k=1}^{3}\langle\widetilde V_{k}^{12}(x_{0})\mathcal{O}_{k}^{21}\rangle,
\end{align}
where $\widetilde{V}_{\mu}^{12}$ is the vector current~\footnote{Upon discretisation $\widetilde{V}_{\mu}^{12}$ will become the conserved vector current.}. 
The flavour pair in these bilinears is chosen independently of the
four-fermion assignment. Both $uu$ and $ud$ channels are considered. Also in the $uu$ channel the
two fields are distinct replicas, so that no additional Wick
contractions arise.

For the other local bilinears we define
\begin{align}
g_X^{12}(x_0)&=-\frac12\langle X^{12}(x)\mathcal O_5^{21}\rangle,
&X^{12}(x)&=\bar\psi_1(x)\Gamma_X\psi_2(x),\nonumber\\
\Gamma_{A_0}&=\gamma_0\gamma_5,&\Gamma_{V_0}&=\gamma_0,\nonumber\\
\Gamma_S&=\mathbf1,&\Gamma_P&=\gamma_5.
\label{eq:local_bilinear_correlators}
\end{align}
The spatial coordinate of the bulk insertion is immaterial by spatial
translation invariance. We use the shorthand $g_A\equiv g_{A_0}$ in the
mass and boundary tuning conditions below.

\section{Anomalous dimensions in \texorpdfstring{$\chi$SF}{chiSF} schemes}
\label{sec:admchisf}

\subsection{Changes of renormalisation scheme}

We now consider the change to a different mass-independent renormalisation scheme,
indicated by primes. The relation between renormalised quantities in either scheme
amounts to finite renormalisations of the form
\begin{eqnarray}
\label{eq:schemechange_g}
\gren' &=& \sqrt{\cX_{\rm g}(\gren)}\,\gren\,,\\
\label{eq:schemechange_O}
{\hat{\cO}}'_i &=& \cX_{\cO;ij}\,{\hat{\cO}}_j\,.
\end{eqnarray} 
The coupling and operator scheme-change factors can be expanded as
\begin{gather}
\cX_{\rm g}(g)=1+\cX_{\rm g}^{(1)}g^2+O(g^4),\qquad
\mathbfcal{X}_{\cO}(g)=\mathbf 1+\mathbfcal{X}_{\cO}^{(1)}g^2+O(g^4).
\end{gather}
By substituting Eqs.~\eqref{eq:schemechange_g}--\eqref{eq:schemechange_O} into the
corresponding Callan-Symanzik equations, the relation between the RG evolution
functions in different schemes is found. With
$\mu\,d\hat{\boldsymbol{\cO}}/d\mu=\boldsymbol\gamma\hat{\boldsymbol{\cO}}$
and $\beta(g)=\mu\,dg/d\mu$, the matrix relation is
\begin{align}
\beta'(g')  &= \left[\beta(g)\frac{\partial g'}{\partial g}\right]_{g=g(g')}\,,\\
\boldsymbol{\gamma}'(g') &= \left[
\mathbfcal{X}_{\cO}(g)\boldsymbol{\gamma}(g)\mathbfcal{X}_{\cO}^{-1}(g)
+\beta(g)\frac{\partial\mathbfcal{X}_{\cO}(g)}{\partial g}
\mathbfcal{X}_{\cO}^{-1}(g)\right]_{g=g(g')}\,.
\label{eq:scheme_change_matrix}
\end{align}
If the operator matching factor also depends on a running gauge parameter
$\lambda$, the quantity in square brackets additionally contains
$(\mu\,d\lambda/d\mu)(\partial_\lambda\mathbfcal{X}_{\cO})
\mathbfcal{X}_{\cO}^{-1}$. Here the coupling conversion is taken to be
gauge independent and the gauge parameter is not redefined. We use~\cite{Ppp2018}
\begin{equation}
\begin{split}
\boldsymbol\gamma(g)&=-g^2\left(\boldsymbol\gamma^{(0)}+\boldsymbol\gamma^{(1)}g^2+O(g^4)\right),\\
\beta(g)&=-g^3\left(b_0+b_1g^2+O(g^4)\right),\\
\mu\,\frac{d\lambda}{d\mu}&=-\lambda g^2\left(b_0^\lambda+O(g^2)\right).
\end{split}
\label{eq:pert_expansions}
\end{equation}
One can then plug in perturbative expansions and obtain explicit formulae relating
coefficients in different schemes. In particular, it is found that $b_0,b_1$ are
scheme-independent, and the same applies to $\boldsymbol{\gamma}^{(0)}$. The relation
between next-to-leading order operator anomalous dimension matrices is given by
\begin{align}
\label{eq:scheme_change_op}
\boldsymbol{\gamma'}^{(1)} &=
\boldsymbol{\gamma}^{(1)} +
[\mathbfcal{X}_{\cO}^{(1)},\boldsymbol{\gamma}^{(0)}] +
2b_0\mathbfcal{X}_{\cO}^{(1)} +
\lambda b_0^\lambda\frac{\partial}{\partial\lambda}\mathbfcal{X}_{\cO}^{(1)} -
\boldsymbol{\gamma}^{(0)}\cX_{\rm g}^{(1)}\,.
\end{align}
Therefore, if the anomalous dimension is known at two loops in some scheme, in order
to obtain the same result in a different scheme it is sufficient to compute the
one-loop relation between them.

For $N=3$, the universal matrices in the ordered basis
$(\mathcal Q_1^\pm,\ldots,\mathcal Q_5^\pm)$ of
Eq.~\eqref{eq:rel_ops} are~\cite{Ppp2018}
\begin{align}
\boldsymbol\gamma^{+,(0)}&=\frac{1}{(4\pi)^2}
\begin{pmatrix}
4&0&0&0&0\\
0&2&12&0&0\\
0&0&-16&0&0\\
0&0&0&-10&1/6\\
0&0&0&-40&34/3
\end{pmatrix},\label{eq:gamma0_plus}\\
\boldsymbol\gamma^{-,(0)}&=\frac{1}{(4\pi)^2}
\begin{pmatrix}
-8&0&0&0&0\\
0&2&-12&0&0\\
0&0&-16&0&0\\
0&0&0&-22&-5/6\\
0&0&0&8&-2/3
\end{pmatrix}.\label{eq:gamma0_minus}
\end{align}
These are Eq.~(2.24) of ref.~\cite{Ppp2018}, with the same operator
ordering, $\mathcal Q_3=\mathcal O_{\rm PS-SP}$ and
$\mathcal Q_5=-2\mathcal O_{\rm T\widetilde T}$.
They act from the left on the column of renormalised operators, with the
minus sign in the expansion of $\boldsymbol\gamma(g)$ in
Eq.~\eqref{eq:pert_expansions}.

\subsection{Strategy for NLO anomalous dimensions}
\label{sec:nlo_strategy}

The correlator finite parts in Tables~\ref{tab:rrr} and
\ref{tab:bilinear_results} allow the reader to construct one-loop
renormalisation matrices for chosen $\chi$SF conditions through
Eq.~\eqref{Zfinite}. Combining them with matching coefficients to a
reference scheme gives the NLO anomalous dimensions via
Eq.~\eqref{eq:scheme_change_op}. Landau-gauge RI-MOM two-loop results are given
in refs.~\cite{Ciuchini:1997bw,Buras:2000if} and collected in
Appendix B of ref.~\cite{Ppp2018}.

A common lattice intermediate scheme, denoted by ``lat'', gives
\begin{gather}
\label{eq:match_practical}
[\mathbfcal{X}_{\cO}^{(1)}]_{\chi\rm SF;RI} = [\mathbfcal{X}_{\cO}^{(1)}]_{\chi\rm SF;lat}-[\mathbfcal{X}_{\cO}^{(1)}]_{\rm RI;lat}\,.
\end{gather}
Here $[\mathbfcal{X}_{\cO}^{(1)}]_{\chi\rm SF;lat}=\mathbf r_0$
in the convention of Eq.~\eqref{eq:chir0}. At this order the intermediate
scheme subtracts the universal lattice logarithm with no finite term,
$\mathcal Z_{\rm lat}=\mathbf 1-g_0^2\boldsymbol\gamma^{(0)}\ln(a\mu)
+O(g_0^4)$. The RI-MOM lattice matching
coefficients are given in refs.~\cite{Constantinou:2009tr,Constantinou:2010zs}
and Appendix D of ref.~\cite{Ppp2018}. Both terms must use the same
lattice action and operator basis. The coupling conversion for the
standard SF coupling is given in ref.~\cite{Sint:1995ch}.
Thus a choice of normalising correlators and an invertible tree-level
matrix specifies the remaining steps. The results presented here are the
correlator inputs to this construction.

\section{The \texorpdfstring{$\chi$SF}{chiSF} on the lattice}
\label{sec:lattice}

We now consider the $\chi$SF on a lattice of size $T/a\times(L/a)^{3}$.
Fermion fields are periodic in the spatial directions. In addition to the
gauge field, they are coupled to a constant U(1) background field
$\lambda_{\mu}=e^{ia\theta_{\mu}/L}$. The lattice covariant derivatives are
\begin{align}
 \nabla_{\mu}\psi(x)&={1\over a}\left\{\lambda_{\mu}U_{\mu}(x)\psi(x+a\hat\mu)-\psi(x)\right\},\\
 \nabla^{*}_{\mu}\psi(x)&={1\over a}\left\{\psi(x)-\lambda^{-1}_{\mu}U_{\mu}(x-a\hat\mu)^{-1}\psi(x-a\hat\mu)\right\}.
 \label{eq:def_theta}
\end{align}
For the rest of the discussion we take $\theta_{0}=0$ and $\theta_{k}=\theta$, $\forall k$,
such that we are left with a single parameter $\theta$ to be fixed, which we
refer to as the (spatial) twist.

Fermion boundary fields are identified with the non-Dirichlet components near the time boundaries,
i.e.,
\begin{align}
 \zeta({\bf x}) &= U_{0}(0,{\bf x})\tilde Q_{-}\psi(a,{\bf x}),
 &\bar\zeta({\bf x}) &= \bar\psi(a,{\bf x})\tilde Q_{-}U_{0}(0,{\bf x})^{\dag},\nonumber\\
 \zeta'({\bf x}) &= U_{0}(T-a,{\bf x})^{\dag}\tilde Q_{+}\psi(T-a,{\bf x}),
 &\bar\zeta'({\bf x}) &= \bar\psi(T-a,{\bf x})\tilde Q_{+}U_{0}(T-a,{\bf x}).
\label{eq:bound_fields}
\end{align}
The upper-boundary links transport the fields from $T-a$ to $T$.
Their orientations are opposite to those at the lower boundary~\cite{b2016chiral}.
Implementing $\chi$SF boundary conditions on the lattice is non-trivial.
Here we follow~\cite{Sint:2010eh}, and consider the fermionic lattice action for the $\chi$SF given by
\begin{equation}
   S_f = a^4\sum_{x_0=0}^T \sum_{\bf x}\bar\psi(x) ({\cal D}_\textrm{W} + \delta {\cal D}_\textrm{W} + m_0) \psi(x),
   \label{eq:S_f}
\end{equation}
with the Wilson-Dirac operator specified by
\begin{equation}
 a{\cal D}_\textrm{W}\psi(x)= \begin{cases}
         -U_0(x)P_-\psi(x+a\hat{\bf 0}) + (K+i\gamma_5\tau^3P_-)\psi(x),
                                      &    \text{if $x_0=0$,}\\
                     aD_\textrm{W}\psi(x), & \text{if $0<x_0<T$,}\\
        (K+i\gamma_5\tau^3P_+)\psi(x)- U_0(x-a\hat{\bf 0})^\dagger P_+ \psi(x-a\hat{\bf 0}),
                                       &    \text{if $x_0=T$.}\\
                      \end{cases}
\label{eq:D_W}
\end{equation}
Here, the Wilson-Dirac operator in the bulk $D_\textrm{W}$ is the standard one,
\begin{equation}
   aD_\textrm{W}\psi(x) = -U_0(x)P_-\psi(x+a\hat{\bf 0}) + K\psi(x) - U_0(x-a\hat{\bf 0})^\dagger P_+ \psi(x-a\hat{\bf 0}),
\end{equation}
with the time-diagonal kernel $K$,
\begin{equation}
\begin{split}
 K\psi(x) =& \left(1+ {1\over2}\sum_{k=1}^3\left\{ a(\nabla^{}_k+\nabla^\ast_k)\gamma_k
  -a^2\nabla^\ast_k\nabla^{}_k\right\}\right)\psi(x)\\
&+ (1-\delta_{x_{0},0}-\delta_{x_{0},T})c_{\rm sw}(g_0){i\over4}
a^2 \sum_{\mu,\nu=0}^3\sigma_{\mu\nu}\hat{F}_{\mu\nu}(x)\psi(x),
\end{split}
\end{equation}
where the clover term, proportional to the Sheikholeslami-Wohlert coefficient $c_{\rm sw}(g_0)$,
is added to $K$ only at Euclidean times $0 < x_0 < T$.
Finally, $\delta {\cal D}_\textrm{W}$ contains the fermionic boundary counterterms,
\begin{eqnarray}
 a\delta {\cal D}_\textrm{W} \psi (x)  &=& \left(\delta_{x_0,0}+\delta_{x_0,T}\right)
\Bigl[\left(z_f-1\right)+ \left(d_s-1\right) a{\bf D}_s\Bigr]\psi(x),
\label{eq:deltaDW}\\
 {\bf D}_s &=& {1\over2}\sum_{k=1}^3\left\{ (\nabla^{}_k+\nabla^\ast_k)\gamma_k
  -a\nabla^\ast_k\nabla^{}_k\right\},
 \label{eq:bfDs}
\end{eqnarray}
where the coefficients $z_f(g_0)$ and $d_s(g_0)$ are functions of the bare gauge coupling $g_0$
only. For automatic $O(a)$ improvement to be at work, one needs to set the bare quark mass $m_0$ to its critical value and to tune the coefficient $z_{f}(g_0)$ of the dimension 3 boundary counterterm in order to restore the $P_{5}$ symmetry 
broken by the lattice regulator.
The coefficient $d_{s}(g_0)$ instead multiplies a dimension 4 counterterm at the boundaries, and
can be tuned to remove $O(a)$ boundary effects from the fermion action. While $d_{s}$ can be
understood as the $\chi$SF counterpart of the $\tilde{c}_{\rm t}$ coefficient in the standard SF,
$z_{f}$ is specific to this formulation~\cite{Sint:2010eh}. Note that the definition of the spatial
derivative term ${\bf D}_s$ in \eqref{eq:bfDs} is the one used
in ref.~\cite{b2016chiral}. It differs from~\cite{Sint:2010eh} by the
second-order derivative term, which changes only the $O(a^2)$ part of
this $O(a)$ boundary counterterm. The counterterms proportional to $z_{f}$
and $d_{s}$ contribute to all correlation functions in the theory, since they enter directly
in the expression of the Dirac operator through \eqref{eq:deltaDW}. With respect to the
standard SF formulation, in the $\chi$SF an extra counterterm is hence required at the boundaries.

Apart from the counterterms in the action, three more counterterms contribute to correlation
functions in the Symanzik effective theory~\cite{Sint:2010eh}. A dimension 3 counterterm
proportional to the finite coefficient $\tilde{z}_{f}(g_0)$, and an $O(a)$ improvement counterterm
proportional to $\tilde{d}_{s}(g_0)$, appear only if spatial contact terms of the boundary fields
arise. The distinct valence flavours used here exclude contractions with
both ends on the same boundary, so these contact terms are absent from
our correlators~\cite{b2016chiral}. Finally, the last dimension 4 boundary counterterm,
proportional to the coefficient $\bar d_{s}(g_0)$, can be included through a redefinition of the
boundary fermion fields \eqref{eq:bound_fields}, specifically~\cite{Sint:2010eh},
\begin{align}
\zeta({\bf x}) &\longrightarrow
\left[1+\frac{a\bar d_s}{2}\sum_{k=1}^3
\gamma_k(\nabla_k+\nabla_k^\ast)\right]\zeta({\bf x}),
\label{eq:imp_bound_fields1}\\
\bar\zeta({\bf x}) &\longrightarrow
\bar\zeta({\bf x})\left[1-\frac{a\bar d_s}{2}\sum_{k=1}^3
(\overleftarrow\nabla_k+\overleftarrow\nabla_k^\ast)\gamma_k\right],
\label{eq:imp_bound_fields2}
\end{align}
and similarly for $\zeta'({\bf x})$ and $\bar\zeta'({\bf x})$. We note that when constructing correlation
functions with the boundary fields \eqref{eq:imp_bound_fields1} and \eqref{eq:imp_bound_fields2}, the
resulting counterterm insertions contribute at $O(a^2)$ in $P_{5}$-even correlation functions, and at
$O(a)$ in $P_{5}$-odd correlations.
The derivatives in these field redefinitions act on the complete boundary
fields. In analogy with ${\bf D}_s$ in Eq.~\eqref{eq:bfDs}, a spatial Wilson
term could also be added to the derivatives in
Eqs.~\eqref{eq:imp_bound_fields1} and~\eqref{eq:imp_bound_fields2}. This
would change only the $O(a^2)$ part of this $O(a)$ counterterm.

Following~\cite{Luscher:1992an}, boundary conditions for the gauge potentials
are taken to be periodic in the spatial directions
\begin{equation}
 U_{\mu}(x+L\hat{\bf k})=U_{\mu}(x), \qquad k=1,2,3,
\label{eq:gauge_bc_1}
\end{equation}
with $\hat{\bf k}$ being the unit vector in the $k$ direction.
At the temporal boundaries $x_{0}=0,T$ we choose homogeneous
boundary conditions for the spatial components of the gauge
potential
\begin{equation}
 U_{k}(0,{\bf x}) = 1 = U_{k}(T,{\bf x}).
\label{eq:gauge_bc_2}
\end{equation}
The pure gauge part of the action
is taken to be Wilson's plaquette action,
\begin{equation}
 S_{g}={1\over g_{0}^{2}}\sum_{p}\omega(p)\textrm{tr}\{1-U(p)\},
\label{eq:S_g}
\end{equation}
where the sum is over all oriented plaquettes $p$, and $U(p)$ is the square parallel
transporter around $p$. Given the choice of boundary conditions \eqref{eq:gauge_bc_1}
and \eqref{eq:gauge_bc_2}, there is only one boundary counterterm of dimension 4
contributing to the pure gauge action, namely,
\begin{equation}
a\,\textrm{tr}\left\{F_{0k}F_{0k}\right\},
\end{equation}
where $F_{\mu\nu}$ denotes the gluonic field strength tensor.
All $O(a)$ effects in the pure gauge theory can be cancelled
by appropriately choosing the coefficient $c_{\rm t}(g_{0})$ which
multiplies this boundary operator.

After including the boundary counterterm, the weight factor $\omega(p)$
in \eqref{eq:S_g} takes the values
\begin{equation}
 \omega(p)=\left\{\begin{array}{ll}
    c_{\rm t}(g_{0}) &\textrm{for temporal plaquettes attached to a boundary plane},\\
1 &\textrm{otherwise}.
\end{array} \right.
\end{equation}
The $\chi$SF is then given by the Euclidean propagation amplitude between a field configuration at
$x_{0}=0$ and another field configuration at $x_{0}=T$, with the path integral representation
\begin{equation}
 Z=\int\mathcal{D}[U,\bar\psi,\psi]\,e^{-S_{g}[U]-S_{f}[U,\psi,\bar\psi]}.
\label{eq:sf_pathint}
\end{equation}

\subsection{\texorpdfstring{$\chi$SF}{chiSF} renormalisation conditions}
\label{sec:chisfren}

We first specify the mass and boundary tuning conditions, then construct
renormalisation schemes for $\mathcal Q_1$ and the mixing pairs
$(\mathcal Q_2,\mathcal Q_3)$ and $(\mathcal Q_4,\mathcal Q_5)$.

In the following we will consider only mass-independent renormalisation schemes,
for which the renormalised gauge coupling and quark masses are given by~\cite{Luscher:1996sc},
\begin{equation}
 g_{\rm R}^{2}=Z_{g}(g_{0}^{2},a\mu)g_{0}^{2},\qquad m_{\rm R}=Z_{m}(g_{0}^{2},a\mu)(m_{0}-m_{\rm cr}),
\end{equation}
where $\mu$ is the renormalisation scale, and $m_{\rm cr}$ is the critical quark mass.
In practice, we will always be on the critical line $m_{0}=m_{\rm cr}$.
Tuning the bare mass to $m_{\rm cr}$ gives the massless chiral limit, while tuning
$z_f$ restores the $P_5$ symmetry broken by the lattice regulator.

As a condition for fixing $m_{0}=m_{\rm cr}$, we consider the symmetric lattice derivative
\begin{equation}
 \left.\widetilde{\partial}_{0}g_{A}^{ud}\right|_{x_{0}=T/2}=0
\label{eq:cond_mc}
\end{equation}
on the bare correlation function $g_{A}^{ud}(x_0)$. For determining $z_{f}$ we consider the condition given by
\begin{equation}
g_{A}^{ud}(T/2)=0.
\label{eq:cond_zf_gA}
\end{equation}
We impose both conditions at $\theta=0.5$ with $T=L$. At each lattice
size the resulting tree-level values of $m_{\rm cr}$ and $z_f$ are used in the
propagators for both $\theta=0.5$ and $\theta=0$. Their closed expressions
are given in Appendix~\ref{app:tree_cubic}. The one-loop mass and boundary
counterterms are included as explicit insertions, using the coefficients
in Table~\ref{coeff}.
These tree-level values differ from their asymptotic values,
$m_{\rm cr}^{(0)}=0$ and $z_f^{(0)}=1$, only by cutoff effects. Combining
them with the one-loop coefficients of Table~\ref{coeff}, taken from
ref.~\cite{b2016chiral}, therefore does not affect the continuum finite
parts.
This tuning ensures automatic bulk $O(a)$ improvement for $P_5$-even
observables, while boundary $O(a)$ effects require the counterterms
described above.

The renormalised boundary-to-bulk and boundary-to-boundary correlation functions in this work are given by
\begin{align}
 &\hat g_{\widetilde V}^{12}=Z_{\zeta}^{2}g_{\widetilde V}^{12},\qquad
\hat g_{1}^{12}=Z_{\zeta}^{4}g_{1}^{12},\\
 &\hat l_{\widetilde V}^{12}=Z_{\zeta}^{2}l_{\widetilde V}^{12},\qquad
\hat l_{1}^{12}=Z_{\zeta}^{4}l_{1}^{12}.
\label{eq:ren_g}
\end{align}
The factor $Z_{\zeta}(g_{0}^{2},a\mu)$ multiplies each boundary quark field,
$\hat\zeta=Z_\zeta\zeta$ and
$\hat{\bar\zeta}=Z_\zeta\bar\zeta$, as in Eq.~(5.19) of
ref.~\cite{Luscher:1996sc}. In this convention,
\begin{align}
\gamma_\zeta^{(0)}=\frac{3C_F}{(4\pi)^2}
=\frac{4}{(4\pi)^2}\quad (N=3),\qquad
Z_\zeta^{(1)}=-\gamma_\zeta^{(0)}\ln(a\mu)+\text{finite part}.
\label{eq:gamma0_zeta}
\end{align}
This follows from the boundary renormalisation in
Eqs.~(6.7)--(6.9) of ref.~\cite{Sint:1995rb}, where the bare boundary
fields are $Z_b^{1/2}$ times the renormalised ones, so that
$Z_\zeta=Z_b^{-1/2}$. At $\mu=1/L$ the logarithm has the positive
coefficient used in Eq.~\eqref{eq:adm_boundary}.

\subsubsection{Renormalisation of four-quark operators}
In view of the fact that they involve only PO four-fermion operators $\mathcal{Q}_i$, the correlation functions $\mathcal{G}_{i}$ and $\mathcal{L}_{i}$ in Eq.~\eqref{eq:XSF_4f_corrs} renormalise as explained in Sec.~\ref{sec:4qop} and moreover, due to the presence of the boundary fields, they also need powers of the renormalisation factor $Z_{\zeta}$:
\begin{align}
\hat{\mathcal{G}}_i(x_0)=\sum_j Z^4_{\zeta}\mathcal{Z}_{ij}\mathcal{G}_j(x_0),\nonumber\\
\hat{\mathcal{L}}_i(x_0)=\sum_j Z^4_{\zeta}\mathcal{Z}_{ij}\mathcal{L}_j(x_0),
\label{eq:3pts_renorm}
\end{align}
where all the bare correlators (2-point and 3-point) depend implicitly on the parameter $\theta$ (see Eq.~\eqref{eq:def_theta}). The renormalisation factors $Z_{\zeta}$ can be eliminated by normalising $\mathcal{G}_{i}$ and $\mathcal{L}_{i}$ with a suitable combination of boundary-to-boundary and boundary-to-bulk correlation functions. To this end, we define the normalisation
\begin{equation}
\mathcal{N}(\vec \alpha,\theta) =
\left\{ {g_{1}^{ud}(\theta)\over g_{1}^{ud,(0)}\!(\theta)}\right\}^{\alpha^1}\!\!
\left\{ {l_{1}^{ud}(\theta)\over l_{1}^{ud,(0)}\!(\theta)}\right\}^{\alpha^2}\!\!
\left\{ {g_{\widetilde V}^{ud}(T/2,\theta)\over g_{\widetilde V}^{ud,(0)}\!(T/2,\theta)}\right\}^{2\alpha^3}\!\!
\left\{ {l_{\widetilde V}^{uu}(T/2,\theta)\over l_{\widetilde V}^{uu,(0)}\!(T/2,\theta)}\right\}^{2(1-\alpha^1-\alpha^2-\alpha^3)},
\label{eq:normalization}
\end{equation}
where $\vec\alpha=(\alpha^1,\alpha^2,\alpha^3)$ is a triplet of real
parameters and the superscript $(0)$ denotes tree-level correlators.
Like $g_1$ and $l_1$, the boundary-to-bulk correlators $g_{\widetilde V}$ and
$l_{\widetilde V}$ need no renormalisation beyond that of the boundary fields,
since on the lattice $\widetilde V_\mu$ is the conserved vector current.
The normalising correlators must have nonzero tree values, so their
ratios to these values can be expanded about unity. This fixes the
flavour combinations of $g_{\widetilde V}$ and $l_{\widetilde V}$ in
Eq.~\eqref{eq:normalization}: for the other combinations, $g_{\widetilde V}^{uu}$ and $l_{\widetilde V}^{ud}$, the correlators
vanish by $P_5$ symmetry~\cite{b2016chiral}. For $g_1$ and $l_1$ all flavour
combinations coincide in the continuum limit~\cite{b2016chiral}, and we
use $ud$. The total power of
$Z_\zeta$ in $\mathcal N$ is
$4\alpha^1+4\alpha^2+4\alpha^3+4(1-\alpha^1-\alpha^2-\alpha^3)=4$.
It therefore cancels in $\mathcal G_i/\mathcal N$ and
$\mathcal L_i/\mathcal N$ for arbitrary $\vec\alpha$.
\par A single condition fixes $\mathcal Z_{11}$ for $\mathcal Q_1$.
It can use either $\mathcal G_1(x_0,\theta)/\mathcal N(\vec\alpha,\theta)$
or the corresponding ratio with $\mathcal L_1$. For the mixing pair
$(\mathcal Q_2,\mathcal Q_3)$, and analogously $(\mathcal Q_4,\mathcal Q_5)$,
four conditions are needed. A natural choice is
\begin{align}
\begin{pmatrix}
\mathcal{Z}_{22}&\mathcal{Z}_{23}\\
\mathcal{Z}_{32}&\mathcal{Z}_{33}
\end{pmatrix}
\begin{pmatrix}
\frac{\mathcal{G}_{2}(T/2,\theta)}{\mathcal{N}(\vec\alpha,\theta)} &\frac{\mathcal{L}_{2}(T/2,\theta)}{\mathcal{N}(\vec\alpha,\theta)}\\
\frac{\mathcal{G}_{3}(T/2,\theta)}{\mathcal{N}(\vec\alpha,\theta)}&\frac{\mathcal{L}_{3}(T/2,\theta)}{\mathcal{N}(\vec\alpha,\theta)}
\end{pmatrix}=\begin{pmatrix}
\frac{\mathcal{G}_{2}(T/2,\theta)}{\mathcal{N}(\vec\alpha,\theta)} &\frac{\mathcal{L}_{2}(T/2,\theta)}{\mathcal{N}(\vec\alpha,\theta)}\\
\frac{\mathcal{G}_{3}(T/2,\theta)}{\mathcal{N}(\vec\alpha,\theta)}&\frac{\mathcal{L}_{3}(T/2,\theta)}{\mathcal{N}(\vec\alpha,\theta)}
\end{pmatrix}\Bigg|_{g^2_{\rm R}=0}.
\end{align} 
Alternatively, both columns can use the same family of correlators
($\mathcal G_i$ or $\mathcal L_i$), evaluated at different twists.
Each denominator uses the twist of its numerator\footnote{In principle the
denominator could also be evaluated at a different twist, since $Z_\zeta$
does not depend on $\theta$. We do not consider this possibility here.} and may
have its own triplet $\vec\alpha$. For example,
\begin{align}
\begin{pmatrix}
\mathcal{Z}_{22}&\mathcal{Z}_{23}\\
\mathcal{Z}_{32}&\mathcal{Z}_{33}
\end{pmatrix}
\begin{pmatrix}
\frac{\mathcal{G}_{2}(T/2,\theta_2)}{\mathcal{N}(\vec\alpha_2,\theta_2)} &\frac{\mathcal{G}_{2}(T/2,\theta_3)}{\mathcal{N}(\vec\alpha_3,\theta_3)}\\
\frac{\mathcal{G}_{3}(T/2,\theta_2)}{\mathcal{N}(\vec\alpha_2,\theta_2)}&\frac{\mathcal{G}_{3}(T/2,\theta_3)}{\mathcal{N}(\vec\alpha_3,\theta_3)}
\end{pmatrix}=\begin{pmatrix}
\frac{\mathcal{G}_{2}(T/2,\theta_2)}{\mathcal{N}(\vec\alpha_2,\theta_2)} &\frac{\mathcal{G}_{2}(T/2,\theta_3)}{\mathcal{N}(\vec\alpha_3,\theta_3)}\\
\frac{\mathcal{G}_{3}(T/2,\theta_2)}{\mathcal{N}(\vec\alpha_2,\theta_2)}&\frac{\mathcal{G}_{3}(T/2,\theta_3)}{\mathcal{N}(\vec\alpha_3,\theta_3)}
\end{pmatrix}\Bigg|_{g^2_{\rm R}=0}.
\end{align} 
In this example the first column depends on $\theta_2$ and $\vec\alpha_2$,
and the second on $\theta_3$ and $\vec\alpha_3$.
We write $\mathcal H_i(s,\theta)=\mathcal G_i(T/2,\theta)$ for $s=1$
and $\mathcal H_i(s,\theta)=\mathcal L_i(T/2,\theta)$ for $s=2$.
With $\mathcal H_{ij}=\mathcal H_i(s_j,\theta_j)$ and
$\mathcal N_j=\mathcal N(\vec\alpha_j,\theta_j)$, the ratios entering
the renormalisation conditions are
\begin{eqnarray}
\mathcal{A}_{ij}&\equiv&\frac{\mathcal{H}_{ij}}{\mathcal{N}_j}\label{Aij}.
\label{eq:ratioAij}
\end{eqnarray}
As said before, for the operator $\mathcal{Q}_1$ one needs only one set $\{s_1,\vec\alpha_1,\theta_1\}$:
\begin{align}
\mathcal{Z}_{11}\mathcal{A}_{11}=\mathcal{A}_{11}|_{g^2_{\rm R}=0}.
\end{align}
For the operators 2 and 3 we have to choose two sets $\{s_2,\vec\alpha_2,\theta_2\}$ and $\{s_3,\vec\alpha_3,\theta_3\}$ and define:
\begin{align}
\begin{pmatrix}
\mathcal{Z}_{22}&\mathcal{Z}_{23}\\
\mathcal{Z}_{32}&\mathcal{Z}_{33}
\end{pmatrix}
\begin{pmatrix}
\mathcal{A}_{22}&\mathcal{A}_{23}\\
\mathcal{A}_{32}&\mathcal{A}_{33}
\end{pmatrix}=\begin{pmatrix}
\mathcal{A}_{22}&\mathcal{A}_{23}\\
\mathcal{A}_{32}&\mathcal{A}_{33}
\end{pmatrix}\bigg|_{g^2_{\rm R}=0},
\end{align}
where the $\mathbfcal{Z}^{\{2|3\}}$ matrix depends on $\{s_2, \vec\alpha_2 ,\theta_2,s_3,\vec\alpha_3,\theta_3\}$.
The same procedure (with in principle different sets $\{s_4,\vec\alpha_4,\theta_4\}$ and $\{s_5,\vec\alpha_5,\theta_5\}$) is used to define the renormalisation matrix $\mathbfcal{Z}^{\{4|5\}}$ for the operators $\mathcal{Q}_4$ and $\mathcal{Q}_5$.
In the following we write the renormalisation conditions as:
\begin{eqnarray}
\sum_j \mathcal{Z}_{ij}\mathcal{A}_{jk}=\mathcal{A}_{ik}\big|_{g^2_{\rm R}=0},
\end{eqnarray}
where, depending on the operators considered, the indices take the values $i,j,k=1$,\hspace{1cm} $i,j,k\in\{2,3\}$ or $i,j,k\in\{4,5\}$.

\section{Perturbative expansion of the correlation functions}
\label{sec:PTexp_corr}
In this section we present the perturbative expansion of the correlation functions up to $O(g^2_{\rm R})$.
The ratios $\mathbfcal{A}$ and the renormalisation constants have the following perturbative expansion:
\begin{eqnarray}
\mathbfcal{A}=\mathbfcal{A}^{(0)}&+&g^2_{\rm R}\mathbfcal{A}^{(1)}+O(g^4_{\rm R})\quad \textrm{with}\quad \mathbfcal{A}^{(0)}\equiv\mathbfcal{A}\big|_{g^2_{\rm R}=0}\,,\nonumber\\
Z_{\zeta}(g_{\rm R},L/a)&=&1+g^2_{\rm R}Z_{\zeta}^{(1)}(L/a)+O(g^4_{\rm R})\,,\nonumber\\
\mathbfcal{Z}(g_{\rm R},L/a)&=&\mathbf{1}+g^2_{\rm R}\mathbfcal{Z}^{(1)}(L/a)+O(g^4_{\rm R})\,,
\label{eq:Zpert}
\end{eqnarray}
where we have indicated the explicit dependence on the renormalised coupling (which, at 1-loop order, is equivalent to the dependence on the bare coupling $g_0$) and the lattice spacing-rescaled renormalisation scale $a/L$. 

The Symanzik expansion of the one-loop renormalisation constants admits
integer powers of $a/L$ multiplied by logarithms~\cite{b2016chiral}:
\begin{eqnarray}
\label{asymptz}
Z^{(1)}_\zeta(L/a)&\sim&\sum_{n=0}^{\infty}\bigg(\frac{a}{L}\bigg)^n\{r^\zeta_n+s^\zeta_n\ln(L/a)\}\,,\\
\mathbfcal{Z}^{(1)}(L/a)&\sim&\sum_{n=0}^{\infty}\bigg(\frac{a}{L}\bigg)^n\{\mathbf{r}_n+\mathbf{s}_n\ln(L/a)\}\,.
\label{asymptZ}
\end{eqnarray}
For the $P_5$-even observables considered here, automatic improvement removes
bulk $O(a)$ effects. Removing boundary $O(a)$ effects additionally requires
the appropriate boundary counterterms. With these improvements,
the coefficients of $a/L$ and $(a/L)\ln(L/a)$ vanish. Higher odd powers,
such as $(a/L)^3$, and their logarithmic partners remain allowed.
The continuum fits include these terms, as specified in
Sec.~\ref{sec:finite_correlators}. The distinction between automatic bulk
improvement and boundary effects follows
refs.~\cite{Sint:2010eh,b2016chiral,CamposPlasencia:2023tensor}.
In the following, the notation $O((a/L)^2)$ for cutoff remainders includes
possible logarithmic factors.
The divergent terms that survive in the continuum limit are proportional to $s^\zeta_0$, $\mathbf{s}_0$, and correspond to the one-loop anomalous dimensions $\gamma^{(0)}_\zeta$, $\boldsymbol{\gamma}^{(0)}$ of the boundary fields and of the considered operator basis. The term $\mathbf{r}_0$ is the desired finite part of the renormalisation constant matrix which contributes
to the one-loop matching coefficients:
\begin{equation}
[\mathbfcal{X}^{(1)}_{\cO}]_{\chi\mathrm{SF;lat}} \equiv \mathbf{r}_0\,.
\label{eq:chir0}
\end{equation}
The term $r^\zeta_0$ is the finite part of the boundary field renormalisation constant and will cancel out from the computation. We can thus write:
\begin{eqnarray}
Z^{(1)}_{\zeta}(L/a)&=&\left(\gamma_\zeta^{(0)}\ln(L/a)+r^{\zeta}_0\right)+O\left((a/L)^2\right)\,,\label{eq:adm_boundary}\\
\mathbfcal{Z}^{(1)}(L/a)&=&\left(\boldsymbol{\gamma}^{(0)}\ln(L/a)+\mathbf{r}_0\right)+O\left((a/L)^2\right)\,.\label{eq:adm_4fop}
\end{eqnarray}
For the renormalisation conditions we have:
\begin{eqnarray}
\sum_j \left(\delta_{ij}+g^2_{\rm R}\mathcal{Z}^{(1)}_{ij}\right)\left(\mathcal{A}^{(0)}_{jk}+g^2_{\rm R}\mathcal{A}^{(1)}_{jk}\right)=\mathcal{A}^{(0)}_{ik}+O(g^4_{\rm R})\,,
\end{eqnarray}
which immediately implies:
\begin{align}
\mathcal{Z}^{(1)}_{ik}=-\sum_j \mathcal{A}^{(1)}_{ij}\left(\mathcal{A}^{(0)}\right)^{-1}_{jk}\,.
\label{eq:renorm_const_matrix}
\end{align}

There are two ways to extract $\mathbf r_0$. One can first extrapolate
the finite parts of the individual correlators and then combine their
continuum values using Eq.~\eqref{eq:renorm_const_matrix}. Alternatively,
one can construct $\mathbfcal Z^{(1)}$ at each lattice size for a chosen
scheme, subtract its universal logarithm and extrapolate the result.
We follow the first strategy, which leaves the choices of $\vec\alpha$
and the available twists open when assembling the renormalisation
conditions. We now describe the correlator calculation and its
continuum extrapolation.

\subsection{Boundary-to-boundary correlation functions}
The perturbative expansion of the renormalised boundary-to-boundary bilinears can be written as:
\begin{align}
\hat g_1={}&g_1^{(0)}+g_{\rm R}^2\biggl\{\sum_n g_{1,n}^{(1)}
 +m_{\rm cr}^{(1)}g_{1,m_0}^{(0)}
 +z_f^{(1)}g_{1,z_f}^{(0)}+d_s^{(1)}g_{1,d_s}^{(0)}\nonumber\\
&\qquad+\bar d_s^{(1)}g_{1,\bar d_s}^{(0)}
 +4Z_\zeta^{(1)}g_1^{(0)}\biggr\}+O(g_{\rm R}^4)\nonumber\\
\equiv{}&g_1^{(0)}\left\{1+g_{\rm R}^2\bigl(\tilde g_1^{(1)}
 +4Z_\zeta^{(1)}\bigr)\right\}+O(g_{\rm R}^4).
\end{align}
where $g^{(1)}_{1,n}$ denotes a one-loop diagram contribution and $n$ runs
over the complete set. Figure~\ref{b2bbil} shows representative diagrams.
Here $m_0$ is the bare quark
mass and $m^{(1)}_{\rm cr}$ is the one-loop coefficient in the perturbative expansion of the critical mass.
The mass-counterterm insertion imposes vanishing renormalised quark mass at one loop.
For $X=m_0,z_f,d_s,\bar d_s$, the notation
$g_{1,X}^{(0)}=\partial g_1^{(0)}/\partial X$ denotes the tree-level
correlator with the corresponding mass or boundary counterterm inserted,
evaluated at the tree-level parameters~\cite{b2016chiral}. The same
notation is used for the other correlators below. The
counterterm proportional to $\bar{d}_s$ contributes only at $O(a^2)$ in $P_5$-even
correlation functions, and we thus set $\bar d_s=0$~\cite{Sint:2010eh}. The
coefficients $c_{\rm sw}$ and $c_{\rm t}$ enter the one-loop correlators only
through their tree-level values, $c_{\rm sw}=c_{\rm t}=1$, since their one-loop
terms contribute at $O(g_{\rm R}^4)$. $m^{(1)}_{\rm cr}$, $z^{(1)}_f$ and $d^{(1)}_s$ are reported in Table $\ref{coeff}$~\cite{b2016chiral}.
\begin{table}[!t]
	\centering
\begin{tabular}{|l|l|l|}
\hline
$am^{(1)}_{\rm cr}$&$z^{(1)}_f$&$d^{(1)}_s$\\\hline
-0.2025565(3)$\times C_F$&0.16759(1)$\times C_F$&-0.0006(3)$\times C_F$\\
\hline 
\end{tabular}
\caption{One-loop coefficients of the critical mass and of the boundary counterterms, from ref.~\cite{b2016chiral}, with $C_F=(N^2-1)/(2N)$.}
\label{coeff}
\end{table}
The last line defines $\tilde g_1^{(1)}$ as the sum of the one-loop diagrams
and counterterm insertions divided by $g_1^{(0)}$.

\begingroup	\captionsetup[subfigure]{labelformat=empty}
	\setlength{\unitlength}{0.45cm}
	\begin{figure}[h!]
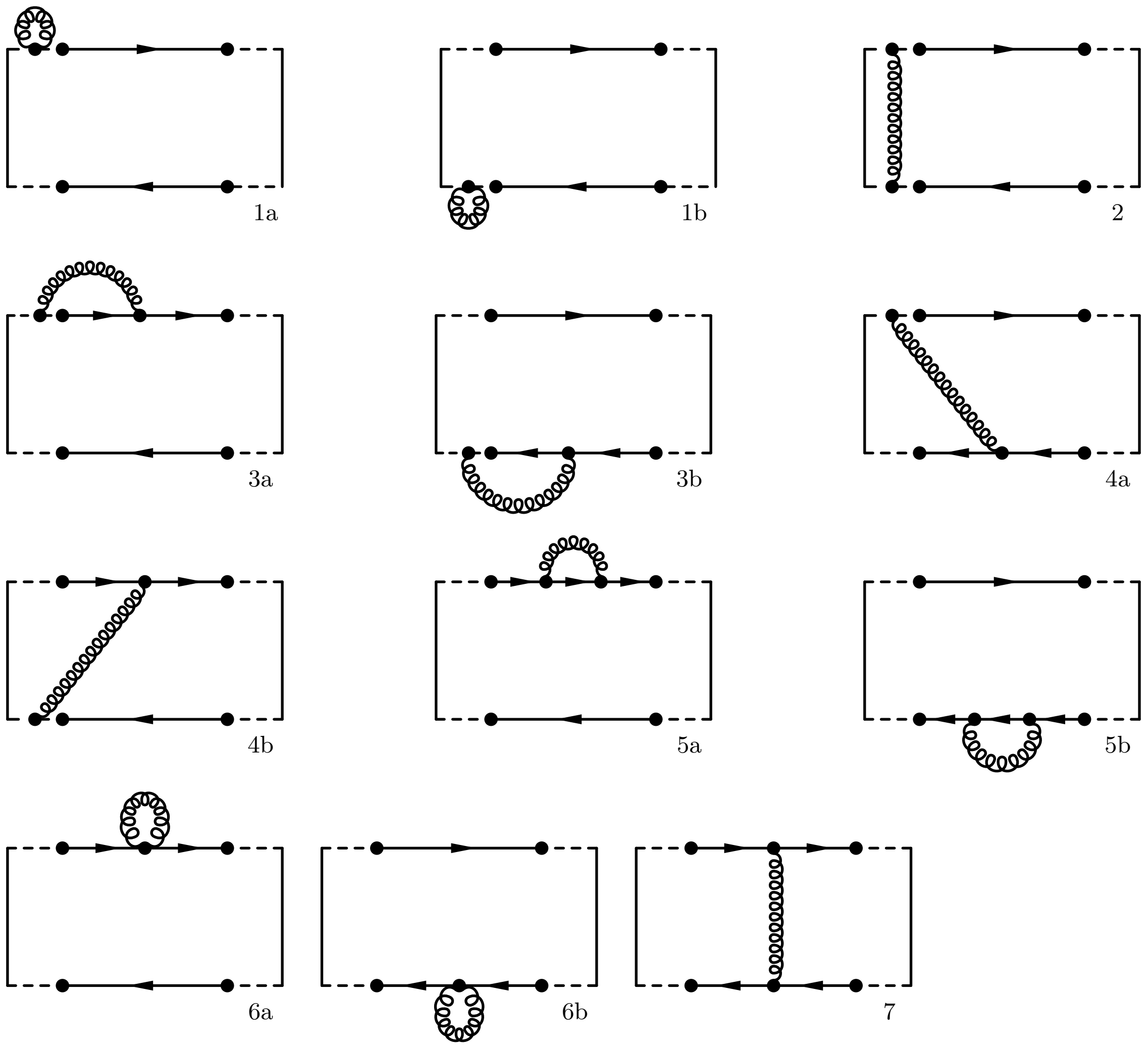

		\subfloat[\hspace{3cm}1a]{		
			\diagramPanel{1}
		}\hspace{1mm}
		\subfloat[\hspace{3cm}1b]{		
			\diagramPanel{2}}\hspace{1mm}
		\subfloat[\hspace{3cm}2]{		
			\diagramPanel{3}}
		\vspace{0.7cm}
		\subfloat[\hspace{3cm}3a]{		
			\diagramPanel{4}}\hspace{1mm}
			\subfloat[\hspace{3cm}3b]{		
			\diagramPanel{5}}\hspace{1mm}
		\subfloat[\hspace{3cm}4a]{		
			\diagramPanel{6}}
		\vspace{0.7cm}
		\subfloat[\hspace{3cm}4b]{		
			\diagramPanel{7}}\hspace{1mm}
		\subfloat[\hspace{3cm}5a]{		
			\diagramPanel{8}}\hspace{1mm}
		\subfloat[\hspace{3cm}5b]{		
			\diagramPanel{9}}
		\vspace{0.7cm}
		\subfloat[\hspace{3cm}6a]{		
			\diagramPanel{10}}\hspace{1mm}
		\subfloat[\hspace{3cm}6b]{		
			\diagramPanel{11}}\hspace{1mm}
		\subfloat[\hspace{3cm}7]{		
			\diagramPanel{12}}				
		\caption{Representative Feynman diagrams of the boundary-to-boundary correlation functions. Upper-boundary link insertions and gluon exchanges between the links at opposite boundaries are not displayed. These contributions are included in the numerical sums.}
		\label{b2bbil}
	\end{figure}
\endgroup
\begingroup
	\captionsetup[subfigure]{labelformat=empty}
	\setlength{\unitlength}{0.4cm}
	\begin{figure}[h!]
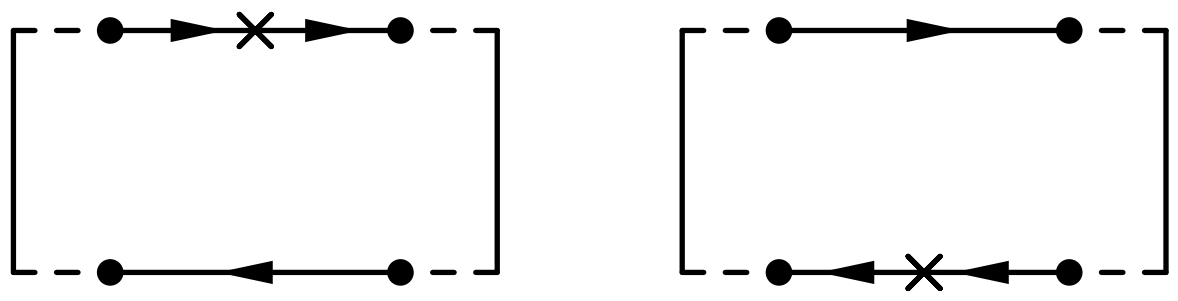

		\centering
		\subfloat[]{		
			\diagramPanel{13}
		}\hspace{7mm}
		\subfloat[]{		
			\diagramPanel{14}}
	\caption{Feynman diagrams of the mass and boundary counterterms of $g_1$ and $l_1$. Crosses mark the mass and boundary counterterm insertions.}
	\label{fig:boundary_counterterms}
\end{figure}
\endgroup

Each diagram can be written as a sum over time and spatial momentum of a Dirac trace in time-momentum representation, 
where the Fourier transform is taken over space only. We evaluate these sums
in double precision for the even lattice sizes $L/a=6,8,\ldots,48$ and use
$L/a\geq12$ for the continuum fits. Two independent implementations agree
diagram by diagram at $L/a=4$ for the tested twists, masses and improvement
coefficients.

The quantity  $\tilde{g}^{(1)}_1$ has an asymptotic expansion with respect to the lattice spacing analogous to the one of the  renormalisation constants:
\begin{eqnarray}
\tilde{g}_1^{(1)}(L/a,\theta)&\sim&\sum_{n=0}^{\infty}\bigg(\frac{a}{L}\bigg)^n\{r^{g_1}_n(\theta)+s^{g_1}_n(\theta)\ln(L/a)\}\,.
\label{asymptg1}
\end{eqnarray}
The divergent term that survives in the continuum limit is proportional to $s^{g_1}_0\equiv-4\gamma^{(0)}_\zeta$ where 
$\gamma^{(0)}_\zeta$ is the anomalous dimension of the boundary fields (see~\req{eq:adm_boundary}). 
The term $r^{g_1}_0$ represents the finite part in the continuum limit. We can thus write:
\begin{eqnarray}
\tilde{g}_1^{(1)}(L/a,\theta)&=&r^{g_1}_0(\theta)-4\gamma_\zeta^{(0)}\ln(L/a)+O\left((a/L)^2\right)\,.
\label{g1asymp}
\end{eqnarray}
Analogously, for the boundary bilinears with open spatial indices we have:
\begin{eqnarray}
\hat{l}_1&=&l^{(0)}_1 + g^{2}_{\rm R}\biggl\{\sum_{n} l^{(1)}_{1,n} + m^{(1)}_{\rm cr} l^{(0)}_{1,m_0} + z^{(1)}_fl^{(0)}_{1,z_f} + d^{(1)}_s l^{(0)}_{1,d_s} +\bar{d}^{(1)}_sl^{(0)}_{1,\bar{d}_s}+4Z^{(1)}_\zeta l^{(0)}_1\biggr\} + O(g^{4}_{\rm R})\nonumber\\
&\equiv&l^{(0)}_1\left\{1 + g^{2}_{\rm R}\big(\tilde{l}^{(1)}_1+4Z^{(1)}_\zeta \big)\right\} + O(g^{4}_{\rm R})\,.
\end{eqnarray} 
We extract the finite part of the correlator in the continuum limit by using the asymptotic formula:
\begin{eqnarray}
\tilde{l}_1^{(1)}(L/a,\theta)&=&r^{l_1}_0(\theta)-4\gamma_\zeta^{(0)}\ln(L/a)+O\left((a/L)^2\right)\,.
\label{l1asymp}
\end{eqnarray}
\FloatBarrier
\subsection{Boundary-to-bulk correlation functions}
In the same way we can expand the correlation functions of the point-split vector current and we find:
\begin{eqnarray}
\hat{g}_{\widetilde{V}}(x_0)&=&g^{(0)}_{\widetilde{V}}(x_0) + g^{2}_{\rm R}\biggl\{\sum_{n} g^{(1)}_{{\widetilde{V}},n}(x_0) + m^{(1)}_{\rm cr}g^{(0)}_{{\widetilde{V}},m_0}(x_0) + z^{(1)}_fg^{(0)}_{{\widetilde{V}},z_f}(x_0) + d^{(1)}_s g^{(0)}_{{\widetilde{V}},d_s}(x_0) +\nonumber\\
&&\qquad\qquad\qquad+\,\bar{d}^{(1)}_sg^{(0)}_{{\widetilde{V}},\bar{d}_s}(x_0)+2Z^{(1)}_\zeta g^{(0)}_{\widetilde{V}}(x_0)\biggr\} + O(g^{4}_{\rm R})\nonumber\\
&\equiv&g^{(0)}_{\widetilde{V}}(x_0)\left\{1 + g^{2}_{\rm R}\bigg(\tilde{g}^{(1)}_{\widetilde{V}}(x_0)+2Z^{(1)}_\zeta \bigg)\right\} + O(g^{4}_{\rm R})\,.
\end{eqnarray}
We extract the finite part of the correlator at $x_0=T/2$ in the continuum limit by using the asymptotic formula:
\begin{eqnarray}
\tilde{g}_{\widetilde{V}}^{(1)}(T/2,\theta)&=&r_0^{g_{\widetilde{V}}}(\theta)-2\gamma_\zeta^{(0)}\ln(L/a)+O\left((a/L)^2\right)\,.
\label{gVasymp}
\end{eqnarray}

\begingroup
	\captionsetup[subfigure]{labelformat=empty}
	\setlength{\unitlength}{0.4cm}
	\begin{figure}[h!]
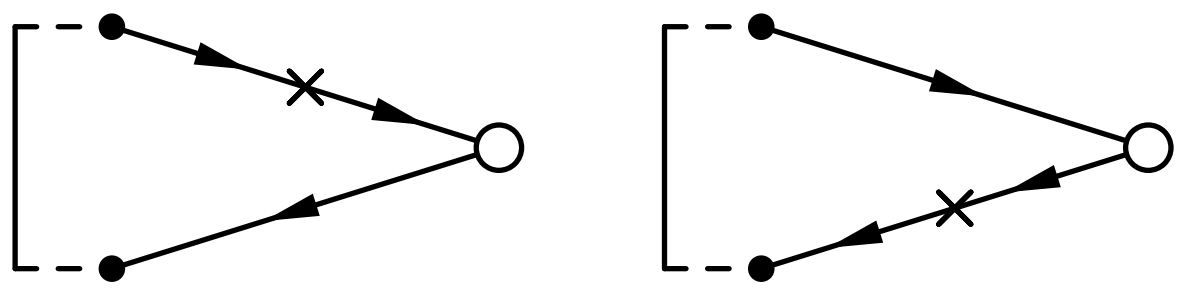

		\centering
		\subfloat[]{				
	\diagramPanel{15}}\hspace{7mm}
\vspace{0.3cm}
\subfloat[]{		
	\diagramPanel{16}}
\caption{Feynman diagrams of the mass and boundary counterterms of $g_{\widetilde{V}}$ and $l_{\widetilde{V}}$. White dots mark the bulk insertions and crosses the counterterm insertions.}
\label{fig:current_counterterms}
\end{figure}
\endgroup
\begingroup
	\captionsetup[subfigure]{labelformat=empty}
	\setlength{\unitlength}{0.4cm}
	\begin{figure}[h!]
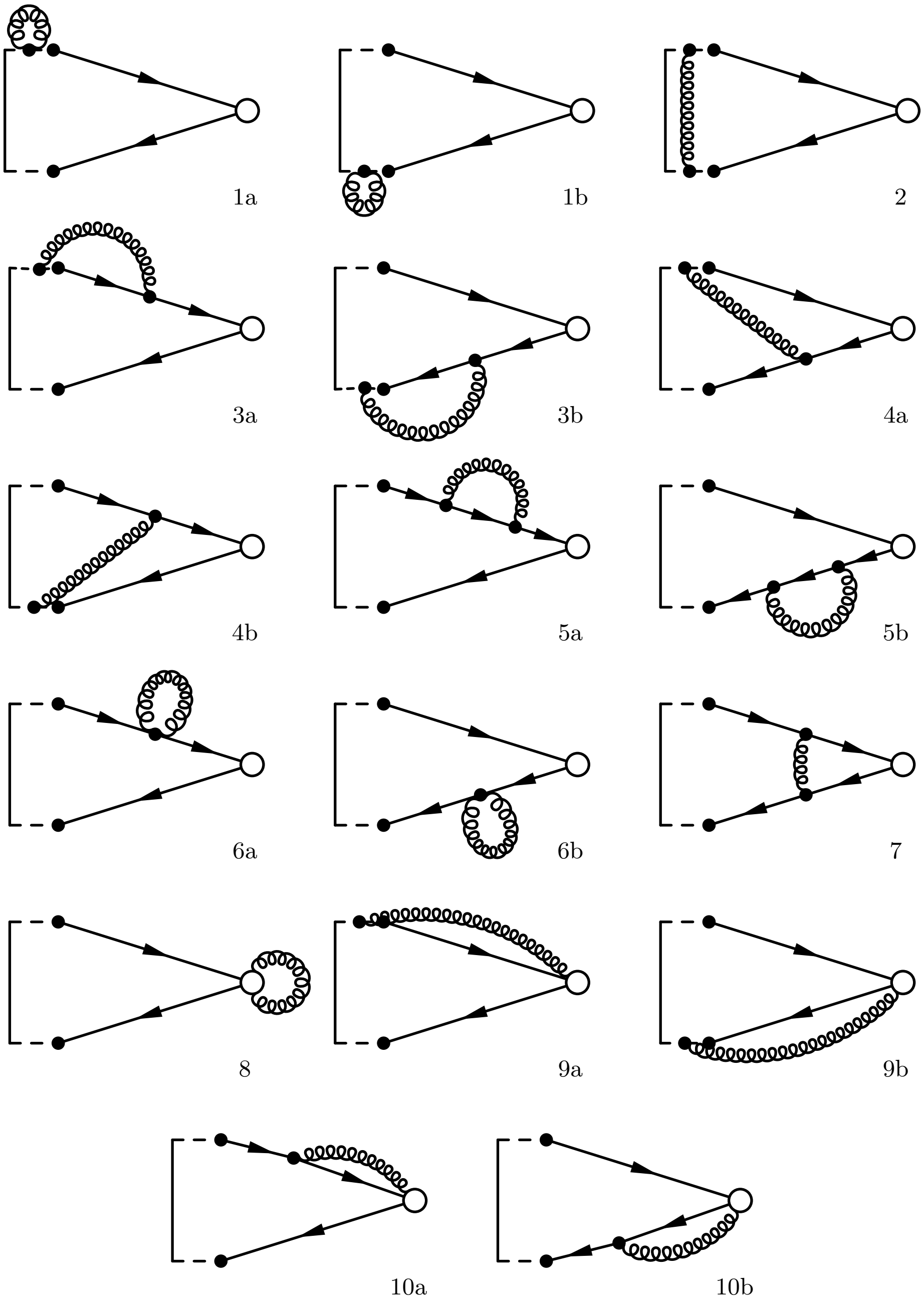

		\centering
		\subfloat[\hspace{3cm}1a]{		
			\diagramPanel{17}
		}\hspace{7mm}
		\subfloat[\hspace{3cm}1b]{		
			\diagramPanel{18}}\hspace{7mm}
		\subfloat[\hspace{3cm}2]{		
			\diagramPanel{19}}\\
		\vspace{0.3cm}
		\subfloat[\hspace{3cm}3a]{		
			\diagramPanel{20}}\hspace{7mm}
			\subfloat[\hspace{3cm}3b]{		
			\diagramPanel{21}}\hspace{7mm}
		\subfloat[\hspace{3cm}4a]{		
			\diagramPanel{22}}\\
		\vspace{0.3cm}
		\subfloat[\hspace{3cm}4b]{		
			\diagramPanel{23}}\hspace{7mm}
		\subfloat[\hspace{3cm}5a]{		
			\diagramPanel{24}}\hspace{7mm}
		\subfloat[\hspace{3cm}5b]{		
			\diagramPanel{25}}\\
		\vspace{0.3cm}
		\subfloat[\hspace{3cm}6a]{		
			\diagramPanel{26}}\hspace{7mm}
		\subfloat[\hspace{3cm}6b]{		
			\diagramPanel{27}}\hspace{7mm}
		\subfloat[\hspace{3cm}7]{		
			\diagramPanel{28}}\\
		\vspace{0.3cm}
		\subfloat[\hspace{3cm}8]{		
			\diagramPanel{29}}\hspace{7mm}
		\subfloat[\hspace{3cm}9a]{		
			\diagramPanel{30}}\hspace{7mm}
		\subfloat[\hspace{3cm}9b]{		
			\diagramPanel{31}}\\
		\vspace{0.3cm}
		\subfloat[\hspace{3cm}10a]{		
			\diagramPanel{32}}\hspace{7mm}
		\subfloat[\hspace{3cm}10b]{		
			\diagramPanel{33}}
		\caption{One-loop Feynman diagrams for $g_{\widetilde{V}}$ and $l_{\widetilde{V}}$.}\label{g_tV_corr}
	\end{figure}
\endgroup

\noindent Analogously:
\begin{eqnarray}
\hat{l}_{\widetilde{V}}(x_0)&=&l^{(0)}_{\widetilde{V}}(x_0) + g^{2}_{\rm R}\biggl\{\sum_{n} l^{(1)}_{{\widetilde{V}},n}(x_0) + m^{(1)}_{\rm cr}l^{(0)}_{{\widetilde{V}},m_0}(x_0) + z^{(1)}_fl^{(0)}_{{\widetilde{V}},z_f}(x_0) + d^{(1)}_s l^{(0)}_{{\widetilde{V}},d_s}(x_0) +\nonumber\\
&&\qquad\qquad\qquad+\bar{d}^{(1)}_sl^{(0)}_{{\widetilde{V}},\bar{d}_s}(x_0)+2Z^{(1)}_\zeta l^{(0)}_{\widetilde{V}}(x_0)\biggr\} + O(g^{4}_{\rm R})\nonumber\\
&\equiv&l^{(0)}_{\widetilde{V}}(x_0)\left\{1 + g^{2}_{\rm R}\bigg(\tilde{l}^{(1)}_{\widetilde{V}}(x_0)+2Z^{(1)}_\zeta \bigg)\right\} + O(g^{4}_{\rm R})\,.
\end{eqnarray}
We extract the finite part of the correlator at $x_0=T/2$ in the continuum limit by using the asymptotic formula:
\begin{eqnarray}
\tilde{l}_{\widetilde{V}}^{(1)}(T/2,\theta)&=&r_0^{l_{\widetilde{V}}}(\theta)-2\gamma_\zeta^{(0)}\ln(L/a)+O\left((a/L)^2\right)\,.
\label{lVasymp}
\end{eqnarray}
The Feynman diagrams of the point-split correlators are depicted in Figure \ref{g_tV_corr}.
\FloatBarrier
\subsection{Perturbative expansion of the four-quark correlation functions}
The four-quark correlation functions have a perturbative expansion:
\begin{align}
\mathcal{G}_i(T/2,\theta)&=\mathcal{G}^{(0)}_i(T/2,\theta)+g^2_{\rm R}\mathcal{G}^{(1)}_i(T/2,\theta)+O(g^4_{\rm R}),
\label{Gpert}\\
\mathcal{L}_i(T/2,\theta)&=\mathcal{L}^{(0)}_i(T/2,\theta)+g^2_{\rm R}\mathcal{L}^{(1)}_i(T/2,\theta)+O(g^4_{\rm R}),
\label{Lpert}
\end{align}
with $\mathcal{G}^{(0)}_i\equiv\mathcal{G}_i|_{g^2_{\rm R}=0}$ and
$\mathcal{L}^{(0)}_i\equiv\mathcal{L}_i|_{g^2_{\rm R}=0}$.
The quantities  $\mathcal{G}^{(1)}_i$ and $\mathcal{L}^{(1)}_i$ have an asymptotic expansion with respect to the lattice spacing analogous to the one of the  renormalisation constants:
\begin{eqnarray}
\mathcal{G}^{(1)}_i(T/2,\theta)&\sim&\sum_{n=0}^{\infty}\bigg(\frac{a}{L}\bigg)^n\{r^{\mathcal{G}}_{n,i}(\theta)+s^{\mathcal{G}}_{n,i}(\theta)\ln(L/a)\}\,,\nonumber\\
\mathcal{L}^{(1)}_i(T/2,\theta)&\sim&\sum_{n=0}^{\infty}\bigg(\frac{a}{L}\bigg)^n\{r^{\mathcal{L}}_{n,i}(\theta)+s^{\mathcal{L}}_{n,i}(\theta)\ln(L/a)\}\ .
\label{asymptGL}
\end{eqnarray}
\noindent We construct the matrix $\mathcal{H}_{ij}$ from $\mathcal{G}_i(T/2,\theta_j)$ and $\mathcal{L}_i(T/2,\theta_j)$ as explained above~\req{Aij}. Its perturbative expansion can be written in a way completely analogous to those of bilinears: 
\begin{eqnarray}
\hat{\mathbfcal{H}}&=&\mathbfcal{H}^{(0)} + g^{2}_{\rm R}\biggl\{\sum_{n} \mathbfcal{H}^{(1)}_{n} + m^{(1)}_{\rm cr}\mathbfcal{H}^{(0)}_{m_0} +z^{(1)}_f\mathbfcal{H}^{(0)}_{z_f}+\nonumber \\ 
&+& d^{(1)}_s \mathbfcal{H}^{(0)}_{d_s} + \bar{d}^{(1)}_s\mathbfcal{H}^{(0)}_{\bar{d}_s}+4Z^{(1)}_\zeta \mathbfcal{H}^{(0)} + \mathbfcal{Z}^{(1)}\mathbfcal{H}^{(0)}\biggr\} + O(g^{4}_{\rm R})\nonumber\\
&\equiv&\mathbfcal{H}^{(0)} + g^{2}_{\rm R}\biggl\{\mathbfcal{H}^{(1)}+4Z^{(1)}_\zeta \mathbfcal{H}^{(0)} + \mathbfcal{Z}^{(1)}\mathbfcal{H}^{(0)}\biggr\} + O(g^{4}_{\rm R})\,.
\label{Hpert}
\end{eqnarray}
The Feynman diagrams contributing to the four-quark correlation functions
are of two types. Type A diagrams contain two Dirac traces. They are
products of two-point contractions at a common insertion, summed over its
spatial coordinates, as shown in Figs.~\ref{GA1} and~\ref{GA2}. Type B
diagrams contain a single Dirac trace. They have the same topologies as
type A, with one white dot instead of two, together with the 16 additional
diagrams in Fig.~\ref{GB}.

\begingroup
	\captionsetup[subfigure]{labelformat=empty}
	\setlength{\unitlength}{0.4cm}
	\begin{figure}[!t]
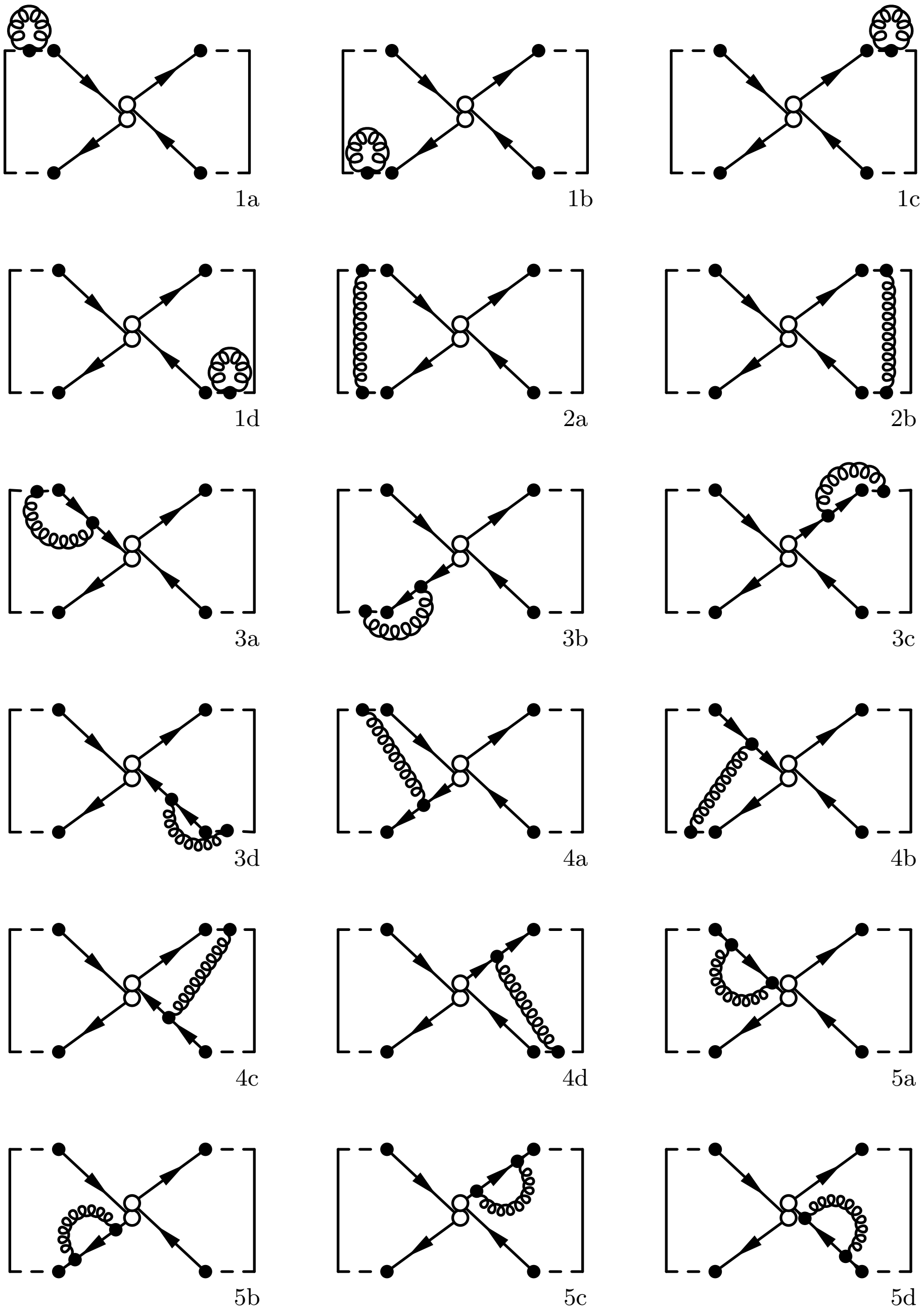

		\centering
		\subfloat[\hspace{3cm}1a]{		
			\diagramPanel{34}
		}\hspace{7mm}
		\subfloat[\hspace{3cm}1b]{		
			\diagramPanel{35}}\hspace{7mm}
		\subfloat[\hspace{3cm}1c]{		
	\diagramPanel{36}}\\
			\vspace{0.3cm}
			\centering
			\subfloat[\hspace{3cm}1d]{		
	\diagramPanel{37}}\hspace{7mm}
		\subfloat[\hspace{3cm}2a]{		
			\diagramPanel{38}}\hspace{7mm} 
	\subfloat[\hspace{3cm}2b]{		
		\diagramPanel{39}}\\
		\vspace{0.3cm} 
		\subfloat[\hspace{3cm}3a]{		
			\diagramPanel{40}}\hspace{7mm}
		\subfloat[\hspace{3cm}3b]{		
			\diagramPanel{41}}\hspace{7mm}
		\subfloat[\hspace{3cm}3c]{		
		\diagramPanel{42}}\\
		\vspace{0.3cm}
		\subfloat[\hspace{3cm}3d]{		
			\diagramPanel{43}}\hspace{7mm}		
		\subfloat[\hspace{3cm}4a]{		
			\diagramPanel{44}}\hspace{7mm}
		\subfloat[\hspace{3cm}4b]{		
			\diagramPanel{45}}\\
			\vspace{0.3cm}
		\subfloat[\hspace{3cm}4c]{		
			\diagramPanel{46}}\hspace{7mm}
		\subfloat[\hspace{3cm}4d]{		
			\diagramPanel{47}}\hspace{7mm}
		\subfloat[\hspace{3cm}5a]{		
			\diagramPanel{48}}\\
			\vspace{0.3cm}
		\subfloat[\hspace{3cm}5b]{		
			\diagramPanel{49}}\hspace{7mm}
		\subfloat[\hspace{3cm}5c]{		
	\diagramPanel{50}}\hspace{7mm}
		\subfloat[\hspace{3cm}5d]{		
	\diagramPanel{51}}
\caption{Feynman diagrams of type A (part 1).}
\label{GA1}
\end{figure}
\endgroup
\begingroup
	\captionsetup[subfigure]{labelformat=empty}
	\setlength{\unitlength}{0.4cm}
	\begin{figure}[!t]
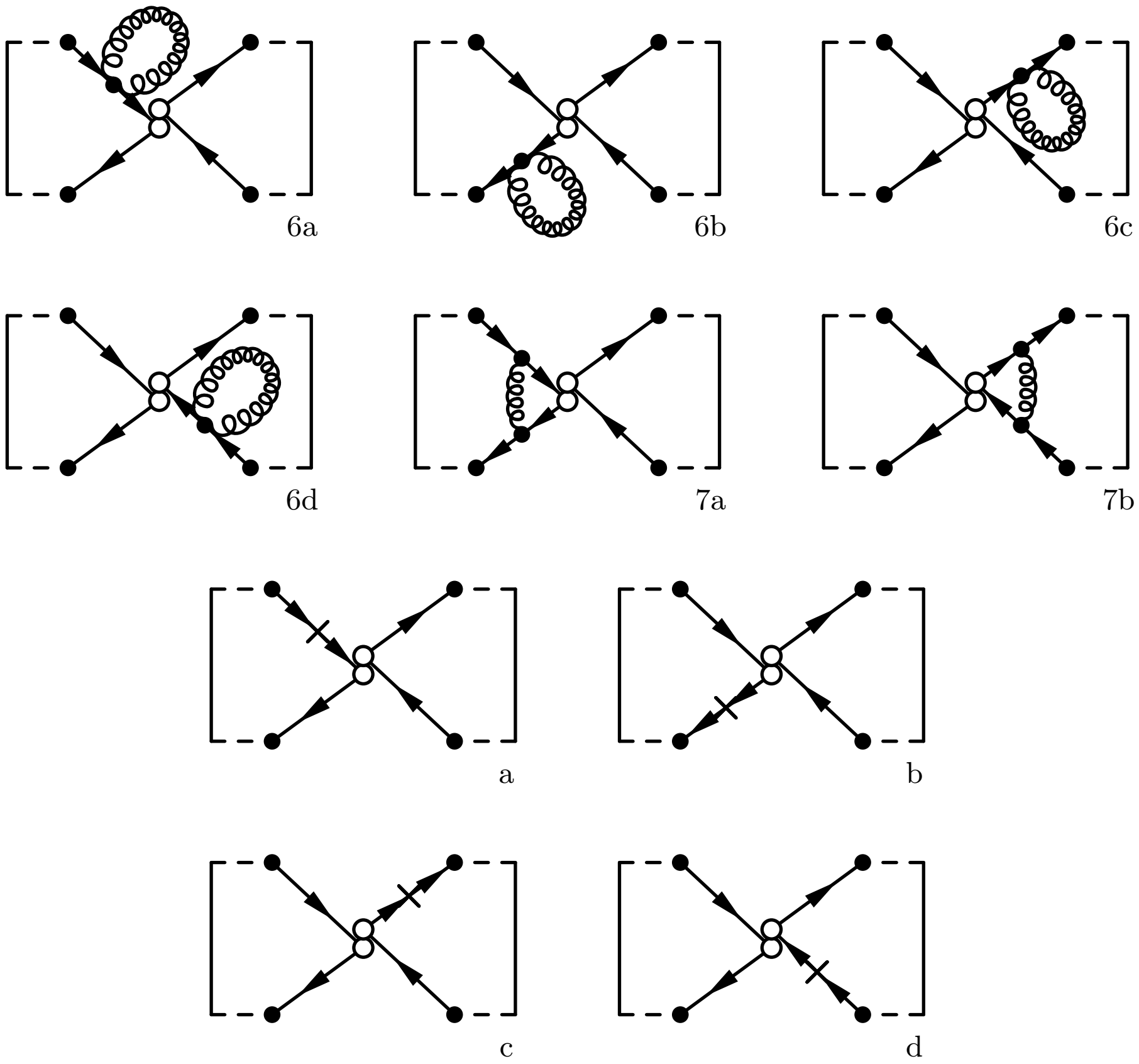

		\centering
		\subfloat[\hspace{3cm}6a]{		
			\diagramPanel{52}}\hspace{7mm}
		\subfloat[\hspace{3cm}6b]{		
			\diagramPanel{53}}\hspace{7mm}
		\subfloat[\hspace{3cm}6c]{		
			\diagramPanel{54}}\\
	\vspace{0.3cm}
			\subfloat[\hspace{3cm}6d]{		
			\diagramPanel{55}}\hspace{7mm}
		\subfloat[\hspace{3cm}7a]{		
			\diagramPanel{56}}\hspace{7mm}
		\subfloat[\hspace{3cm}7b]{		
			\diagramPanel{57}}\\
	\vspace{0.3cm}
\subfloat[\hspace{3cm}a]{		
	\diagramPanel{58}}\hspace{7mm}
\subfloat[\hspace{3cm}b]{		
	\diagramPanel{59}}\\
\vspace{0.3cm}
\subfloat[\hspace{3cm}c]{		
	\diagramPanel{60}}\hspace{7mm}
\subfloat[\hspace{3cm}d]{		
	\diagramPanel{61}}
		\caption{Feynman diagrams of type A (part 2). Diagrams a--d contain the mass and boundary counterterm insertions, marked by crosses.}
		\label{GA2}
	\end{figure}
\endgroup
\begingroup
	\captionsetup[subfigure]{labelformat=empty}
	\setlength{\unitlength}{0.4cm}
	\begin{figure}[!t]
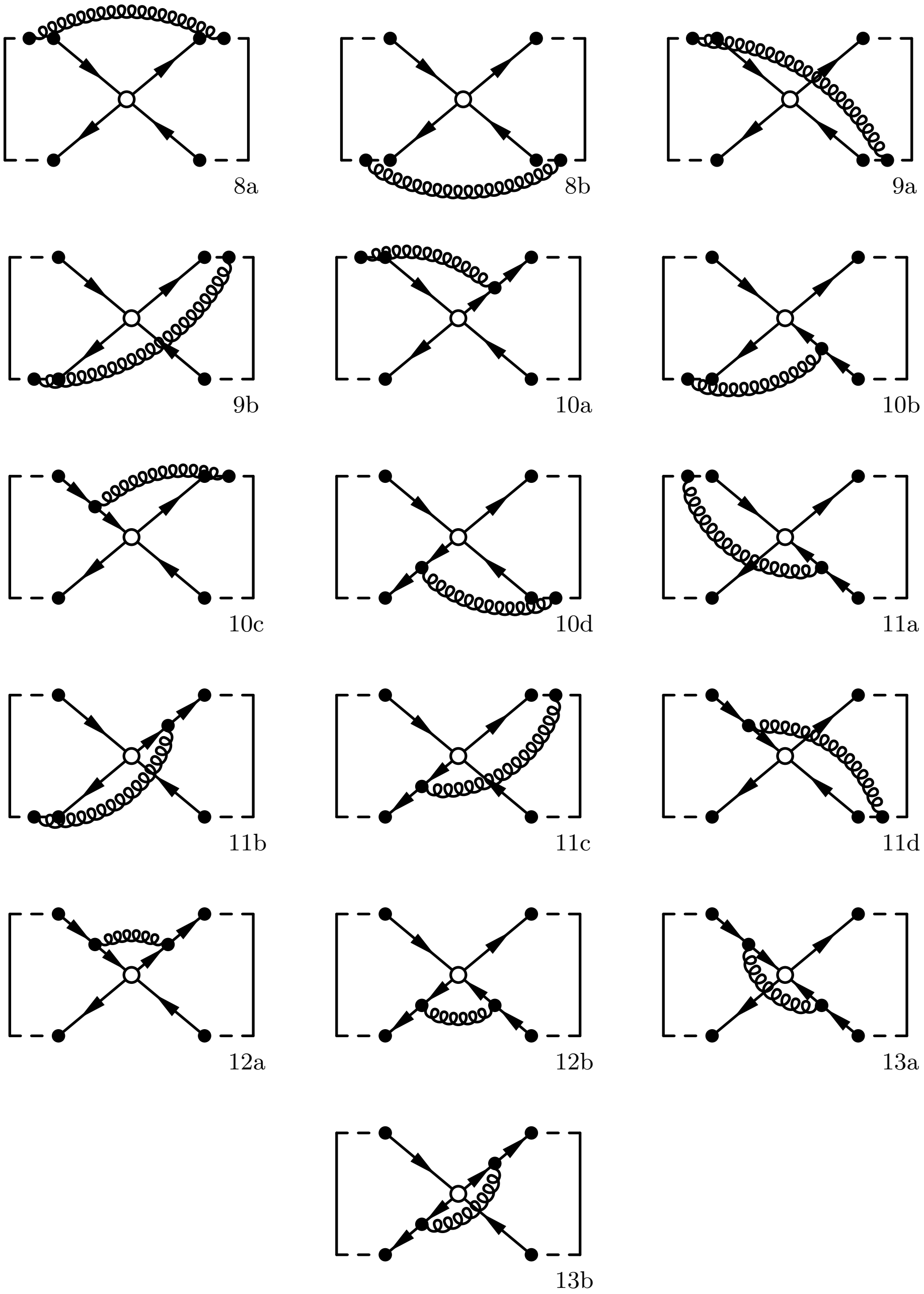

		\centering
		\subfloat[\hspace{3cm}8a]{		
			\diagramPanel{62}
		}\hspace{7mm}
		\subfloat[\hspace{3cm}8b]{		
			\diagramPanel{63}}\hspace{7mm}
		\subfloat[\hspace{3cm}9a]{		
			\diagramPanel{64}}\\
		\vspace{0.3cm}
		\centering
		\subfloat[\hspace{3cm}9b]{		
			\diagramPanel{65}}\hspace{7mm}
		\subfloat[\hspace{3cm}10a]{		
			\diagramPanel{66}}\hspace{7mm} 
		\subfloat[\hspace{3cm}10b]{		
			\diagramPanel{67}}\\
		\vspace{0.3cm} 
		\subfloat[\hspace{3cm}10c]{		
			\diagramPanel{68}}\hspace{7mm}
		\subfloat[\hspace{3cm}10d]{		
			\diagramPanel{69}}\hspace{7mm}
		\subfloat[\hspace{3cm}11a]{		
			\diagramPanel{70}}\\
		\vspace{0.3cm}
		\subfloat[\hspace{3cm}11b]{		
			\diagramPanel{71}}\hspace{7mm}		
		\subfloat[\hspace{3cm}11c]{		
			\diagramPanel{72}}\hspace{7mm}
		\subfloat[\hspace{3cm}11d]{		
			\diagramPanel{73}}\\
		\vspace{0.3cm}
		\subfloat[\hspace{3cm}12a]{		
			\diagramPanel{74}}\hspace{7mm}
		\subfloat[\hspace{3cm}12b]{		
			\diagramPanel{75}}\hspace{7mm}
		\subfloat[\hspace{3cm}13a]{		
			\diagramPanel{76}}\\
		\vspace{0.3cm}
		\subfloat[\hspace{3cm}13b]{		
			\diagramPanel{77}}
		\caption{Additional Feynman diagrams of type B.}
		\label{GB}
	\end{figure}
\endgroup

The quantity  $\mathbfcal{H}^{(1)}$ has an asymptotic expansion with respect to the lattice spacing analogous to the one of the  renormalisation constants:
\begin{eqnarray}
\mathbfcal{H}^{(1)}&\sim&\sum_{n=0}^{\infty}\bigg(\frac{a}{L}\bigg)^n\{\mathbf{r}^{\mathcal{H}}_n+\mathbf{s}^{\mathcal{H}}_n\ln(L/a)\}\,,
\label{asymptH}
\end{eqnarray}
where the divergent term that survives in the continuum limit is proportional to 
\[
\mathbf{s}^{\mathcal{H}}_0\equiv-4\gamma^{(0)}_\zeta\mathbfcal{H}^{(0)}-\boldsymbol{\gamma}^{(0)}\mathbfcal{H}^{(0)}\,,
\]
where $\boldsymbol{\gamma}^{(0)}$ is the anomalous dimension matrix of the four fermion operators (see Eqs.~\eqref{eq:gamma0_plus} and~\eqref{eq:gamma0_minus}) while the term $\mathbf{r}^{\mathcal{H}}_0$ represents the finite part in the continuum limit. We can thus write:
\begin{eqnarray}
\mathbfcal{H}^{(1)}&=&\mathbf{r}_0^{\mathcal{H}}-\big(4\gamma^{(0)}_{\zeta}\mathbfcal{H}^{(0)}+\boldsymbol{\gamma}^{(0)}\mathbfcal{H}^{(0)}\big)\ln(L/a)+O\left((a/L)^2\right)\,.
\label{Hasymptotic}
\end{eqnarray}

\noindent $\mathbfcal{H}^{(0)}$ may thus be built by using $\mathcal{G}^{(0)}_i(T/2,\theta_j)$ and $\mathcal{L}^{(0)}_i(T/2,\theta_j)$ while $\mathbf{r}_0^{\mathcal{H}}$ by using $r^{\mathcal{G}}_{0,i}(\theta_j)$ and $r^{\mathcal{L}}_{0,i}(\theta_j)$.

\FloatBarrier
\subsection{Perturbative expansion of the renormalisation conditions}
In this section we derive the perturbative expansions of the $\chi$SF renormalisation conditions. For the $4$-quark correlators we use the expansion in Eqs.~\eqref{Gpert}--\eqref{Lpert}. Recalling that
\begin{align}
\mathcal{Z}^{(1)}_{ij}=-\sum_{k}\mathcal{A}^{(1)}_{ik}\bigg(\mathcal{A}^{(0)}\bigg)^{-1}_{kj}\,,
\end{align}
we need to obtain the perturbative expansion of $\mathcal{A}_{ij}$. We first write the perturbative expansion of $1/\cN_j$:
\begin{eqnarray}
\frac{1}{\cN_{j}}&=&1-g^2_{\rm R}\big[\alpha^1_j \tilde{g}^{(1)}_1(\theta_j)+\!\alpha^2_j \tilde{l}^{(1)}_1(\theta_j) + 2\alpha^3_j\tilde{g}^{(1)}_{\widetilde{V}}(\theta_j) + 2(1-\alpha^1_j-\alpha^2_j-\alpha^3_j)\tilde{l}^{(1)}_{\widetilde{V}}(\theta_j)\big]+O(g^4_{\rm R})\nonumber\\
&\equiv&1-g^2_{\rm R}{\cN}^{(1)}_{j}+O(g^4_{\rm R})\,.
\end{eqnarray}
Using the asymptotic formulas \req{g1asymp}, \eqref{l1asymp}, \eqref{gVasymp}, \eqref{lVasymp} we obtain the corresponding asymptotic formula for ${\cN}_{j}^{(1)}(L/a)$:
\begin{eqnarray}
{\cN}_{j}^{(1)}(L/a)&=&\alpha^1_j r^{g_1}_0(\theta_j)+\alpha^2_j r^{l_1}_0(\theta_j)+2\alpha^3_j r_0^{g_{\widetilde{V}}}(\theta_j)+2(1-\alpha^1_j-\alpha^2_j-\alpha^3_j) r^{l_{\widetilde{V}}}_0(\theta_j)-\nonumber\\
&&-4\gamma_\zeta^{(0)}\ln(L/a)+O\left((a/L)^2\right).
\label{calN}
\end{eqnarray}
Here and below, $r_0^{g_1}$, $r_0^{l_1}$, $r_0^{g_{\widetilde V}}$ and
$r_0^{l_{\widetilde V}}$ refer to the flavour channels used in
Eq.~\eqref{eq:normalization}, i.e.\ $g_1^{ud}$, $l_1^{ud}$,
$g_{\widetilde V}^{ud}$ and $l_{\widetilde V}^{uu}$, as in Table~\ref{tab:rrr}.
The perturbative expansion of $\mathcal{A}_{ij}$ reads then
\begin{eqnarray}
\mathcal{A}_{ij}&=&\mathcal{A}^{(0)}_{ij}+g^2_{\rm R}\mathcal{A}^{(1)}_{ij}+O(g^4_{\rm R})=\mathcal{H}^{(0)}_{ij}+g^2_{\rm R}\bigg\{\mathcal{H}^{(1)}_{ij}-\mathcal{H}^{(0)}_{ij}{\cN}^{(1)}_{j}\bigg\}+O(g^4_{\rm R})\,,
\end{eqnarray}
(notice that $\mathcal{A}^{(0)}_{ij}=\mathcal{H}^{(0)}_{ij}$).

The matrix of renormalisation constants is therefore given by:
\begin{eqnarray}
\mathcal{Z}^{(1)}_{ij}&=&\sum_{k}\bigg\{\mathcal{H}^{(0)}_{ik}{\cN}^{(1)}_{k}-\mathcal{H}^{(1)}_{ik}\bigg\}\big(\mathcal{H}^{(0)}\big)^{-1}_{kj}\,.
\label{RenConst}
\end{eqnarray}
In the case of $\mathcal{Q}_1$ this reduces to the explicit expression:
\begin{align}
\mathcal{Z}^{(1)}_{11}={\cN}^{(1)}_{1}-\frac{\mathcal{H}^{(1)}_{11}}{\mathcal{H}^{(0)}_{11}}\,,
\end{align}
while for the operators ${\mathcal{Q}_2,\,\mathcal{Q}_3}$ (respectively ${\mathcal{Q}_4,\,\mathcal{Q}_5}$) that mix under renormalisation we have a $2\times2$ matrix expression with $i,j,k\in\{2,3\}$ (respectively $i,j,k\in\{4,5\}$). 

Using the asymptotic formulas~\req{Hasymptotic},~\eqref{calN} we obtain:
\begin{eqnarray}
\mathcal{Z}^{(1)}_{ij}&=&\sum_{k}\bigg\{\mathcal{H}^{(0)}_{ik}\Big(\alpha^1_k r^{g_1}_0(\theta_k)+\alpha^2_k r^{l_1}_0(\theta_k)+2\alpha^3_k r_0^{g_{\widetilde{V}}}(\theta_k)+2(1-\alpha^1_k-\alpha^2_k-\alpha^3_k)r^{l_{\widetilde{V}}}_0(\theta_k)\Big)\nonumber\\
&&-r_{0,ik}^{\mathcal{H}}\bigg\} \big(\mathcal{H}^{(0)}\big)^{-1}_{kj}+\gamma^{(0)}_{ij}\ln(L/a)+O\left((a/L)^2\right).
\label{Zasymp}
\end{eqnarray}

\subsection{Continuum finite parts of the correlators}
\label{sec:finite_correlators}
We extract the finite parts at fixed geometry and twist using the
Symanzik expansion in integer powers of $1/\ell$, with $\ell=L/a$.
At one loop each $1/\ell^k$ term is accompanied by a
$(\ln\ell)/\ell^k$ term~\cite{b2016chiral}.
Automatic bulk $O(a)$ improvement and boundary improvement remove the
linear terms. Higher odd powers
are retained, as allowed by boundary effects~\cite{CamposPlasencia:2023tensor}.
Appendix~\ref{app:tree_cubic} derives a nonzero cubic term for the free
boundary correlator on the tuning trajectory used here.

Let $h(\ell)$ denote a one-loop-to-tree bilinear ratio or a one-loop
four-fermion correlator, after subtracting its known leading logarithm.
We fit these quantities to
\begin{align}
h(\ell)=r^h_0+\sum_{k=2}^{4}
 \frac{r^h_k+s^h_k\ln\ell}{\ell^k},
\label{eq:central_loop_fit}
\end{align}
and the tree-level correlators themselves, not divided by any tree-level
value, to
\begin{align}
h^{(0)}(\ell)=t^h_0+\sum_{k=2}^{5}\frac{t^h_k}{\ell^k}.
\label{eq:central_tree_fit}
\end{align}
These fits have seven and five coefficients, respectively. We use
unweighted complex least squares on the 19 lattice sizes
$\ell=12,14,\ldots,48$.

To assess the truncation, we repeat the one-loop fits with upper powers
$k=3$ and $5$, and the tree-level fits with upper power $k=6$.
Each truncation, including the central one, is also fitted with
$\ell_{\min}=16,20,24$ and $\ell_{\max}=48$.
The quoted fit sensitivity is the largest modulus of the intercept shift
among these choices, relative to the central fit on $12\leq\ell\leq48$.
For the products quoted in Table~\ref{tab:bilinear_results}, both intercepts
are varied independently over these choices.
The table parentheses give this sensitivity, rounded upwards to two
significant digits in the last quoted places. The one-loop results use
the central values of the counterterm coefficients in Table~\ref{coeff}.
Appendix~\ref{app:counterterm_inputs} gives the dependence on them.

The fitted correlator coefficients determine the one-loop matching
coefficients through Eq.~\eqref{Zasymp},
\begin{eqnarray}
r_{0,ij}&=&\sum_{k}\bigg\{\mathcal{H}^{(0)}_{ik}\Big(\alpha^1_k r^{g_1}_0(\theta_k)+\alpha^2_k r^{l_1}_0(\theta_k)+2\alpha^3_k r_0^{g_{\widetilde{V}}}(\theta_k)+\nonumber\\
&&+2(1-\alpha^1_k-\alpha^2_k-\alpha^3_k)r^{l_{\widetilde{V}}}_0(\theta_k)\Big)-r_{0,ik}^{\mathcal{H}}\bigg\}\big(\mathcal{H}^{(0)}\big)^{-1}_{kj}\,.
\label{Zfinite}
\end{eqnarray}

Table~\ref{tab:rrr} reports the continuum finite parts and tree-level
four-fermion correlators for $\theta=0$ and $0.5$. The numerical calculation uses
$N=3$, $c_{\rm sw}=c_{\rm t}=1$, $d_s^{(0)}=1/2$, $\bar d_s=0$, $T=L$ and $x_0=T/2$.
The extrapolations are discussed in Sec.~\ref{sec:correlator_results}
and shown in Appendix~\ref{app:correlator_plots}.
We computed 60 correlator quantities at each order, counting both twists.
Channels that vanish by symmetry were also computed as checks.

\subsection{Correlator conventions}
\label{sec:current_repair}
Tables~\ref{tab:rrr} and~\ref{tab:bilinear_results} give the tree-level
coefficients and one-loop finite parts at both twists. The bilinears
include all normalisation channels entering Eq.~\eqref{eq:normalization}.

The four-fermion results use the $uuud$ correlators defined in
Eq.~\eqref{eq:XSF_4f_corrs}, with upper and lower sources $uu$ and $du$.
The same flavour and phase convention is used in the theoretical
construction, the numerical tables and the plots.
The operator combinations are $(A\pm B)/2$, consistently with
Eq.~\eqref{eq:gen_4f}, and the tensor normalisation is that of
Eq.~\eqref{eq:tensor_normalisation}. Since the corresponding SF correlators
are real, Eq.~\eqref{eq:uuud_correlator_rotation} makes the continuum
$\mathcal G_i^\pm$ and $\mathcal L_i^\pm$ purely imaginary. Across the fitted
lattice sizes their real parts are consistent with zero at the level of
$10^{-13}$ at both orders. We therefore display their imaginary parts, without dividing
by the tree-level correlator.

The bilinear normalisation channels considered in Table~\ref{tab:rrr} are
$g_1^{ud}$, $l_1^{ud}$, $g_{\widetilde V}^{ud}$ and $l_{\widetilde V}^{uu}$.
We quote the real part of the finite coefficient of each
one-loop-to-tree ratio.
Table~\ref{tab:bilinear_results} also gives
the tree-level values and the other nonzero bilinears in both flavour channels.
The one-loop coefficient includes the mass and boundary counterterm insertions.
In Table~\ref{tab:bilinear_results}, the one-loop columns contain the finite parts
of the correlators not divided by their tree-level values, with the indicated real or imaginary
component used at both orders.

\begin{table}[!t]
\centering
\begingroup
\small
\setlength{\tabcolsep}{3pt}
\renewcommand{\arraystretch}{1.12}
\begin{tabular}{|c|r|r||c|r|r|}
\hline\hline
 & $\theta=0$ & $\theta=0.5$ & & $\theta=0$ & $\theta=0.5$ \\\hline\hline
\multicolumn{6}{|c|}{\textbf{Bilinear ratios: one-loop finite parts}} \\\hline
$r_0^{g_1^{ud}}$ & $-0.4226666(22)$ & $-0.2167480(21)$ & $r_0^{l_1^{ud}}$ & $-0.4226666(21)$ & $-0.2251698(69)$ \\\hline
$r_0^{g_{\widetilde V}^{ud}}$ & $-0.3780023(11)$ & $-0.1702278(14)$ & $r_0^{l_{\widetilde V}^{uu}}$ & $-0.2444274(17)$ & $-0.1350709(19)$ \\\hline
\multicolumn{6}{|c|}{\textbf{Four-fermion $+$ sector: one-loop finite parts}} \\\hline
$\operatorname{Im} r_{0,1}^{\mathcal{G},+}$ & $12.119830(63)$ & $0.214134(23)$ & $\operatorname{Im} r_{0,1}^{\mathcal{L},+}$ & $-4.643889(62)$ & $-1.119073(38)$ \\\hline
$\operatorname{Im} r_{0,2}^{\mathcal{G},+}$ & $-7.624109(13)$ & $-0.750724(16)$ & $\operatorname{Im} r_{0,2}^{\mathcal{L},+}$ & $-5.437719(56)$ & $0.734081(19)$ \\\hline
$\operatorname{Im} r_{0,3}^{\mathcal{G},+}$ & $-0.745163(71)$ & $-0.039679(37)$ & $\operatorname{Im} r_{0,3}^{\mathcal{L},+}$ & $1.322556(15)$ & $-0.5265515(35)$ \\\hline
$\operatorname{Im} r_{0,4}^{\mathcal{G},+}$ & $1.026278(59)$ & $0.080258(32)$ & $\operatorname{Im} r_{0,4}^{\mathcal{L},+}$ & $-1.416261(11)$ & $-0.3444678(91)$ \\\hline
$\operatorname{Im} r_{0,5}^{\mathcal{G},+}$ & $0.98910(13)$ & $5.60551(11)$ & $\operatorname{Im} r_{0,5}^{\mathcal{L},+}$ & $-27.37222(17)$ & $-1.53695(11)$ \\\hline
\multicolumn{6}{|c|}{\textbf{Four-fermion $+$ sector: tree level}} \\\hline
$\operatorname{Im}\mathcal{G}_{1}^{+,(0)}$ & $-24$ & $-6.264717$ & $\operatorname{Im}\mathcal{L}_{1}^{+,(0)}$ & $24$ & $14.260907$ \\\hline
$\operatorname{Im}\mathcal{G}_{2}^{+,(0)}$ & $6$ & $-1.4323922$ & $\operatorname{Im}\mathcal{L}_{2}^{+,(0)}$ & $18$ & $3.6990139$ \\\hline
$\operatorname{Im}\mathcal{G}_{3}^{+,(0)}$ & $15$ & $8.4133053$ & $\operatorname{Im}\mathcal{L}_{3}^{+,(0)}$ & $-3$ & $0.7161961$ \\\hline
$\operatorname{Im}\mathcal{G}_{4}^{+,(0)}$ & $-15$ & $-8.4133053$ & $\operatorname{Im}\mathcal{L}_{4}^{+,(0)}$ & $3$ & $2.2823753$ \\\hline
$\operatorname{Im}\mathcal{G}_{5}^{+,(0)}$ & $-36$ & $-39.38279$ & $\operatorname{Im}\mathcal{L}_{5}^{+,(0)}$ & $84$ & $31.921748$ \\\hline
\multicolumn{6}{|c|}{\textbf{Four-fermion $-$ sector: one-loop finite parts}} \\\hline
$\operatorname{Im} r_{0,1}^{\mathcal{G},-}$ & $6.244404(55)$ & $0.674532(14)$ & $\operatorname{Im} r_{0,1}^{\mathcal{L},-}$ & $-4.102912(47)$ & $-1.349182(29)$ \\\hline
$\operatorname{Im} r_{0,2}^{\mathcal{G},-}$ & $-10.74013(11)$ & $-0.137941(42)$ & $\operatorname{Im} r_{0,2}^{\mathcal{L},-}$ & $-3.309082(53)$ & $0.608144(21)$ \\\hline
$\operatorname{Im} r_{0,3}^{\mathcal{G},-}$ & $-3.928861(97)$ & $0.128208(44)$ & $\operatorname{Im} r_{0,3}^{\mathcal{L},-}$ & $-1.322556(15)$ & $-0.331471(12)$ \\\hline
$\operatorname{Im} r_{0,4}^{\mathcal{G},-}$ & $3.64775(11)$ & $-0.168786(50)$ & $\operatorname{Im} r_{0,4}^{\mathcal{L},-}$ & $1.416261(11)$ & $-0.5135543(56)$ \\\hline
$\operatorname{Im} r_{0,5}^{\mathcal{G},-}$ & $-0.98910(13)$ & $7.385213(28)$ & $\operatorname{Im} r_{0,5}^{\mathcal{L},-}$ & $-25.86860(19)$ & $-2.146100(66)$ \\\hline
\multicolumn{6}{|c|}{\textbf{Four-fermion $-$ sector: tree level}} \\\hline
$\operatorname{Im}\mathcal{G}_{1}^{-,(0)}$ & $-12$ & $-3.1323585$ & $\operatorname{Im}\mathcal{L}_{1}^{-,(0)}$ & $12$ & $7.1304537$ \\\hline
$\operatorname{Im}\mathcal{G}_{2}^{-,(0)}$ & $30$ & $10.829468$ & $\operatorname{Im}\mathcal{L}_{2}^{-,(0)}$ & $18$ & $5.6980615$ \\\hline
$\operatorname{Im}\mathcal{G}_{3}^{-,(0)}$ & $21$ & $9.9794845$ & $\operatorname{Im}\mathcal{L}_{3}^{-,(0)}$ & $3$ & $2.2823753$ \\\hline
$\operatorname{Im}\mathcal{G}_{4}^{-,(0)}$ & $-21$ & $-9.9794845$ & $\operatorname{Im}\mathcal{L}_{4}^{-,(0)}$ & $-3$ & $0.7161961$ \\\hline
$\operatorname{Im}\mathcal{G}_{5}^{-,(0)}$ & $36$ & $3.3999326$ & $\operatorname{Im}\mathcal{L}_{5}^{-,(0)}$ & $60$ & $17.66084$ \\\hline
\end{tabular}
\endgroup
\caption{Continuum finite parts and tree-level four-fermion correlators at $T=L$ and $x_0=T/2$. Bilinear loop entries are real finite parts of one-loop-to-tree ratios. Four-fermion entries are imaginary parts in the $uuud$ convention, with the normalisation specified in Sec.~\ref{sec:current_repair}. Parentheses give the fit sensitivity defined in Sec.~\ref{sec:finite_correlators}.}
\label{tab:rrr}
\end{table}

The coefficients in Table~\ref{tab:rrr} and the tree-level matrix
enter Eq.~\eqref{Zfinite}.

\begin{table}[!t]
\centering
\begingroup
\small
\setlength{\tabcolsep}{5pt}
\renewcommand{\arraystretch}{1.15}
\begin{tabular}{|c|c|r|r||r|r|}
\hline\hline
 & & \multicolumn{2}{c||}{Tree-level continuum value} & \multicolumn{2}{c|}{One-loop finite part} \\\hline
Correlator & Part & $\theta=0$ & $\theta=0.5$ & $\theta=0$ & $\theta=0.5$ \\\hline\hline
$g_1^{uu}$ & Re & $3$ & $1.5327325$ & $-1.2679998(65)$ & $-0.3322167(31)$ \\\hline
$l_1^{uu}$ & Re & $3$ & $1.5327325$ & $-1.2679998(61)$ & $-0.3451251(92)$ \\\hline
$l_{\widetilde V}^{uu}$ & Re & $3$ & $1.9404714$ & $-0.7332823(49)$ & $-0.2621012(37)$ \\\hline
$g_{A_0}^{uu}$ & Re & $-3$ & $-1.5327325$ & $0.7846351(54)$ & $0.0824154(30)$ \\\hline
$g_S^{uu}$ & Im & $-3$ & $-2.1443408$ & $0.2336686(91)$ & $0.0226568(60)$ \\\hline
\hline
$g_1^{ud}$ & Re & $3$ & $1.5327325$ & $-1.2679998(64)$ & $-0.3322168(32)$ \\\hline
$l_1^{ud}$ & Re & $3$ & $1.5327325$ & $-1.2679998(61)$ & $-0.345125(11)$ \\\hline
$g_{\widetilde V}^{ud}$ & Im & $-3$ & $-1.5327325$ & $1.1340070(31)$ & $0.2609137(21)$ \\\hline
$g_{V_0}^{ud}$ & Im & $-3$ & $-1.5327325$ & $0.7457177(37)$ & $0.0625325(29)$ \\\hline
$g_P^{ud}$ & Re & $3$ & $2.1443408$ & $-0.1558333(52)$ & $0.0329780(47)$ \\\hline
\hline
\end{tabular}
\endgroup
\caption{Continuum coefficients for the nonzero bilinear channels $uu$ and $ud$ at $T=L$ and $x_0=T/2$. Both orders show the indicated real or imaginary component of the correlator, not divided by its tree-level value. The one-loop finite part is obtained by multiplying the finite ratio coefficient by the continuum tree-level value. Parentheses give the fit sensitivity defined in Sec.~\ref{sec:finite_correlators}.}
\label{tab:bilinear_results}
\end{table}

\section{Continuum extrapolations of the correlators}
\label{sec:correlator_results}

The full set of extrapolations is collected in Appendix~\ref{app:correlator_plots}.
All fits use $T=L$, $x_0=T/2$, $\ell=12,14,\ldots,48$ and the
prescriptions of Sec.~\ref{sec:finite_correlators}. The horizontal axis
is $1/\ell^2$, so the continuum limit lies at the origin.
In Figs.~\ref{fig:xsf-loop-boundary-uu}--\ref{fig:xsf-tree-L-minus-Q345},
left and right columns correspond to
$\theta=0$ and $0.5$. Blue points are the lattice data and coral curves
the central fits. Dashed curves extend the fits beyond $\ell=48$, in
the shaded interval. Open diamonds mark the continuum intercepts.

\subsection{One-loop finite parts}
\label{sec:correlator_loop}

The one-loop plots display the finite quantities obtained by subtracting
the leading logarithm. For the bilinears these are the real parts of
the one-loop-to-tree ratios. For example, the $g_1$ and local-vector
channels show
\[
\operatorname{Re}\left[\frac{g_1^{ud,(1)}}{g_1^{ud,(0)}}
  +4\gamma_\zeta^{(0)}\ln\ell\right],\qquad
\operatorname{Re}\left[\frac{g_{V_0}^{ud,(1)}}{g_{V_0}^{ud,(0)}}
  +2\gamma_\zeta^{(0)}\ln\ell\right].
\]
The coefficient is $4\gamma_\zeta^{(0)}$ for both boundary-to-boundary
channels and $2\gamma_\zeta^{(0)}$ for the currents, with
$\gamma_\zeta^{(0)}$ given in Eq.~\eqref{eq:gamma0_zeta}. For $g_S^{uu}$ and
$g_P^{ud}$ the leading logarithm vanishes, so their ratios are plotted
directly. Logarithms multiplying inverse powers of $\ell$ remain part
of the cutoff dependence in Eq.~\eqref{eq:central_loop_fit}.

For the four-fermion correlators we plot the imaginary part of
\[
\mathbfcal H^{(1)}+
\bigl(4\gamma_\zeta^{(0)}\mathbf1+\boldsymbol\gamma^{(0)}\bigr)
\mathbfcal H^{(0)}(\ell)\ln\ell,
\]
where the matrix notation is that of Sec.~\ref{sec:chisfren}.
This subtraction includes operator mixing and uses the tree-level
correlators at each lattice size. Replacing them by their continuum
limits changes only the cutoff terms.

The $\mathcal G_5^-$ and $\mathcal L_4^+$ panels at $\theta=0.5$ in
Figs.~\ref{fig:xsf-loop-G-minus-Q345} and~\ref{fig:xsf-loop-L-plus-Q345}
illustrate the curvature of the approach to the continuum.
Their intercepts give the finite coefficients in Table~\ref{tab:rrr}.

\subsection{Tree-level correlators}
\label{sec:correlator_tree}

Tree-level extrapolations determine the correlators themselves, not divided
by any tree-level value, using
Eq.~\eqref{eq:central_tree_fit}. At $\theta=0$ the boundary-to-boundary
continuum values are exactly $3$ in both flavour channels, as expected
in the free theory. For $g_1^{ud}$ this follows directly from
$3/\cosh^2(\sqrt{3}\theta)$ in Eq.~\eqref{eq:free_cubic_coefficients}.
The fits reproduce these values. The phases follow the definitions in
Sec.~\ref{sec:ChiSFsetup}. At the same twist, the continuum tree-level
value of $g_{A_0}^{uu}$ is $-3$, while $g_S^{uu}$ and
$g_{\widetilde V}^{ud}$ have value $-3i$.
The four-fermion tree-level limits in Table~\ref{tab:rrr}
provide the matrix entering Eq.~\eqref{Zfinite}, independently of the
one-loop calculation. Their extrapolations and those of the bilinears
are shown in Figs.~\ref{fig:xsf-tree-boundary-uu}--\ref{fig:xsf-tree-L-minus-Q345}.

\FloatBarrier

\section{Step-scaling functions}
\label{sec:ssf_theory}
We now describe the step-scaling construction for the renormalisation
matrices obtained from Eq.~\eqref{Zfinite}.

In order to study the non-perturbative Renormalisation Group running of the four-quark operators one customarily defines the lattice matrix-SSF $\bSigma$ in a finite $(L/a)^3 \times (T/a)$ lattice~\cite{Dimopoulos:2018zef} . Working in the chiral limit, 
at a given bare coupling $g_0$ (i.e. at a given finite UV cutoff $a^{-1}$), $\bSigma$ 
is defined as the following ``ratio" of renormalisation matrices at two renormalisation scales
$\mu = 1/L$ and $\mu/2 = 1/(2L)$: 
\begin{gather}
\bSigma(g_0^2,a/L) \equiv {\boldsymbol \cZ}\left(g_0^2,\frac{2L}{a}\right)\left[{\boldsymbol \cZ}\left(g_0^2,\frac{L}{a}\right)\right]^{-1}\,.
\label{SIGMA}
\end{gather}
This quantity has a well defined continuum limit. For a sequence of lattice sizes $L/a$, we tune the bare coupling $g_0(a)$ (and thus the corresponding lattice spacing $a$) to a sequence of values which correspond to a constant renormalised squared
coupling $g_{\rm R}^2(1/L) = u$. Keeping $u$ fixed implies that the renormalisation scale $\mu = 1/L$ is also held fixed.
We then define the continuum matrix-SSF as
\begin{gather}
\label{eq:ssf_cl}
\bsigma(u) = \lim_{a \to 0} \bSigma(g_0^2,a/L) \Big \vert_{g_{\rm R}^2(1/L) = u} \,\, .
\end{gather}
Thus, the computation of the renormalisation matrices ${\boldsymbol \cZ}$ at a fixed value of the renormalised
squared coupling $u$ and various values of the lattice sizes $L/a$ and $2L/a$, allows for a controlled extrapolation of
the matrix-SSFs to the continuum limit.

We now turn to some practical considerations concerning the extrapolation of $\bSigma(u,a/L)$ to the continuum
limit $a/L \to 0$, which gives $\bsigma(u)$ as defined in \req{eq:ssf_cl}. As explained in Sec.~\ref{sec:ChiSFsetup}, correlation functions such as those defined in Eqs.~\eqref{eq:XSF_4f_corrs} and~\eqref{eq:ratioAij} are not affected, in the $\chi$SF setup, by 
linear discretisation errors once boundary improvement is included.
A leading-power approximation to their continuum approach is
\begin{gather}
\label{eq:Sigma-CL}
\bSigma(u,a/L)\simeq\bsigma(u)+\brho(u)(a/L)^2\, .
\end{gather}
Higher integer powers and logarithmic cutoff terms provide corrections
to this leading-power approximation.
In analogy to ref.~\cite{Sint:1998iq}, its reliability can be studied with
the lowest-order perturbative expression for $\bSigma$, which includes $O(a^2g_{\rm R}^2)$ terms. In general the perturbative series for the operator renormalisation matrices has the form in Eqs.~\eqref{eq:Zpert} and \eqref{asymptZ}
where, in the limit $a/L  \to 0$,
\begin{gather}
{\boldsymbol \cZ}^{(1)}(L/a)  = \mathbf{r}_0 + \bgamma^{(0)} \ln(L/a)  + O((a/L)^2) \,\, .
\end{gather}
It is now easy to see that the one-loop perturbative expression for the matrix-SSF is given by
\begin{gather}
\bSigma(g^2_{\rm R},a/L)=\mathbf{1}+ {\bf k}(L/a) g_{\rm R}^2 + O(g_{\rm R}^4) \,\, ,
\end{gather}
with
\begin{gather}
{\bf k}(L/a) = {\boldsymbol \cZ}^{(1)}(2L/a) - {\boldsymbol \cZ}^{(1)}(L/a) \,\, .
\end{gather}
In the continuum limit ($a/L \to 0$ with $g_{\rm R}^2 = u$ fixed) we have
\begin{gather}
{\bf k}(\infty) = \bgamma^{(0)} \ln(2).
\end{gather}
The quantity
\begin{gather}
\label{eq:def-delta}
\bdelta_k(L/a) \equiv {\bf k}(L/a) [{\bf k}(\infty)]^{-1} - \mathbf{1}
\end{gather}
contains all lattice artefacts at $O(g_{\rm R}^2)$. Its numerical evaluation requires the lattice renormalisation matrices for the chosen scheme.

The ``subtracted'' matrix-SSF, defined as
\begin{gather}
\label{eq:Sigma-tilde}
\tilde{\bSigma}(u,a/L) \equiv \left . \bSigma(u,a/L) \,\,  \Big [ \mathbf{1} + u \ln(2) \bdelta_k(L/a) \bgamma^{(0)} \Big ]^{-1} \right | _{g_{\rm R}^2(1/L)=u}\,,
\end{gather}
has the expansion
$\tilde{\bSigma}(u,a/L)=\mathbf 1+u\bgamma^{(0)}\ln(2)+O(u^2)$
when the full one-loop $\bdelta_k(L/a)$ is used. The subtraction therefore
removes the entire one-loop cutoff dependence, including higher powers
of $a/L$ and logarithmic terms, and preserves the continuum limit $\bsigma$.
This quantity can be used when studying the reliability of the quadratic continuum extrapolations of the non-perturbative SSFs 
$\bSigma(u,a/L)$.

\section{Constructing a scheme: a worked example}
\label{sec:worked_scheme}

In this section we show, step by step, how the results of this paper
determine the one-loop renormalisation matrices and the NLO anomalous
dimensions of a specific $\chi$SF scheme (Sec.~\ref{sec:worked_nlo}),
and how the one-loop cutoff effects of its step-scaling functions are
obtained (Sec.~\ref{sec:worked_cutoff}). The scheme is chosen for
illustration only and is not meant as a recommendation for the
non-perturbative study.

\subsection{One-loop matching and NLO anomalous dimensions}
\label{sec:worked_nlo}

All inputs in this subsection are taken from
Tables~\ref{tab:rrr} and~\ref{tab:worked_inputs}, from the universal
matrices in Eqs.~\eqref{eq:gamma0_plus} and~\eqref{eq:gamma0_minus},
and from the coupling conversion given below. The same steps apply to
any other choice of conditions within the tabulated kinematics.

\subsubsection{Renormalisation conditions}
\label{sec:worked_conditions}
We work at $T=L$ and $x_0=T/2$. In the notation of
Sec.~\ref{sec:chisfren}, we take $\theta_j=0$ for all $j$ and choose
\begin{equation}
\begin{aligned}
 s_1=s_2=s_4&=1, & \vec\alpha_1=\vec\alpha_2=\vec\alpha_4&=(1,0,0),\\
 s_3=s_5&=2, & \vec\alpha_3=\vec\alpha_5&=(0,1,0).
\end{aligned}
\end{equation}
The first column of each mixing pair thus uses $\mathcal G$ and the
second uses $\mathcal L$, and $\mathcal Q_1$ is renormalised with
$\mathcal G$. The normalisation factors in Eq.~\eqref{eq:normalization}
are
\begin{equation}
 \mathcal N_1=\mathcal N_2=\mathcal N_4=\frac{g_1^{ud}(0)}{g_1^{ud,(0)}(0)}\,,\qquad
 \mathcal N_3=\mathcal N_5=\frac{l_1^{ud}(0)}{l_1^{ud,(0)}(0)}\,,
\end{equation}
and for the pair $(\mathcal Q_2,\mathcal Q_3)$ the renormalisation
condition reads
\begin{equation}
\begin{pmatrix}
\mathcal Z_{22}&\mathcal Z_{23}\\
\mathcal Z_{32}&\mathcal Z_{33}
\end{pmatrix}
\begin{pmatrix}
\mathcal G_2/\mathcal N_2 & \mathcal L_2/\mathcal N_3\\
\mathcal G_3/\mathcal N_2 & \mathcal L_3/\mathcal N_3
\end{pmatrix}
=
\begin{pmatrix}
\mathcal G_2/\mathcal N_2 & \mathcal L_2/\mathcal N_3\\
\mathcal G_3/\mathcal N_2 & \mathcal L_3/\mathcal N_3
\end{pmatrix}\bigg|_{g_{\rm R}^2=0},
\end{equation}
with all four-fermion correlators evaluated at $x_0=T/2$ and $\theta=0$.
The pair $(\mathcal Q_4,\mathcal Q_5)$ is treated in the same way, with
$\mathcal N_4$ and $\mathcal N_5$. For $\mathcal Q_1$ the condition is
$\mathcal Z_{11}\,\mathcal G_1/\mathcal N_1
=\mathcal G_1/\mathcal N_1|_{g_{\rm R}^2=0}$.
The same conditions are imposed in both exchange sectors.

\subsubsection{Tree-level matrices}
\label{sec:worked_tree}
The conditions fix $\mathbfcal Z$ only if the tree-level matrices
$\mathbfcal H^{(0)}$ are invertible. All four-fermion correlators are
purely imaginary, so it suffices to consider
$\operatorname{Im}\mathbfcal H^{(0)}$. Reading its entries off
Table~\ref{tab:rrr} gives
\begin{equation}
\begin{aligned}
\operatorname{Im}\mathbfcal H^{\{2|3\},+,(0)}&=\begin{pmatrix}6&18\\15&-3\end{pmatrix},&\qquad
\operatorname{Im}\mathbfcal H^{\{4|5\},+,(0)}&=\begin{pmatrix}-15&3\\-36&84\end{pmatrix},\\
\operatorname{Im}\mathbfcal H^{\{2|3\},-,(0)}&=\begin{pmatrix}30&18\\21&3\end{pmatrix},&\qquad
\operatorname{Im}\mathbfcal H^{\{4|5\},-,(0)}&=\begin{pmatrix}-21&-3\\36&60\end{pmatrix}.
\end{aligned}
\label{eq:worked_tree}
\end{equation}
In both sectors the determinants are $-288$ for the $(2,3)$ block and
$-1152$ for the $(4,5)$ block, and
$\operatorname{Im}\mathcal H^{\pm,(0)}_{11}=-24,\,-12$ for
$\mathcal Q_1^\pm$. The conditions therefore determine all renormalisation
matrices.

\subsubsection{One-loop finite parts}
\label{sec:worked_finite}
The one-loop matching coefficients to the lattice intermediate scheme,
$\mathbf r_0=[\mathbfcal X_\cO^{(1)}]_{\chi{\rm SF;lat}}$, follow from
Eq.~\eqref{Zfinite}. With the above choice of $\vec\alpha_j$ the
normalisation factors contribute
$\mathcal N_1^{(1)}=\mathcal N_2^{(1)}=\mathcal N_4^{(1)}=r_0^{g_1^{ud}}(0)$
and $\mathcal N_3^{(1)}=\mathcal N_5^{(1)}=r_0^{l_1^{ud}}(0)$, apart from the
boundary-field logarithm, which cancels in the ratios $\mathcal A_{ij}$.
In matrix form, the normalisation contribution to Eq.~\eqref{Zfinite}
for the $(2,3)$ block is
$\mathbfcal H^{(0)}\mathbf D\,(\mathbfcal H^{(0)})^{-1}$ with
$\mathbf D=\mathrm{diag}(\mathcal N_2^{(1)},\mathcal N_3^{(1)})$, and
analogously for the $(4,5)$ block. At $\theta=0$ the two finite parts
coincide within the quoted precision (Table~\ref{tab:rrr}), so
$\mathbf D=r_0^{g_1^{ud}}(0)\,\mathbf 1$, and this contribution reduces to
$r_0^{g_1^{ud}}(0)\,\mathbf 1$. Eq.~\eqref{Zfinite} then simplifies to
\begin{equation}
 \mathbf r_0 = r_0^{g_1^{ud}}(0)\,\mathbf 1
 - \operatorname{Im}\mathbf r_0^{\mathcal H}\,
   \big(\operatorname{Im}\mathbfcal H^{(0)}\big)^{-1},
\label{eq:worked_r0}
\end{equation}
where the factors of $i$ in $\mathbf r_0^{\mathcal H}$ and
$\mathbfcal H^{(0)}$ cancel. The first column of
$\operatorname{Im}\mathbf r_0^{\mathcal H}$ contains
$\operatorname{Im}r_{0,i}^{\mathcal G}$ and the second
$\operatorname{Im}r_{0,i}^{\mathcal L}$, both at $\theta=0$. For
$\mathcal Q_1^+$, for example,
\begin{equation}
 r_{0,11}^+
 =r_0^{g_1^{ud}}(0)-
 \frac{\operatorname{Im}r_{0,1}^{\mathcal G,+}(0)}
      {\operatorname{Im}\mathcal G_1^{+,(0)}(0)}
 \simeq -0.42266660-\frac{12.11983015}{-24}
 \simeq 0.08232632 .
\label{eq:worked_scalar}
\end{equation}
The results for all operators are given in the first two numerical
columns of Table~\ref{tab:worked_scheme}. They were obtained from the
unrounded central values underlying Table~\ref{tab:rrr}. Inserting the
rounded entries of the table reproduces them within the quoted
uncertainties. At one loop these coefficients are independent of the
number of sea flavours.

\subsubsection{Matching to a reference scheme}
\label{sec:worked_matching}
To obtain the NLO anomalous dimensions we use Landau-gauge RI-MOM as the
reference scheme, with its anomalous dimensions expressed in the
$\MSbar$ coupling. Following Eq.~\eqref{eq:match_practical}, the
one-loop matching from RI-MOM to the $\chi$SF scheme at the same scale
$\mu=1/L$ is
\begin{equation}
 [\mathbfcal X_\cO^{(1)}]_{\chi{\rm SF;RI}}
 =\mathbf r_0-[\mathbfcal X_\cO^{(1)}]_{\rm RI;lat}\,,
\label{eq:worked_match}
\end{equation}
where the second term, computed for the same lattice action and operator
basis, is listed in Table~\ref{tab:worked_inputs}. For the running coupling we
take the standard SF definition at $\eta=\nu=0$ with fermion twist
$\pi/5$, independently of the twist in the operator conditions. At
$\mu=1/L$, taking $g=g_{\MSbar}$ and $g'=g_{\rm SF}$ in
Eq.~\eqref{eq:schemechange_g} gives~\cite{Sint:1995ch,Palombi:2005zd}
\begin{equation}
\cX_{\rm g}^{(1)}=-\frac{1.25563+0.039863\,N_f}{4\pi}
\simeq -0.10943645 \qquad (N_f=3).
\label{eq:worked_coupling}
\end{equation}
In Landau gauge the term proportional to $\lambda b_0^\lambda$ in
Eq.~\eqref{eq:scheme_change_op} vanishes, and the NLO anomalous dimension
of the $\chi$SF scheme, as a function of the SF coupling, is
\begin{equation}
 \boldsymbol\gamma^{(1)}_{\chi{\rm SF}}
 =\boldsymbol\gamma^{(1)}_{\rm RI}
 +\big[\mathbfcal X^{(1)},\boldsymbol\gamma^{(0)}\big]
 +2b_0\,\mathbfcal X^{(1)}
 -\boldsymbol\gamma^{(0)}\cX_{\rm g}^{(1)},\qquad
 \mathbfcal X^{(1)}\equiv[\mathbfcal X_\cO^{(1)}]_{\chi{\rm SF;RI}}\,,
\label{eq:worked_gamma}
\end{equation}
with $[\mathbf A,\mathbf B]=\mathbf A\mathbf B-\mathbf B\mathbf A$. Here
$(4\pi)^4\gamma^{(1)}_{ij,{\rm RI}}=A_{ij}+B_{ij}N_f$ with the coefficients of
Table~\ref{tab:worked_inputs}, and $(4\pi)^2b_0=11-2N_f/3=9$ for $N=3$ and
$N_f=3$. The two-loop coefficient $(4\pi)^4b_1=102-38N_f/3=64$ does not
enter Eq.~\eqref{eq:worked_gamma}; it is needed only in the subsequent NLO
evolution.

For $\mathcal Q_1^+$ the commutator vanishes, since the block is
$1\times1$. With
$[\cX^{+,(1)}_{\cO;11}]_{\chi{\rm SF};{\rm RI}}
\simeq 0.08232632-(-0.23758096)=0.31990728$ and
$\gamma_{11}^{+,(0)}=4/(4\pi)^2$, the three remaining contributions give
\begin{equation}
 \gamma_{11,\chi{\rm SF}}^{+,(1)}
 \simeq \frac{-26.32724+3(1.61579)}{(4\pi)^4}
       +\frac{18(0.31990728)}{(4\pi)^2}
       -\frac{4(-0.10943645)}{(4\pi)^2}
 \simeq 0.03837574 .
\label{eq:worked_nlo}
\end{equation}
For the mixing pairs the commutator contributes, and the matrix ordering
of Eq.~\eqref{eq:worked_gamma} must be kept. The resulting NLO anomalous
dimensions are given in the last two columns of
Table~\ref{tab:worked_scheme}.

\begin{table}[!ht]
\centering
\begingroup\small
\setlength{\tabcolsep}{5pt}\renewcommand{\arraystretch}{1.12}
\begin{tabular}{|c|r|r||r|r|}\hline\hline
$ij$ & $r_{0,ij}^+$ & $r_{0,ij}^-$ &
$\gamma_{ij,\chi{\rm SF}}^{+,(1)}$ & $\gamma_{ij,\chi{\rm SF}}^{-,(1)}$\\\hline\hline
$11$ & $0.08232632$ & $0.09770041$ & $0.03837574$ & $0.03611387$\\\hline
$22$ & $-0.06003424$ & $-0.29325569$ & $0.02635819$ & $-0.00065220$\\\hline
$23$ & $0.36322100$ & $0.32656180$ & $0.02734183$ & $-0.00706114$\\\hline
$32$ & $-0.06112101$ & $0.05551073$ & $-0.01408430$ & $0.01280531$\\\hline
$33$ & $-0.34854068$ & $-0.31487902$ & $-0.02484611$ & $-0.02058281$\\\hline
$44$ & $-0.39209198$ & $-0.27693800$ & $-0.02357233$ & $-0.01466231$\\\hline
$45$ & $0.01576830$ & $-0.01631792$ & $0.00367726$ & $-0.00301333$\\\hline
$54$ & $-0.78326016$ & $0.75687836$ & $-0.07431879$ & $0.00540199$\\\hline
$55$ & $-0.06883330$ & $0.04632068$ & $0.02589079$ & $0.03186227$\\\hline
\end{tabular}
\endgroup
\caption{One-loop matching coefficients $\mathbf r_0$ to the lattice
intermediate scheme (Sec.~\ref{sec:worked_finite}) and NLO anomalous dimensions in the SF
coupling for $N_f=3$ (Sec.~\ref{sec:worked_matching}), for the scheme of
Sec.~\ref{sec:worked_scheme}. The anomalous dimensions include the
factor $(4\pi)^{-4}$. Only nonzero entries are listed: $\mathcal Q_1$
renormalises multiplicatively, while $(\mathcal Q_2,\mathcal Q_3)$ and
$(\mathcal Q_4,\mathcal Q_5)$ mix only within each pair. The values are
obtained from the unrounded central values underlying
Table~\ref{tab:rrr} and are quoted with
more digits than their uncertainties justify, to allow precise checks of the
calculation.}
\label{tab:worked_scheme}
\end{table}

At $g_{\rm SF}^2=1$ the NLO contribution to $\gamma_{11}^+$ is about
$1.52$ times the LO one. For the mixing pairs such a comparison cannot be
made entry by entry: for $\gamma_{32}^\pm$, for instance, the LO term
vanishes, so a relative correction is not even defined. The size of
individual NLO entries is thus an incomplete criterion for choosing a
scheme.

\FloatBarrier

\subsection{One-loop cutoff effects in the step-scaling functions}
\label{sec:worked_cutoff}

For the same scheme we now evaluate the one-loop lattice artefacts
$\bdelta_k(L/a)$ of Eq.~\eqref{eq:def-delta}. Unlike the quantities of
Sec.~\ref{sec:worked_nlo}, they require the renormalisation matrices at
finite $L/a$, which cannot be reconstructed from the continuum
coefficients of Tables~\ref{tab:rrr} and~\ref{tab:bilinear_results}.
They can instead be computed from the raw data used in this work, which
are distributed together with the code. For all even
$L/a=6,\ldots,48$ and $\theta=0,0.5$, at $T=L$ and $x_0=T/2$, the
public package gives the tree-level values, the individual one-loop
diagrams and the mass and boundary counterterm insertions
$g_{X}^{(0)}=\partial g^{(0)}/\partial X$, $X=m_0,z_f,d_s$, of all
the bilinear and four-fermion correlators considered in
Sec.~\ref{sec:PTexp_corr}. A script included in the package combines
them into the correlators with the operator and flavour conventions of
Sec.~\ref{sec:current_repair}, adding the counterterms with the
coefficients of Table~\ref{coeff}. These data are the input of the fits
of Sec.~\ref{sec:finite_correlators}.

\subsubsection{Renormalisation matrices at finite $L/a$}
\label{sec:worked_finiteL}
At each lattice size we evaluate Eq.~\eqref{RenConst} with
$\mathbfcal H^{(0)}$, $\mathbfcal H^{(1)}$ and $\cN^{(1)}_j$ taken at
that value of $L/a$, for the conditions of Sec.~\ref{sec:worked_conditions}. Thus
$\cN^{(1)}_j(L/a)$ is the one-loop-to-tree ratio of $g_1^{ud}$ for
$j=1,2,4$ and of $l_1^{ud}$ for $j=3,5$, at $\theta=0$. Both the
four-fermion and the bilinear correlators enter with their complete
one-loop coefficients, including the counterterm insertions. In
contrast to Sec.~\ref{sec:finite_correlators}, no logarithm is
subtracted: the logarithms are part of $\mathbfcal Z^{(1)}(L/a)$ and
produce the continuum value ${\bf k}(\infty)=\bgamma^{(0)}\ln 2$.
From
${\bf k}(L/a)=\mathbfcal Z^{(1)}(2L/a)-\mathbfcal Z^{(1)}(L/a)$ and the
matrices of Eqs.~\eqref{eq:gamma0_plus} and~\eqref{eq:gamma0_minus}
we then obtain $\bdelta_k(L/a)$ through Eq.~\eqref{eq:def-delta}. Since
the data extend to $L/a=48$, this is possible for $L/a\leq24$.

The correlators are computed with the tuning described in
Sec.~\ref{sec:chisfren}: tree-level values of $m_{\rm cr}$ and $z_f$
determined at each $L/a$, and one-loop counterterms with the
coefficients of Table~\ref{coeff}. The values of $\bdelta_k$ refer to
this prescription. A different tuning at finite $L/a$ changes the
cutoff effects, but not ${\bf k}(\infty)$.\footnote{Since the
counterterm insertions are stored separately, finite-$L/a$ values of
$m_{\rm cr}^{(1)}$ and $z_f^{(1)}$ can replace the asymptotic ones of
Table~\ref{coeff} directly in the analysis. If they are defined with
the same tree-level tuning as here, the raw data need not be
regenerated.}

\subsubsection{Results}
\label{sec:worked_deltak_results}
Table~\ref{tab:worked_deltak} gives $\bdelta_k(L/a)$ for both exchange
sectors. Like the renormalisation matrices, $\bdelta_k$ is block
diagonal, and only the entries within the blocks are listed. No
extrapolation is involved, and the quoted digits are not affected by
rounding errors. All entries decrease as $(a/L)^2$: between $L/a=16$
and $24$ the products $(L/a)^2\delta_{k,ij}$, evaluated before rounding,
change by at most $3\%$, so higher powers of $a/L$ and logarithmic corrections are small
in this range. A term linear in $a/L$ would make $(L/a)^2\delta_{k,ij}$
grow linearly with $L/a$, whereas we find that it approaches a constant
for all entries. This is a direct check, at one loop, that with the
boundary counterterms included the $\chi$SF renormalisation matrices are
free of $O(a)$ effects, as expected from automatic $O(a)$ improvement.
In size, the one-loop artefacts are a sizeable fraction
of the continuum coefficient ${\bf k}(\infty)$ on coarse lattices. At
$L/a=8$ several entries are of order one, e.g.\
$\delta^-_{k,22}\simeq-0.97$ and $\delta^-_{k,55}\simeq1.20$. At
$L/a=16$ the largest entry is $\delta^-_{k,55}\simeq0.28$. The
subtracted step-scaling function of Eq.~\eqref{eq:Sigma-tilde} removes
these effects at $O(g_{\rm R}^2)$.

The same procedure applies to any scheme within the kinematics of the
raw data. Since this scheme was chosen only for illustration, its
artefacts are not representative of the whole family: scanning the
possible conditions, one finds schemes with significantly smaller one-loop
artefacts, as well as schemes with larger ones. Whether a scheme with
small one-loop artefacts is preferable can only be decided
non-perturbatively, since it may have larger statistical errors or larger
cutoff effects beyond one loop. For other choices of $\theta$, $x_0$ or
$T/L$ the correlators have to be generated with the code.

\begin{table}[!ht]
\centering
\begingroup\small
\setlength{\tabcolsep}{4pt}\renewcommand{\arraystretch}{1.12}
\begin{tabular}{|c|r|r|r|r|r|r|r|}\hline\hline
$ij$ & \multicolumn{1}{c|}{$L/a=6$} & \multicolumn{1}{c|}{$8$} &
\multicolumn{1}{c|}{$10$} & \multicolumn{1}{c|}{$12$} &
\multicolumn{1}{c|}{$16$} & \multicolumn{1}{c|}{$20$} &
\multicolumn{1}{c|}{$24$}\\\hline\hline
\multicolumn{8}{|c|}{$\delta^+_{k,ij}(L/a)$}\\\hline
$11$ & $-0.76836$ & $-0.39067$ & $-0.23778$ & $-0.16058$ & $-0.08772$ & $-0.05530$ & $-0.03806$\\
$22$ & $-1.17245$ & $-0.57086$ & $-0.34556$ & $-0.23409$ & $-0.12898$ & $-0.08188$ & $-0.05664$\\
$23$ & $-0.88883$ & $-0.42988$ & $-0.26050$ & $-0.17681$ & $-0.09770$ & $-0.06212$ & $-0.04302$\\
$32$ & $-0.17520$ & $-0.09800$ & $-0.06208$ & $-0.04273$ & $-0.02373$ & $-0.01506$ & $-0.01040$\\
$33$ & $0.09931$ & $0.04081$ & $0.02362$ & $0.01587$ & $0.00876$ & $0.00558$ & $0.00387$\\
$44$ & $0.43439$ & $0.22189$ & $0.13714$ & $0.09376$ & $0.05197$ & $0.03302$ & $0.02283$\\
$45$ & $0.00055$ & $0.00053$ & $0.00038$ & $0.00027$ & $0.00015$ & $0.00010$ & $0.00007$\\
$54$ & $1.48041$ & $0.76827$ & $0.47598$ & $0.32542$ & $0.18036$ & $0.11462$ & $0.07928$\\
$55$ & $-0.28023$ & $-0.14619$ & $-0.09035$ & $-0.06165$ & $-0.03414$ & $-0.02172$ & $-0.01504$\\
\hline\hline
\multicolumn{8}{|c|}{$\delta^-_{k,ij}(L/a)$}\\\hline
$11$ & $0.42788$ & $0.21893$ & $0.13460$ & $0.09162$ & $0.05050$ & $0.03198$ & $0.02207$\\
$22$ & $-1.83736$ & $-0.97002$ & $-0.60753$ & $-0.41848$ & $-0.23422$ & $-0.14976$ & $-0.10401$\\
$23$ & $1.35661$ & $0.70932$ & $0.44216$ & $0.30372$ & $0.16941$ & $0.10810$ & $0.07498$\\
$32$ & $0.23980$ & $0.13626$ & $0.08654$ & $0.05959$ & $0.03308$ & $0.02099$ & $0.01448$\\
$33$ & $0.09931$ & $0.04081$ & $0.02362$ & $0.01587$ & $0.00876$ & $0.00558$ & $0.00387$\\
$44$ & $0.14255$ & $0.07059$ & $0.04344$ & $0.02970$ & $0.01647$ & $0.01046$ & $0.00722$\\
$45$ & $-0.06585$ & $-0.03090$ & $-0.01849$ & $-0.01250$ & $-0.00690$ & $-0.00440$ & $-0.00305$\\
$54$ & $0.71696$ & $0.34377$ & $0.20735$ & $0.14054$ & $0.07768$ & $0.04945$ & $0.03429$\\
$55$ & $2.44324$ & $1.20350$ & $0.73318$ & $0.49862$ & $0.27590$ & $0.17552$ & $0.12156$\\
\hline\hline
\end{tabular}
\endgroup
\caption{One-loop lattice artefacts $\bdelta_k(L/a)$ of
Eq.~\eqref{eq:def-delta} for the scheme of Sec.~\ref{sec:worked_nlo},
in both exchange sectors, computed from the raw data as described in
Sec.~\ref{sec:worked_cutoff}. Entries outside the
$\mathcal Q_1$, $(\mathcal Q_2,\mathcal Q_3)$ and
$(\mathcal Q_4,\mathcal Q_5)$ blocks vanish.}
\label{tab:worked_deltak}
\end{table}

\FloatBarrier

\section{Conclusions}
\label{sec:conclusions}

We have computed the tree-level continuum limits and the one-loop finite
parts of the $\chi$SF correlation functions needed to renormalise the
complete basis of parity-odd $\Delta F=2$ four-quark operators with
Wilson fermions. They comprise the four-fermion correlators
$\mathcal G_i^\pm$ and $\mathcal L_i^\pm$ in both exchange sectors, and
the boundary-to-boundary and boundary-to-bulk bilinears used to
normalise the renormalisation conditions. The results, for $T=L$,
$x_0=T/2$ and the twists $\theta=0$ and $0.5$, are collected in
Tables~\ref{tab:rrr} and~\ref{tab:bilinear_results}, with the conventions
of Sec.~\ref{sec:current_repair}. The continuum limits have been performed
as described in Sec.~\ref{sec:correlator_results}, and the dependence on the input
counterterm coefficients is given in
Appendix~\ref{app:counterterm_inputs}.

This calculation provides the perturbative input for a non-perturbative
determination of the running in $\chi$SF schemes. The results apply both
to a unitary $\chi$SF setup and to a mixed setup with SF sea quarks and
$\chi$SF valence quarks: in the continuum the two define the same schemes,
and at one loop, where no closed fermion loops appear, they coincide also at
finite lattice spacing.
From the tables one obtains the one-loop renormalisation matrices of the
whole family of schemes defined in Sec.~\ref{sec:chisfren}. For each
operator or mixing pair one can choose, column by column, between
$\mathcal G$ and $\mathcal L$, the twist, and the exponents $\vec\alpha$
of the normalisation, provided the tree-level matrix is invertible.
Combined with the one-loop matching to a reference scheme in which the
two-loop anomalous dimensions are known, these matrices give the NLO anomalous
dimensions of the $\chi$SF scheme, which are needed to match the
non-perturbative running at high energies to $\MSbar$ and to RGI operators.
Section~\ref{sec:worked_scheme} carries out all these steps for one scheme
at $\theta=0$, using RI-MOM as the reference scheme and the SF coupling,
and gives the resulting matching coefficients and NLO anomalous dimensions
for all operators with $N_f=3$. For the same scheme it also gives the
one-loop cutoff effects $\bdelta_k$ of the matrix step-scaling functions
for $L/a\leq24$.

Perturbation theory alone, however, gives no simple criterion for choosing
among these schemes. For the mixing pairs $(\mathcal Q_2,\mathcal Q_3)$
and $(\mathcal Q_4,\mathcal Q_5)$, LO and NLO terms of different matrix
entries combine in the running, so the size of the NLO anomalous dimension
cannot be judged entry by entry against the LO one. Whether a scheme has
good convergence properties can only be assessed by comparing with the
non-perturbative running of the operators. The final choice will also
depend on the statistical precision of the correlators and on the size of
the cutoff effects in the matrix step-scaling functions.
In this respect, the $\chi$SF schemes have an advantage over those based on
the standard SF: their renormalisation conditions involve only
three-point functions, and automatic
$O(a)$ improvement removes the bulk $O(a)$ effects, leaving only the usual
boundary ones.

The code used in this work is publicly available on
\href{https://github.com/Zhao911/ChiSF_wilson_4F}{GitHub}, together with
the raw data: the tree-level values, the individual one-loop diagrams and
the counterterm insertions of all correlators, for all even
$L/a=6,\ldots,48$ at $\theta=0$ and $0.5$. From these data one can
evaluate, for any scheme within these kinematics, the one-loop
renormalisation matrices at finite lattice spacing and hence the lattice
artefacts $\bdelta_k$ of Sec.~\ref{sec:ssf_theory}, which remove the
one-loop cutoff effects from the non-perturbative step-scaling functions
through Eq.~\eqref{eq:Sigma-tilde}. The code can be used to generate the
correlators for other kinematical choices.

Preliminary non-perturbative results for the running of the full basis in
QCD with $N_f=3$ have been presented in
ref.~\cite{CamposPlasencia:2026ujp}. They use the mixed setup described
above, with the SF coupling at high energies and a gradient-flow coupling
at lower ones, and two different normalisation schemes. The calculations
in this paper provide the input to compute the NLO anomalous dimensions
needed for the perturbative matching at high energies for the schemes used
in such computations, as well as a perturbative handle on the cutoff
effects of their continuum extrapolations.

\clearpage
\appendix
\section{A cubic cutoff term in the free boundary correlator}
\label{app:tree_cubic}

This appendix derives a cubic cutoff term from the free lattice boundary problem.
It concerns $g_1^{ud,(0)}$ at $T=L$, $N=3$ and $d_s=1/2$, with unit
gauge links and equal spatial twists. The clover term vanishes in this
background. The boundary action and boundary fields are those of
Eqs.~\eqref{eq:D_W}, \eqref{eq:deltaDW} and \eqref{eq:bound_fields}.
The distinction between automatic bulk improvement and boundary
improvement is discussed in refs.~\cite{Sint:2010eh,b2016chiral}.
The explicit coefficient derived below is specific to this correlator
and tuning trajectory.

\subsection{Tuning and the free boundary problem}

Time indices in this appendix are in lattice units, $t=x_0/a$, with
$t=0,\ldots,\ell$ and even $\ell=L/a$. For the zero Fourier mode selected
by the boundary sources, introduce the dimensionless quantities
\begin{align}
p=\frac{\theta}{\ell},\qquad
q=\sqrt{3}\sin p,\qquad
w=\sqrt{1+q^2},\qquad
\omega=\operatorname{arsinh}q.
\label{eq:free_cubic_variables}
\end{align}
Thus $w=\cosh\omega$ and $q=\sinh\omega$.

At each $\ell$ the free parameters are fixed by the vanishing axial
correlator and its symmetric time derivative at the midpoint,
\begin{align}
g_{A_0}^{ud,(0)}(\ell/2)&=0,\nonumber\\
g_{A_0}^{ud,(0)}(\ell/2+1)-g_{A_0}^{ud,(0)}(\ell/2-1)&=0.
\label{eq:free_cubic_tuning_conditions}
\end{align}
The second equation is the zero-PCAC-mass condition with a nonzero
pseudoscalar denominator. On the branch approaching $am_{\rm cr}^{(0)}=0$ and
$z_f^{(0)}=1$, the free solution is
\begin{align}
am_{\rm cr}^{(0)}&=w-1-6\sin^2(p/2),\nonumber\\
z_f^{(0)}&=\sqrt{1+\frac{3q^2}{4}}-am_{\rm cr}^{(0)}-3\sin^2(p/2).
\label{eq:free_cubic_tuning}
\end{align}
The first relation sets the bulk time-diagonal scalar coefficient to
$w$. The second fixes the boundary scalar coefficient to
$\sqrt{1+3q^2/4}$. We evaluate the example at the tuning twist
$\theta=0.5$, following the prescription in Sec.~\ref{sec:chisfren}.
Applying Eq.~\eqref{eq:free_cubic_tuning} at another twist defines a
retuned trajectory.

For completeness, let $a\mathcal D_u$ denote the full dimensionless free
Dirac matrix, including the mass and boundary counterterms. Its
time-diagonal blocks on this trajectory are
\begin{align}
(a\mathcal D_u)_{tt}=
\begin{cases}
\displaystyle \sqrt{1+3q^2/4}\,\mathbf1
 +\frac{i}{2}\sin p\sum_{k=1}^3\gamma_k+i\gamma_5P_-,&t=0,\\[2mm]
\displaystyle w\mathbf1+i\sin p\sum_{k=1}^3\gamma_k,&0<t<\ell,\\[2mm]
\displaystyle \sqrt{1+3q^2/4}\,\mathbf1
 +\frac{i}{2}\sin p\sum_{k=1}^3\gamma_k+i\gamma_5P_+,&t=\ell.
\end{cases}
\label{eq:free_cubic_blocks}
\end{align}
The adjacent blocks are $(a\mathcal D_u)_{t,t-1}=-P_+$ and
$(a\mathcal D_u)_{t,t+1}=-P_-$ whenever the indices lie in
$0,\ldots,\ell$, and all other blocks vanish.
With $S_u=(a\mathcal D_u)^{-1}$, the required boundary contraction is
\begin{align}
g_1^{ud,(0)}(\ell)=\frac{3}{2}\operatorname{tr}_{\rm spin}
\left[\tilde Q_-S_u(\ell-1,1)^\dagger
             \tilde Q_+S_u(\ell-1,1)\right].
\label{eq:free_cubic_contraction}
\end{align}
Here $\tilde Q_\pm=(1\pm i\gamma_0\gamma_5)/2$ are the $u$-flavour
blocks of the projectors defined in the main text. The factor of three
is the colour trace. This specifies both the source times and the
normalisation needed to reproduce the result by matrix inversion.

\subsection{Closed expression and expansion}

Solving the block recurrence in Eq.~\eqref{eq:free_cubic_blocks} and
performing the contraction in Eq.~\eqref{eq:free_cubic_contraction} gives
\begin{align}
g_1^{ud,(0)}(\ell)=3\left[
\frac{1+\frac94q^2+q^4+w-\frac{q^2}{4w}}
{w(2+\frac12q^2)\cosh(\ell\omega)
 +\frac12q^3\sinh(\ell\omega)}\right]^2.
\label{eq:free_cubic_closed}
\end{align}
Its continuum value is $3/\cosh^2(\sqrt{3}\theta)$.
The terms needed to expand the exact expression through cubic order are
\begin{align}
q&=\frac{\sqrt{3}\theta}{\ell}
 -\frac{\sqrt{3}\theta^3}{6\ell^3}+O(\ell^{-5}),\nonumber\\
w&=1+\frac{3\theta^2}{2\ell^2}+O(\ell^{-4}),\nonumber\\
\ell\omega&=\sqrt{3}\theta
 -\frac{2\sqrt{3}\theta^3}{3\ell^2}+O(\ell^{-4}).
\label{eq:free_cubic_elementary_expansion}
\end{align}
In the notation of Eq.~\eqref{eq:central_tree_fit}, this yields
\begin{align}
t_0^{g_1^{ud}}&=\frac{3}{\cosh^2(\sqrt{3}\theta)},\qquad
t_1^{g_1^{ud}}=0,\nonumber\\
t_2^{g_1^{ud}}&=t_0^{g_1^{ud}}
 \left[3\theta^2+\frac{4\sqrt{3}}{3}\theta^3
                   \tanh(\sqrt{3}\theta)\right],\nonumber\\
t_3^{g_1^{ud}}&=-\frac{3\sqrt{3}}{2}\theta^3
 t_0^{g_1^{ud}}\tanh(\sqrt{3}\theta).
\label{eq:free_cubic_coefficients}
\end{align}
The numerator of Eq.~\eqref{eq:free_cubic_closed} contains only even
powers of $1/\ell$. So do $w$ and $\ell\omega$ at fixed $\theta$.
The cubic contribution comes from the boundary-dependent term
$q^3\sinh(\ell\omega)/2$ in the denominator and survives the expansion
of the full ratio. At $\theta=0.5$ the coefficients are
\begin{align}
t_0^{g_1^{ud}}&=1.53273248305705997053\ldots,\nonumber\\
t_2^{g_1^{ud}}&=1.45898459576122367969\ldots,\nonumber\\
t_3^{g_1^{ud}}&=-0.34811463765198228952\ldots.
\label{eq:free_cubic_numbers}
\end{align}
These coefficients follow directly from the Taylor expansion of the
exact expression.

This cubic term respects twist-inversion symmetry. At fixed
$\ell$, both $q^3$ and $\sinh(\ell\omega)$ change sign under
$\theta\mapsto-\theta$, leaving their product unchanged. Equivalently,
$\theta^3\tanh(\sqrt{3}\theta)$ in
Eq.~\eqref{eq:free_cubic_coefficients} is even in $\theta$.
Twist-inversion symmetry is thus compatible with this cubic dependence
on $1/\ell$.
The result establishes a nonzero cubic term for this tuned free
correlator. One-loop logarithmic coefficients and possible cancellations
in other channels and ratios require separate analyses.

\subsection{Numerical checks}

We checked Eq.~\eqref{eq:free_cubic_closed} by independently solving the
four-spinor block system in Eq.~\eqref{eq:free_cubic_blocks} and evaluating
the contraction in Eq.~\eqref{eq:free_cubic_contraction}.
The comparison uses $\ell=12,24,48$ and
$\theta=0,0.25,0.5,-0.5,0.75$, with the parameters retuned at each
twist according to Eq.~\eqref{eq:free_cubic_tuning}.
The axial tuning conditions are satisfied, and the two evaluations agree
within $10^{-45}$ in 60-digit arithmetic and $10^{-75}$ in 90-digit
arithmetic. Direct differentiation of the closed expression with respect
to $1/\ell$ at zero also reproduces the coefficients in
Eq.~\eqref{eq:free_cubic_coefficients}.

A further check isolates the cubic coefficient through a finite-difference
combination. Since the linear coefficient vanishes, the combination
\begin{align}
\frac{16}{7}\ell^3\left[g_1^{ud,(0)}(\ell)
 -5g_1^{ud,(0)}(2\ell)+4g_1^{ud,(0)}(4\ell)\right]
 =t_3^{g_1^{ud}}+O(\ell^{-1})
\label{eq:free_cubic_difference}
\end{align}
cancels the constant and quadratic terms. All three correlators must
use the parameters retuned at their own lattice size according to
Eq.~\eqref{eq:free_cubic_tuning}, at the same $\theta=0.5$.
Evaluation of the closed expression gives the following values of the
left-hand side,
\begin{center}
\begin{tabular}{cr}
\hline
$\ell$ & Eq.~\eqref{eq:free_cubic_difference} \\
\hline
16  & $-0.300962223851547$ \\
32  & $-0.324419263063164$ \\
64  & $-0.336238996471775$ \\
128 & $-0.342170053165329$ \\
$\infty$ & $-0.348114637651982$ \\
\hline
\end{tabular}
\end{center}
The finite-$\ell$ approach to the analytic cubic coefficient is governed
by the remaining cutoff terms in Eq.~\eqref{eq:free_cubic_difference}.

\clearpage
\section{Dependence on counterterm inputs}
\label{app:counterterm_inputs}

The counterterm coefficients in Table~\ref{coeff} are known only to finite
precision. This appendix gives the derivative of each fitted finite part
with respect to them, so their uncertainties can be propagated or the
results updated when more precise coefficients become available.

Each coefficient enters linearly, multiplying a tree-level contribution
with one mass or boundary counterterm added to the fermion action.
We call this contribution an insertion. Examples are shown in
Figs.~\ref{fig:boundary_counterterms} and~\ref{fig:current_counterterms}.
We apply the central fit on $12\leq\ell\leq48$ to each insertion,
using the bilinear one-loop-to-tree ratios and the four-fermion
correlators not divided by their tree-level values.
For the bilinear coefficients in Table~\ref{tab:bilinear_results}, multiply
the derivatives below by the corresponding continuum tree-level value.
With the tree-level tuning and logarithmic
subtraction held fixed, the change in each fitted finite part is
\begin{align}
\delta r_0^h={}&
\frac{\partial r_0^h}{\partial(a m_{\rm cr}^{(1)})}\,\delta(a m_{\rm cr}^{(1)})
+\frac{\partial r_0^h}{\partial z_f^{(1)}}\,\delta z_f^{(1)}
+\frac{\partial r_0^h}{\partial d_s^{(1)}}\,\delta d_s^{(1)}.
\label{eq:counterterm_response}
\end{align}
Tables~\ref{tab:counterterms_bilinears}--\ref{tab:counterterms_L} list these
derivatives. Their last column gives a conservative bound using the
quoted input intervals,
\begin{align}
\Delta_{\rm ct}^h={}&C_F\left[
3\times10^{-7}\left|\frac{\partial r_0^h}{\partial(a m_{\rm cr}^{(1)})}\right|
+10^{-5}\left|\frac{\partial r_0^h}{\partial z_f^{(1)}}\right|
+3\times10^{-4}\left|\frac{\partial r_0^h}{\partial d_s^{(1)}}\right|
\right],\qquad C_F=\frac43.
\label{eq:counterterm_bound}
\end{align}
Adding the moduli of the complex derivatives gives a bound that ignores
correlations. Since the same coefficients enter every correlator,
propagate the derivatives, keeping their signs, through Eq.~\eqref{Zfinite}
before bounding the change in a renormalisation matrix.

For the $P_5$-even quantities considered here, the individual $z_f$ and
$d_s$ insertions can contain $1/\ell$ terms~\cite{b2016chiral}.
These cancel in the improved full correlator. The fit has no $1/\ell$
term, so fitting the insertions separately can produce small intercept
shifts. At $\theta=0$, the spatial derivative operator $D_s$ vanishes on
the zero-momentum mode selected by the sources. The $d_s$ response is
therefore exactly zero, while the fitted $z_f$ response stays below
$3\times10^{-7}$. At $\theta=0.5$ and $d_s^{(0)}=1/2$, the $d_s$ insertion
is $2+O(\ell^{-2})$ times the $z_f$ insertion. This explains their nearly
twofold fitted responses.

The mass responses are close to their tree-level values, $-2$ for the
bilinear ratios and $-4$ times the tree value for the four-fermion
correlators. For the temporal point-split current $g_{\widetilde V}^{ud}$,
the tree-level mass response is $-1$. The small deviations in the tables arise from
fitting the finite-lattice insertions with the prescribed model.

\begin{table}[p]
\centering
\begingroup
\small
\setlength{\tabcolsep}{4pt}
\renewcommand{\arraystretch}{1.25}
\begin{tabular}{ccrrrr}
\hline
Correlator & $\theta$ & $\dfrac{\partial r_0^h}{\partial(a m_{\rm cr}^{(1)})}$ & $\dfrac{\partial r_0^h}{\partial z_f^{(1)}}$ & $\dfrac{\partial r_0^h}{\partial d_s^{(1)}}$ & $\Delta_{\rm ct}^h$ \\[1ex]
\hline
$g_1^{uu}$ & $0$ & $-2.001$ & $-5.4608\times10^{-10}$ & $0$ & $8.0038\times10^{-7}$ \\
$g_1^{uu}$ & $0.5$ & $-2.0031$ & $-3.0829\times10^{-3}$ & $-6.1658\times10^{-3}$ & $3.3086\times10^{-6}$ \\
\hline
$l_1^{uu}$ & $0$ & $-2.001$ & $-5.4608\times10^{-10}$ & $0$ & $8.0038\times10^{-7}$ \\
$l_1^{uu}$ & $0.5$ & $-2.0031$ & $-3.0829\times10^{-3}$ & $-6.1658\times10^{-3}$ & $3.3086\times10^{-6}$ \\
\hline
$l_{\widetilde V}^{uu}$ & $0$ & $-2.0005$ & $-2.7308\times10^{-10}$ & $0$ & $8.0019\times10^{-7}$ \\
$l_{\widetilde V}^{uu}$ & $0.5$ & $-2.0019$ & $-1.9473\times10^{-3}$ & $-3.8946\times10^{-3}$ & $2.3846\times10^{-6}$ \\
\hline
$g_{A_0}^{uu}$ & $0$ & $-2.0005$ & $-2.7308\times10^{-10}$ & $0$ & $8.0019\times10^{-7}$ \\
$g_{A_0}^{uu}$ & $0.5$ & $-2.0031$ & $-3.0829\times10^{-3}$ & $-6.1658\times10^{-3}$ & $3.3086\times10^{-6}$ \\
\hline
$g_S^{uu}$ & $0$ & $-2.001$ & $-1.3904\times10^{-9}$ & $0$ & $8.0038\times10^{-7}$ \\
$g_S^{uu}$ & $0.5$ & $-2.0015$ & $-1.5414\times10^{-3}$ & $-3.0829\times10^{-3}$ & $2.0543\times10^{-6}$ \\
\hline
$g_1^{ud}$ & $0$ & $-2.001$ & $-5.4598\times10^{-10}$ & $0$ & $8.0038\times10^{-7}$ \\
$g_1^{ud}$ & $0.5$ & $-2.0031$ & $-3.0829\times10^{-3}$ & $-6.1658\times10^{-3}$ & $3.3086\times10^{-6}$ \\
\hline
$l_1^{ud}$ & $0$ & $-2.001$ & $-5.4598\times10^{-10}$ & $0$ & $8.0038\times10^{-7}$ \\
$l_1^{ud}$ & $0.5$ & $-2.0031$ & $-3.0829\times10^{-3}$ & $-6.1658\times10^{-3}$ & $3.3086\times10^{-6}$ \\
\hline
$g_{\widetilde V}^{ud}$ & $0$ & $-1.001$ & $-1.3902\times10^{-9}$ & $0$ & $4.0038\times10^{-7}$ \\
$g_{\widetilde V}^{ud}$ & $0.5$ & $-1.0031$ & $-3.0829\times10^{-3}$ & $-6.1658\times10^{-3}$ & $2.9086\times10^{-6}$ \\
\hline
$g_{V_0}^{ud}$ & $0$ & $-2.001$ & $-1.3902\times10^{-9}$ & $0$ & $8.0038\times10^{-7}$ \\
$g_{V_0}^{ud}$ & $0.5$ & $-2.0031$ & $-3.0829\times10^{-3}$ & $-6.1658\times10^{-3}$ & $3.3086\times10^{-6}$ \\
\hline
$g_P^{ud}$ & $0$ & $-2.0005$ & $-2.7294\times10^{-10}$ & $0$ & $8.0019\times10^{-7}$ \\
$g_P^{ud}$ & $0.5$ & $-2.0015$ & $-1.5414\times10^{-3}$ & $-3.0829\times10^{-3}$ & $2.0543\times10^{-6}$ \\
\hline
\end{tabular}
\endgroup
\caption{Derivatives of the real finite parts of the bilinear one-loop-to-tree ratios with respect to the counterterm coefficients, Eq.~\eqref{eq:counterterm_response}, and the bound $\Delta_{\rm ct}^h$ of Eq.~\eqref{eq:counterterm_bound}.}
\label{tab:counterterms_bilinears}
\end{table}

\begin{table}[p]
\centering
\begingroup
\small
\setlength{\tabcolsep}{4pt}
\renewcommand{\arraystretch}{1.25}
\begin{tabular}{ccrrrr}
\hline
Correlator & $\theta$ & $\dfrac{\partial r_0^h}{\partial(a m_{\rm cr}^{(1)})}$ & $\dfrac{\partial r_0^h}{\partial z_f^{(1)}}$ & $\dfrac{\partial r_0^h}{\partial d_s^{(1)}}$ & $\Delta_{\rm ct}^h$ \\[1ex]
\hline
$\mathcal{G}_{1}^{+}$ & $0$ & $96.034$ & $7.5376\times10^{-8}$ & $0$ & $3.8414\times10^{-5}$ \\
$\mathcal{G}_{1}^{+}$ & $0.5$ & $25.097$ & $0.038627$ & $0.077254$ & $4.1455\times10^{-5}$ \\
\hline
$\mathcal{G}_{2}^{+}$ & $0$ & $-24.009$ & $-1.8840\times10^{-8}$ & $0$ & $9.6034\times10^{-6}$ \\
$\mathcal{G}_{2}^{+}$ & $0.5$ & $5.7195$ & $-0.010069$ & $-0.020138$ & $1.0477\times10^{-5}$ \\
\hline
$\mathcal{G}_{3}^{+}$ & $0$ & $-60.021$ & $-4.7115\times10^{-8}$ & $0$ & $2.4009\times10^{-5}$ \\
$\mathcal{G}_{3}^{+}$ & $0.5$ & $-33.677$ & $-0.023523$ & $-0.047046$ & $3.2603\times10^{-5}$ \\
\hline
$\mathcal{G}_{4}^{+}$ & $0$ & $60.021$ & $4.7114\times10^{-8}$ & $0$ & $2.4009\times10^{-5}$ \\
$\mathcal{G}_{4}^{+}$ & $0.5$ & $33.677$ & $0.023523$ & $0.047046$ & $3.2603\times10^{-5}$ \\
\hline
$\mathcal{G}_{5}^{+}$ & $0$ & $144.05$ & $1.1307\times10^{-7}$ & $0$ & $5.7621\times10^{-5}$ \\
$\mathcal{G}_{5}^{+}$ & $0.5$ & $157.58$ & $0.053815$ & $0.10763$ & $1.0680\times10^{-4}$ \\
\hline
$\mathcal{G}_{1}^{-}$ & $0$ & $48.017$ & $3.7688\times10^{-8}$ & $0$ & $1.9207\times10^{-5}$ \\
$\mathcal{G}_{1}^{-}$ & $0.5$ & $12.549$ & $0.019313$ & $0.038627$ & $2.0728\times10^{-5}$ \\
\hline
$\mathcal{G}_{2}^{-}$ & $0$ & $-120.04$ & $-9.4222\times10^{-8}$ & $0$ & $4.8017\times10^{-5}$ \\
$\mathcal{G}_{2}^{-}$ & $0.5$ & $-43.366$ & $-0.047871$ & $-0.095742$ & $5.6281\times10^{-5}$ \\
\hline
$\mathcal{G}_{3}^{-}$ & $0$ & $-84.03$ & $-6.5958\times10^{-8}$ & $0$ & $3.3612\times10^{-5}$ \\
$\mathcal{G}_{3}^{-}$ & $0.5$ & $-39.951$ & $-0.03318$ & $-0.06636$ & $4.2967\times10^{-5}$ \\
\hline
$\mathcal{G}_{4}^{-}$ & $0$ & $84.03$ & $6.5959\times10^{-8}$ & $0$ & $3.3612\times10^{-5}$ \\
$\mathcal{G}_{4}^{-}$ & $0.5$ & $39.951$ & $0.03318$ & $0.06636$ & $4.2967\times10^{-5}$ \\
\hline
$\mathcal{G}_{5}^{-}$ & $0$ & $-144.05$ & $-1.1307\times10^{-7}$ & $0$ & $5.7621\times10^{-5}$ \\
$\mathcal{G}_{5}^{-}$ & $0.5$ & $-13.658$ & $-0.058765$ & $-0.11753$ & $5.3259\times10^{-5}$ \\
\hline
\end{tabular}
\endgroup
\caption{Derivatives of $\operatorname{Im}r_0^{\mathcal G_i^\pm}$ with respect to the counterterm coefficients, Eq.~\eqref{eq:counterterm_response}, and the bound $\Delta_{\rm ct}^h$ of Eq.~\eqref{eq:counterterm_bound}.}
\label{tab:counterterms_G}
\end{table}

\begin{table}[p]
\centering
\begingroup
\small
\setlength{\tabcolsep}{4pt}
\renewcommand{\arraystretch}{1.25}
\begin{tabular}{ccrrrr}
\hline
Correlator & $\theta$ & $\dfrac{\partial r_0^h}{\partial(a m_{\rm cr}^{(1)})}$ & $\dfrac{\partial r_0^h}{\partial z_f^{(1)}}$ & $\dfrac{\partial r_0^h}{\partial d_s^{(1)}}$ & $\Delta_{\rm ct}^h$ \\[1ex]
\hline
$\mathcal{L}_{1}^{+}$ & $0$ & $-96.034$ & $-7.5376\times10^{-8}$ & $0$ & $3.8414\times10^{-5}$ \\
$\mathcal{L}_{1}^{+}$ & $0.5$ & $-57.081$ & $-0.037527$ & $-0.075054$ & $5.3354\times10^{-5}$ \\
\hline
$\mathcal{L}_{2}^{+}$ & $0$ & $-72.026$ & $-5.6531\times10^{-8}$ & $0$ & $2.8810\times10^{-5}$ \\
$\mathcal{L}_{2}^{+}$ & $0.5$ & $-14.825$ & $-0.029108$ & $-0.058215$ & $2.9604\times10^{-5}$ \\
\hline
$\mathcal{L}_{3}^{+}$ & $0$ & $12.004$ & $9.4219\times10^{-9}$ & $0$ & $4.8017\times10^{-6}$ \\
$\mathcal{L}_{3}^{+}$ & $0.5$ & $-2.8597$ & $5.0346\times10^{-3}$ & $0.010069$ & $5.2387\times10^{-6}$ \\
\hline
$\mathcal{L}_{4}^{+}$ & $0$ & $-12.004$ & $-9.4227\times10^{-9}$ & $0$ & $4.8017\times10^{-6}$ \\
$\mathcal{L}_{4}^{+}$ & $0.5$ & $-9.1341$ & $-4.6221\times10^{-3}$ & $-9.2442\times10^{-3}$ & $7.4130\times10^{-6}$ \\
\hline
$\mathcal{L}_{5}^{+}$ & $0$ & $-336.12$ & $-2.6384\times10^{-7}$ & $0$ & $1.3445\times10^{-4}$ \\
$\mathcal{L}_{5}^{+}$ & $0.5$ & $-127.82$ & $-0.13382$ & $-0.26764$ & $1.5997\times10^{-4}$ \\
\hline
$\mathcal{L}_{1}^{-}$ & $0$ & $-48.017$ & $-3.7688\times10^{-8}$ & $0$ & $1.9207\times10^{-5}$ \\
$\mathcal{L}_{1}^{-}$ & $0.5$ & $-28.541$ & $-0.018763$ & $-0.037527$ & $2.6677\times10^{-5}$ \\
\hline
$\mathcal{L}_{2}^{-}$ & $0$ & $-72.026$ & $-5.6531\times10^{-8}$ & $0$ & $2.8810\times10^{-5}$ \\
$\mathcal{L}_{2}^{-}$ & $0.5$ & $-22.821$ & $-0.028833$ & $-0.057665$ & $3.2579\times10^{-5}$ \\
\hline
$\mathcal{L}_{3}^{-}$ & $0$ & $-12.004$ & $-9.4219\times10^{-9}$ & $0$ & $4.8017\times10^{-6}$ \\
$\mathcal{L}_{3}^{-}$ & $0.5$ & $-9.1341$ & $-4.6221\times10^{-3}$ & $-9.2442\times10^{-3}$ & $7.4130\times10^{-6}$ \\
\hline
$\mathcal{L}_{4}^{-}$ & $0$ & $12.004$ & $9.4227\times10^{-9}$ & $0$ & $4.8017\times10^{-6}$ \\
$\mathcal{L}_{4}^{-}$ & $0.5$ & $-2.8597$ & $5.0346\times10^{-3}$ & $0.010069$ & $5.2387\times10^{-6}$ \\
\hline
$\mathcal{L}_{5}^{-}$ & $0$ & $-240.09$ & $-1.8845\times10^{-7}$ & $0$ & $9.6034\times10^{-5}$ \\
$\mathcal{L}_{5}^{-}$ & $0.5$ & $-70.74$ & $-0.096292$ & $-0.19258$ & $1.0661\times10^{-4}$ \\
\hline
\end{tabular}
\endgroup
\caption{Derivatives of $\operatorname{Im}r_0^{\mathcal L_i^\pm}$ with respect to the counterterm coefficients, Eq.~\eqref{eq:counterterm_response}, and the bound $\Delta_{\rm ct}^h$ of Eq.~\eqref{eq:counterterm_bound}.}
\label{tab:counterterms_L}
\end{table}

\clearpage

\clearpage
\section{Matching coefficients for the worked example}
\label{app:worked_inputs}

Table~\ref{tab:worked_inputs} collects the inputs specific to the
RI-MOM matching in Sec.~\ref{sec:worked_scheme}. The universal
matrices are given in Eqs.~\eqref{eq:gamma0_plus} and~\eqref{eq:gamma0_minus}.
For the mixing pairs we use Appendices B and D of ref.~\cite{Ppp2018},
evaluating the lattice matching for the Wilson gauge action at
$c_{\rm sw}^{(0)}=1$. For $\mathcal Q_1^\pm$ we use the lattice-to-DRED
matching of ref.~\cite{Palombi:2005zd}, Eqs.~(4.16) and~(4.17), and the
VLL conversion of ref.~\cite{Buras:2000if}, Sec.~5. In the $+$ and
$-$ sectors the finite DRED-to-RI shifts are, respectively,
$\big[\tfrac23(7-12\ln 2)-3\big]/(4\pi)^2$ and
$\big[-\tfrac43(7-12\ln 2)+2\big]/(4\pi)^2$.

\begin{table}[!ht]
\centering
\begingroup\small
\setlength{\tabcolsep}{3pt}\renewcommand{\arraystretch}{1.12}
\begin{tabular}{|c|r|r|r||r|r|r|}\hline\hline
& \multicolumn{3}{c||}{$+$ sector} & \multicolumn{3}{c|}{$-$ sector}\\\hline
$ij$ & $[\cX_{\cO;ij}^{(1)}]_{\rm RI;lat}$ & $A_{ij}$ & $B_{ij}$
& $[\cX_{\cO;ij}^{(1)}]_{\rm RI;lat}$ & $A_{ij}$ & $B_{ij}$\\\hline\hline
$11$ & $-0.23758096$ & $-26.32724$ & $1.61579$ & $-0.26250138$ & $24.65447$ & $-3.23158$\\\hline
$22$ & $-0.21914040$ & $52.18173$ & $-3.94946$ & $-0.21914040$ & $52.18173$ & $-3.94946$\\\hline
$23$ & $0.16048850$ & $369.09035$ & $-23.69678$ & $-0.16048850$ & $-369.09035$ & $23.69678$\\\hline
$32$ & $0.00755569$ & $43.97589$ & $-1.59086$ & $-0.00755569$ & $-43.97589$ & $1.59086$\\\hline
$33$ & $-0.41453821$ & $-466.68274$ & $22.05054$ & $-0.41453821$ & $-466.68274$ & $22.05054$\\\hline
$44$ & $-0.36063098$ & $-275.55871$ & $15.74732$ & $-0.46844640$ & $-659.74755$ & $28.35375$\\\hline
$45$ & $-0.00060137$ & $-10.73807$ & $0.26682$ & $-0.00454886$ & $4.25973$ & $0.25678$\\\hline
$54$ & $-0.54992820$ & $-830.36752$ & $82.14055$ & $0.30271700$ & $336.17868$ & $-57.00801$\\\hline
$55$ & $-0.14833200$ & $159.56616$ & $-11.00703$ & $-0.20088440$ & $178.40135$ & $-10.03647$\\\hline
\end{tabular}
\endgroup
\caption{Finite lattice-to-RI matching and coefficients of
$(4\pi)^4\gamma^{(1)}_{ij,{\rm RI}}=A_{ij}+B_{ij}N_f$ in each exchange
sector. The finite matching columns include their loop factor and are evaluated for the Wilson gauge action at $c_{\rm sw}^{(0)}=1$.}
\label{tab:worked_inputs}
\end{table}
\FloatBarrier

\section{Correlator extrapolations}
\label{app:correlator_plots}

The plotted quantities and conventions for the open diamonds, dashed
extensions and shaded interval are defined in Sec.~\ref{sec:correlator_results}.

\begin{figure}[!htbp]
\centering
\includegraphics[width=\textwidth,height=0.42\textheight,keepaspectratio]{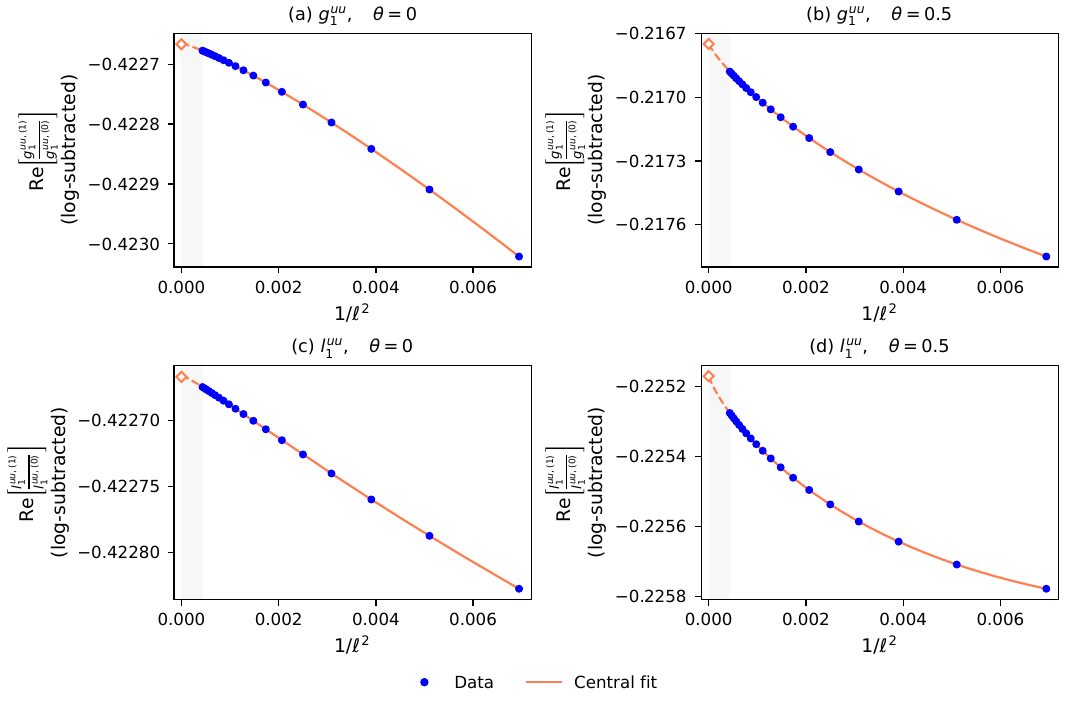}
\caption{One-loop extrapolations of $g_1^{uu}$ and $l_1^{uu}$, in row order.}
\label{fig:xsf-loop-boundary-uu}
\end{figure}

\begin{figure}[!htbp]
\centering
\includegraphics[width=\textwidth,height=0.42\textheight,keepaspectratio]{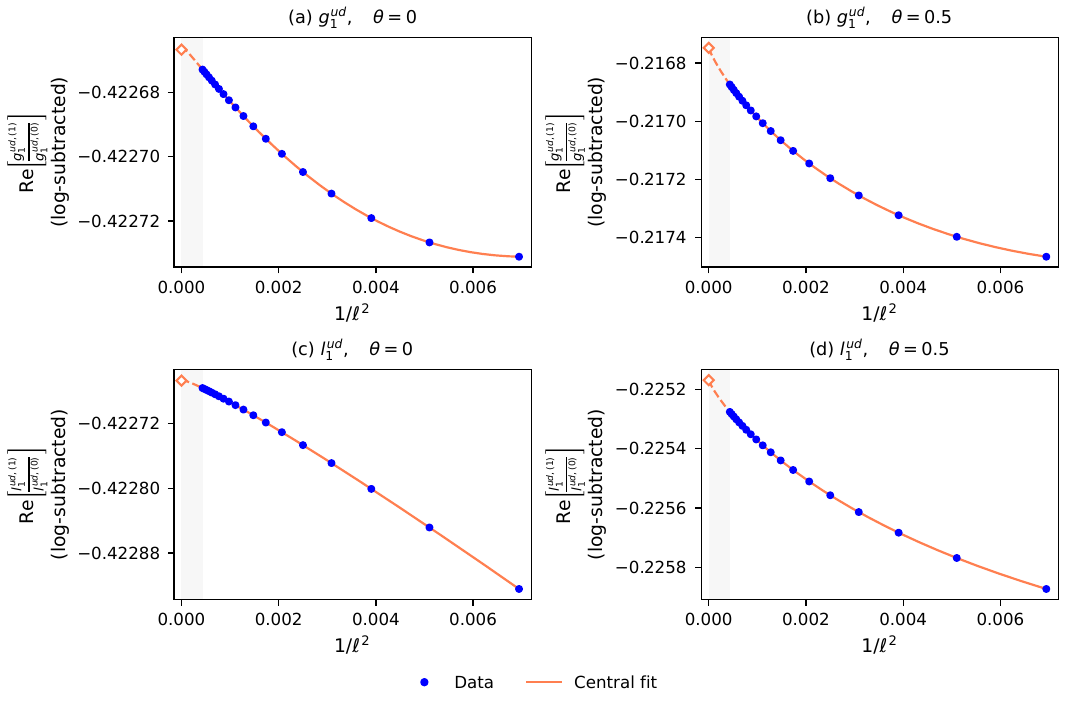}
\caption{One-loop extrapolations of $g_1^{ud}$ and $l_1^{ud}$, in row order.}
\label{fig:xsf-loop-boundary-ud}
\end{figure}

\clearpage

\begin{figure}[!htbp]
\centering
\includegraphics[width=\textwidth,height=0.42\textheight,keepaspectratio]{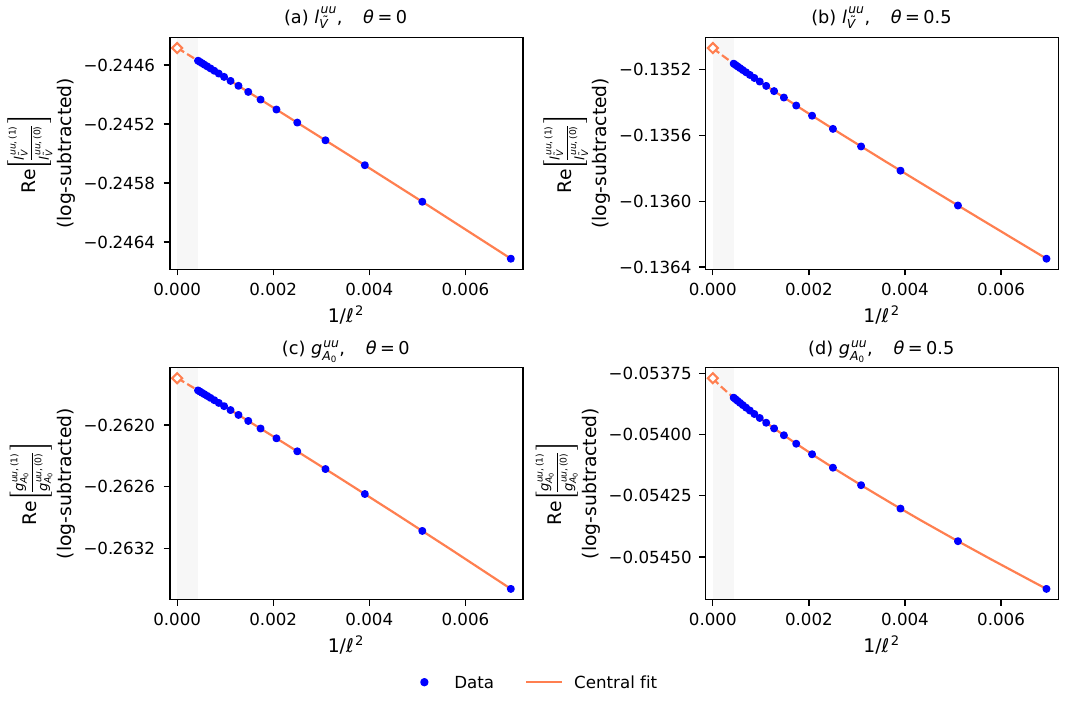}
\caption{One-loop extrapolations of $l_{\widetilde V}^{uu}$ and $g_{A_0}^{uu}$, in row order.}
\label{fig:xsf-loop-currents-uu}
\end{figure}

\begin{figure}[!htbp]
\centering
\includegraphics[width=\textwidth,height=0.42\textheight,keepaspectratio]{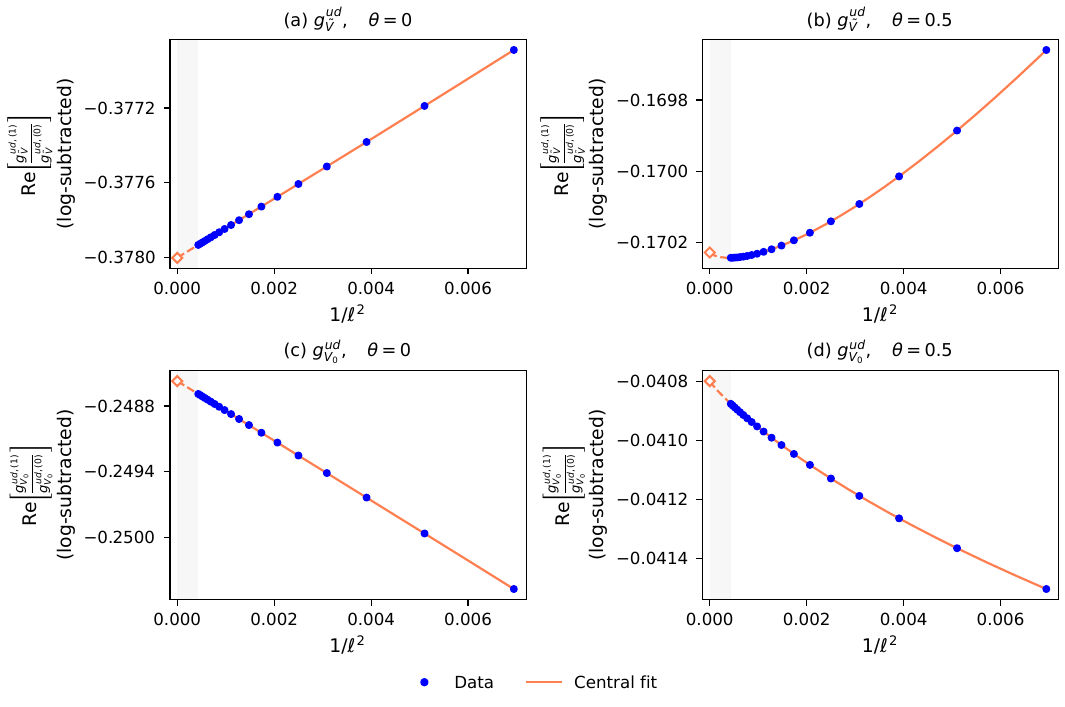}
\caption{One-loop extrapolations of $g_{\widetilde V}^{ud}$ and $g_{V_0}^{ud}$, in row order.}
\label{fig:xsf-loop-currents-ud}
\end{figure}

\clearpage

\begin{figure}[!htbp]
\centering
\includegraphics[width=\textwidth,height=0.72\textheight,keepaspectratio]{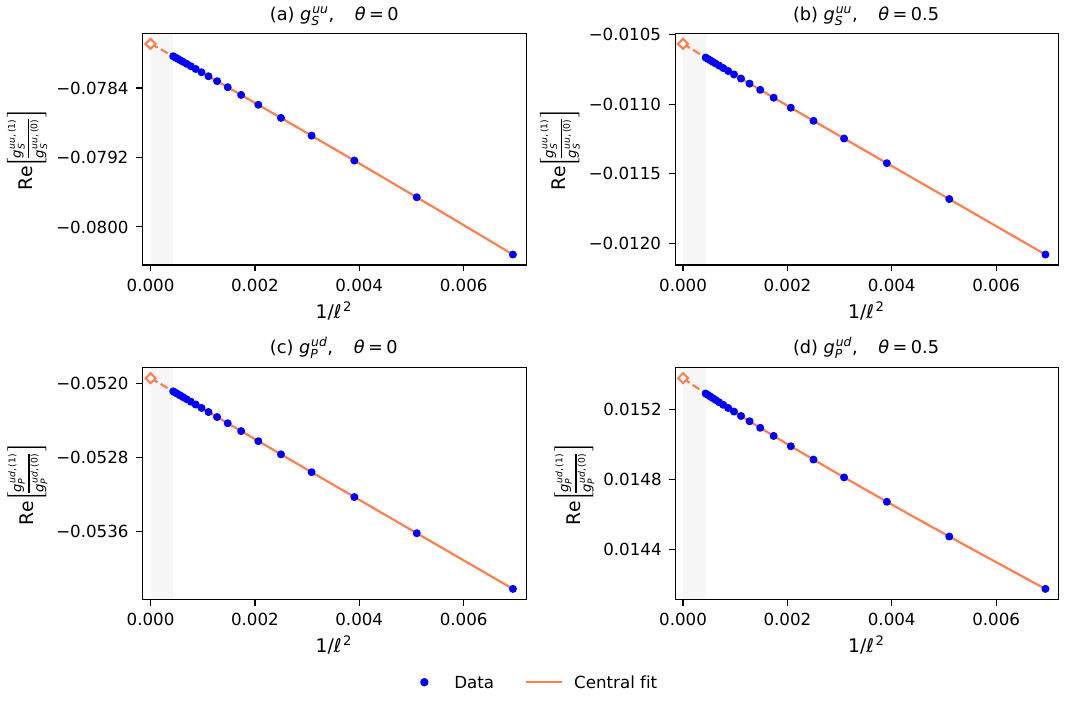}
\caption{One-loop extrapolations of $g_S^{uu}$ and $g_P^{ud}$, in row order.}
\label{fig:xsf-loop-densities}
\end{figure}

\clearpage

\begin{figure}[!htbp]
\centering
\includegraphics[width=\textwidth,height=0.42\textheight,keepaspectratio]{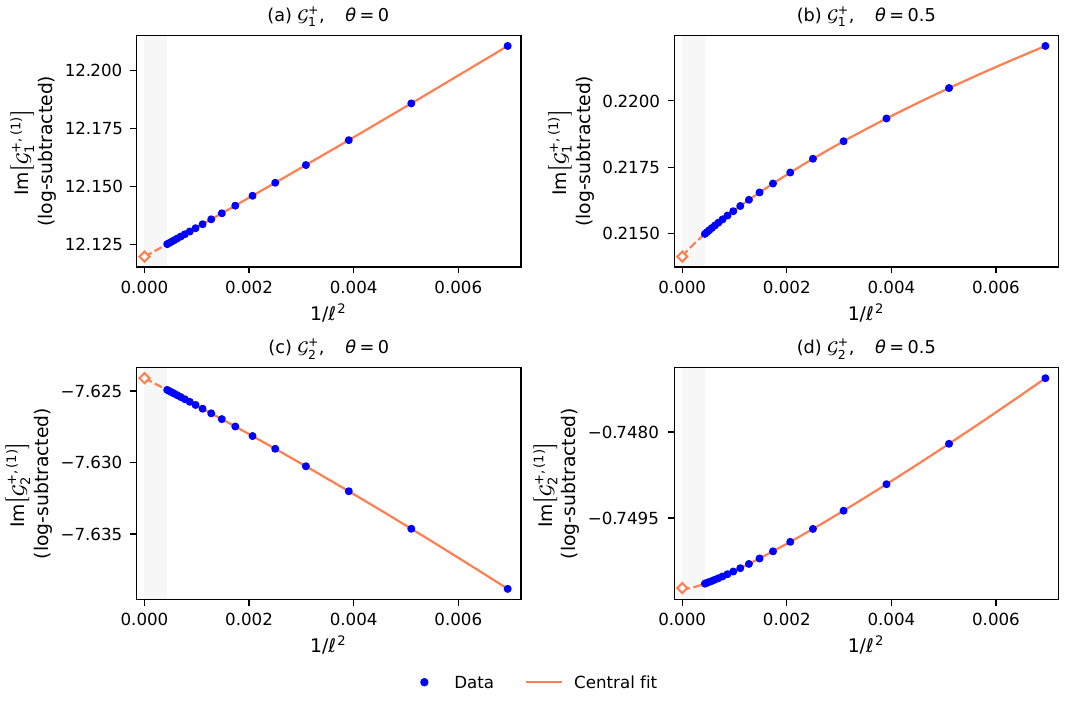}
\caption{One-loop extrapolations of $\mathcal{G}_{1}^{+}$ and $\mathcal{G}_{2}^{+}$, in row order.}
\label{fig:xsf-loop-G-plus-Q12}
\end{figure}

\begin{figure}[!htbp]
\centering
\includegraphics[width=\textwidth,height=0.42\textheight,keepaspectratio]{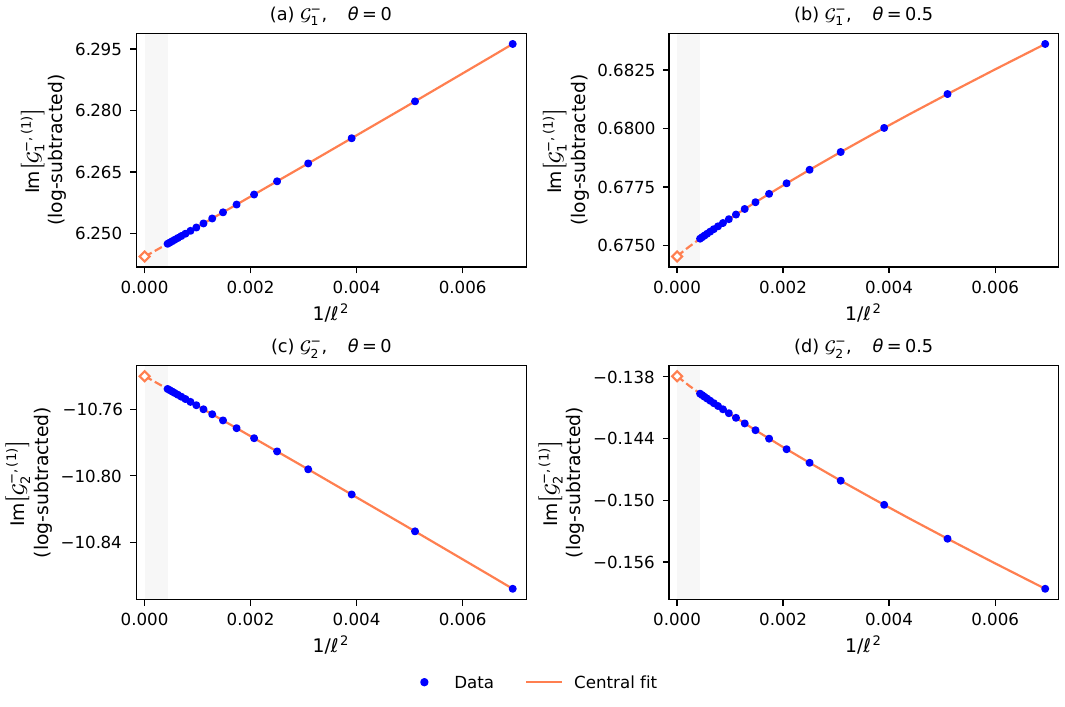}
\caption{One-loop extrapolations of $\mathcal{G}_{1}^{-}$ and $\mathcal{G}_{2}^{-}$, in row order.}
\label{fig:xsf-loop-G-minus-Q12}
\end{figure}

\clearpage

\begin{figure}[!htbp]
\centering
\includegraphics[width=\textwidth,height=0.42\textheight,keepaspectratio]{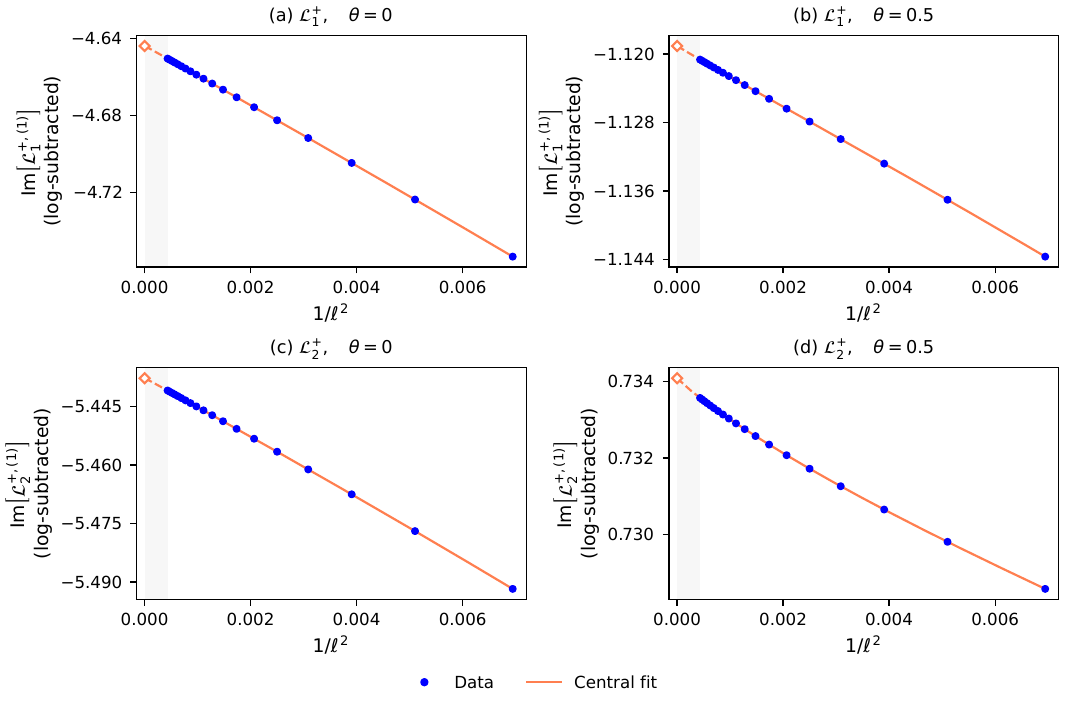}
\caption{One-loop extrapolations of $\mathcal{L}_{1}^{+}$ and $\mathcal{L}_{2}^{+}$, in row order.}
\label{fig:xsf-loop-L-plus-Q12}
\end{figure}

\begin{figure}[!htbp]
\centering
\includegraphics[width=\textwidth,height=0.42\textheight,keepaspectratio]{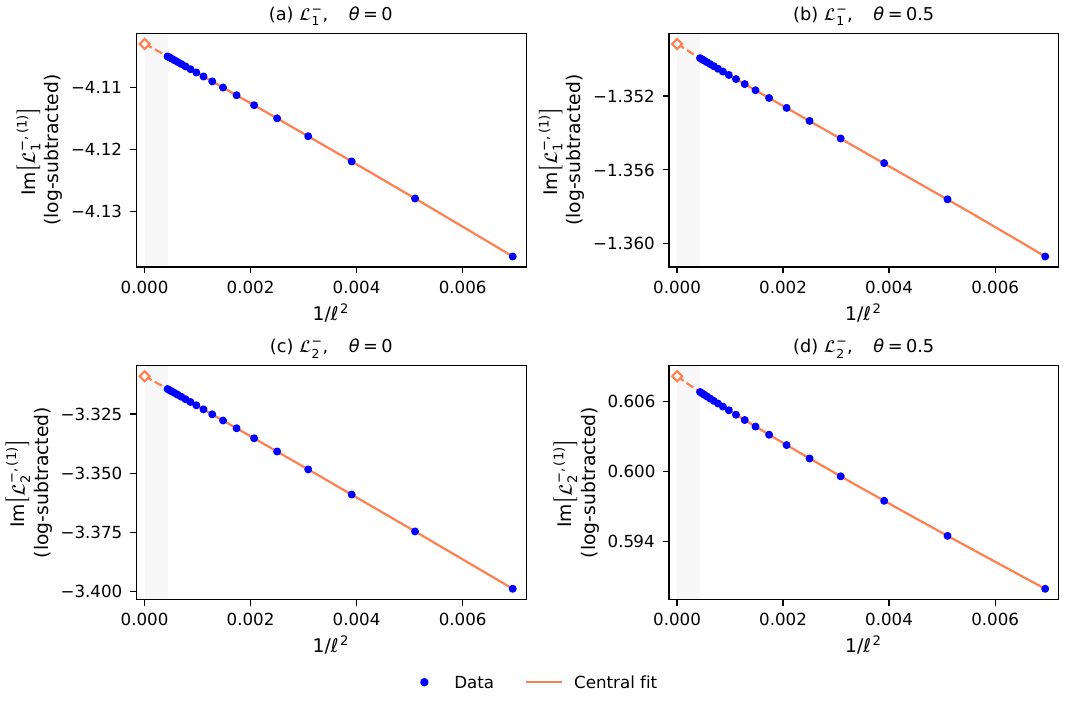}
\caption{One-loop extrapolations of $\mathcal{L}_{1}^{-}$ and $\mathcal{L}_{2}^{-}$, in row order.}
\label{fig:xsf-loop-L-minus-Q12}
\end{figure}

\clearpage

\begin{figure}[!htbp]
\centering
\includegraphics[width=\textwidth,height=0.72\textheight,keepaspectratio]{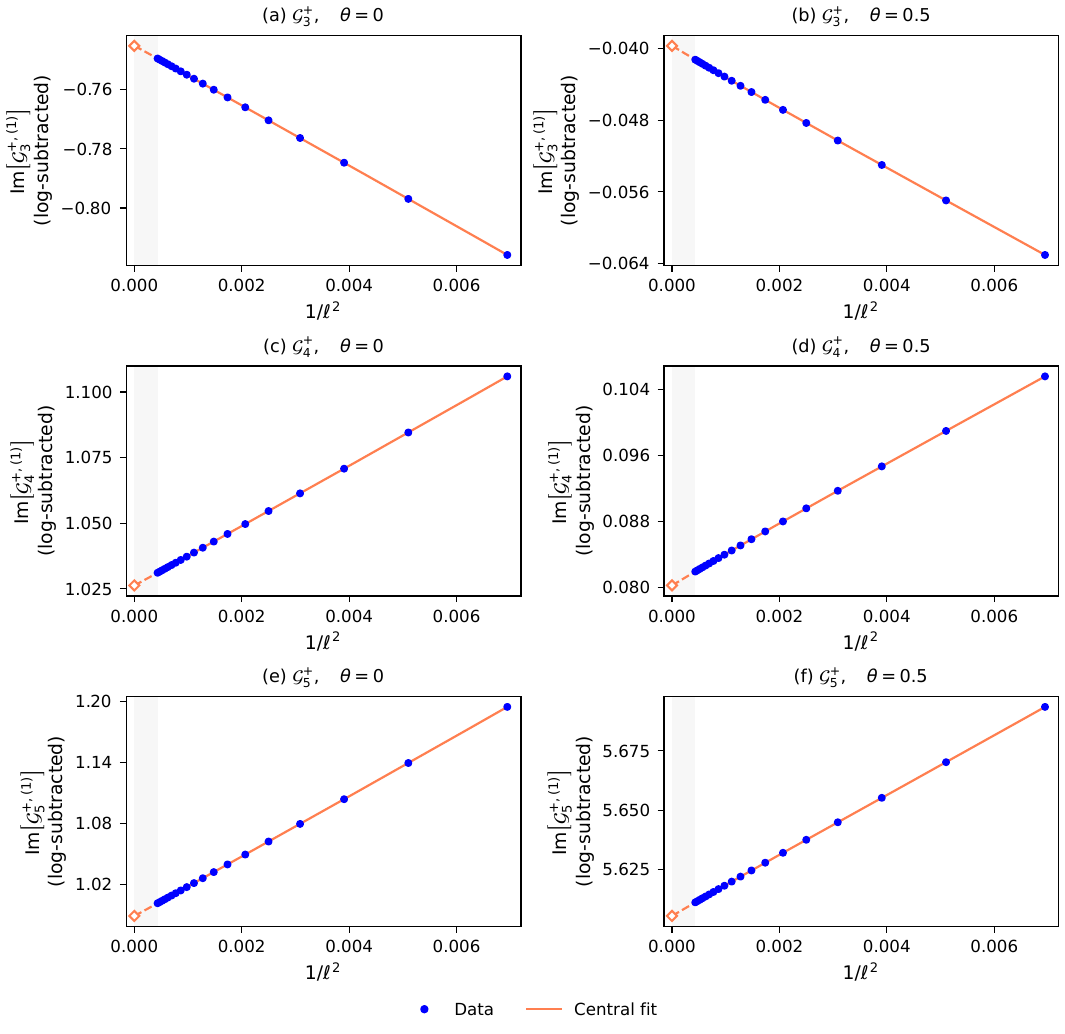}
\caption{One-loop extrapolations of $\mathcal{G}_{3}^{+}$, $\mathcal{G}_{4}^{+}$ and $\mathcal{G}_{5}^{+}$, in row order.}
\label{fig:xsf-loop-G-plus-Q345}
\end{figure}

\clearpage

\begin{figure}[!htbp]
\centering
\includegraphics[width=\textwidth,height=0.72\textheight,keepaspectratio]{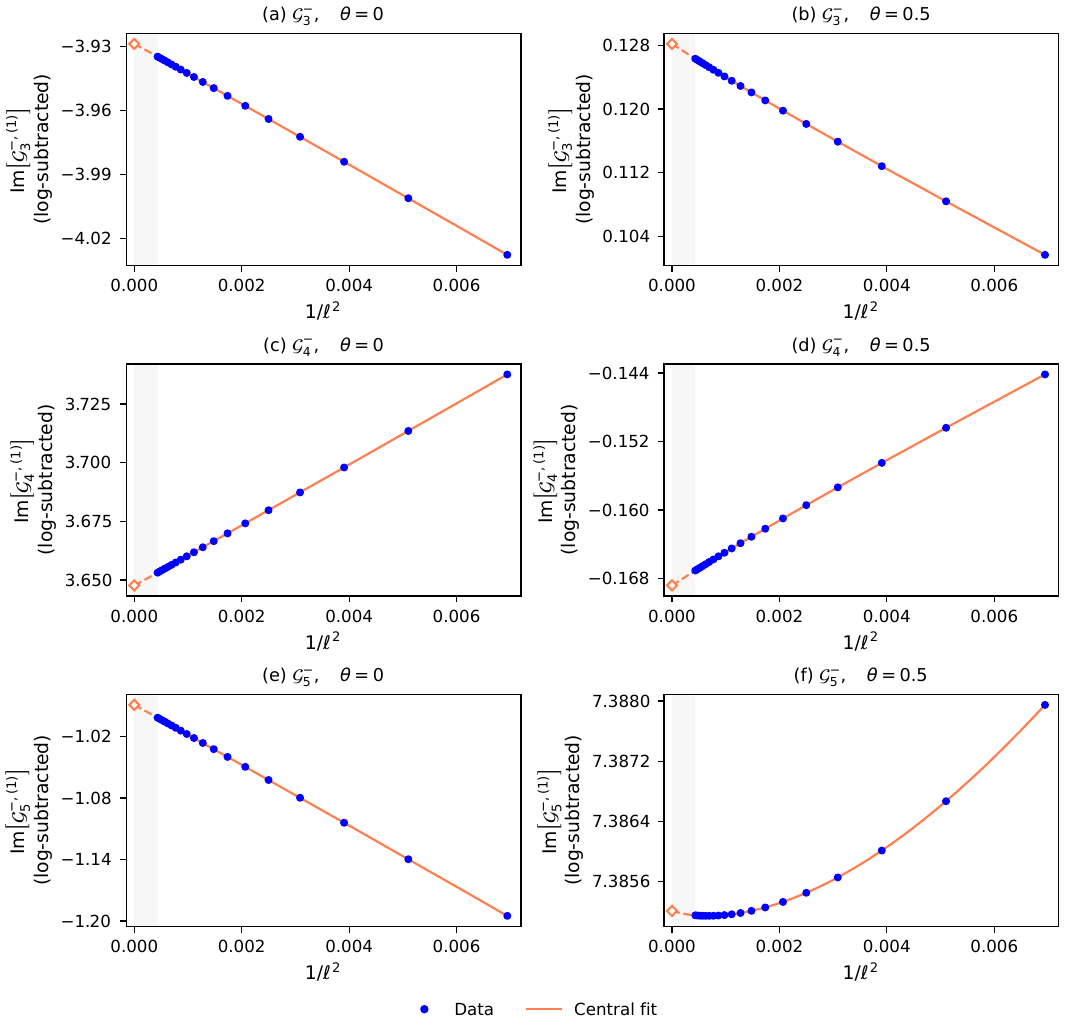}
\caption{One-loop extrapolations of $\mathcal{G}_{3}^{-}$, $\mathcal{G}_{4}^{-}$ and $\mathcal{G}_{5}^{-}$, in row order.}
\label{fig:xsf-loop-G-minus-Q345}
\end{figure}

\clearpage

\begin{figure}[!htbp]
\centering
\includegraphics[width=\textwidth,height=0.72\textheight,keepaspectratio]{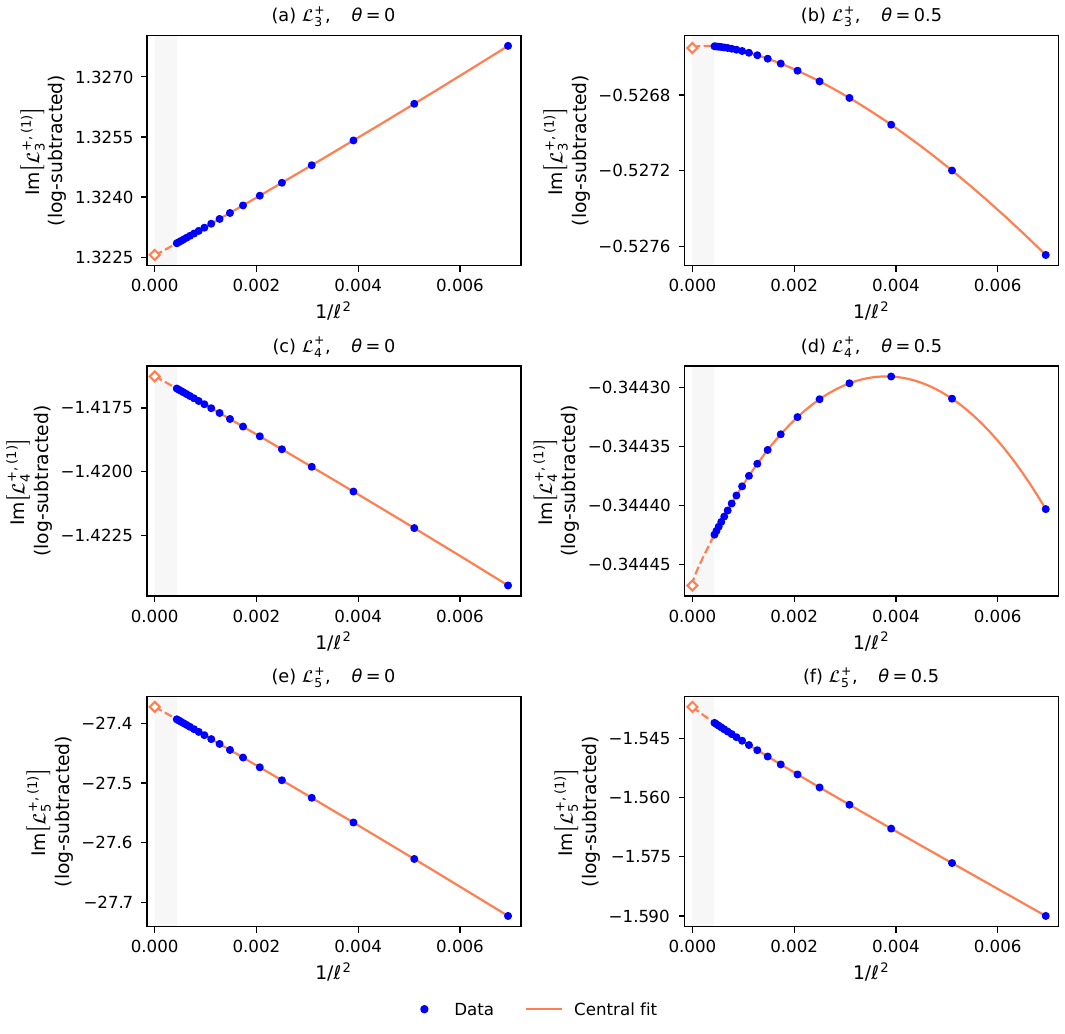}
\caption{One-loop extrapolations of $\mathcal{L}_{3}^{+}$, $\mathcal{L}_{4}^{+}$ and $\mathcal{L}_{5}^{+}$, in row order.}
\label{fig:xsf-loop-L-plus-Q345}
\end{figure}

\clearpage

\begin{figure}[!htbp]
\centering
\includegraphics[width=\textwidth,height=0.72\textheight,keepaspectratio]{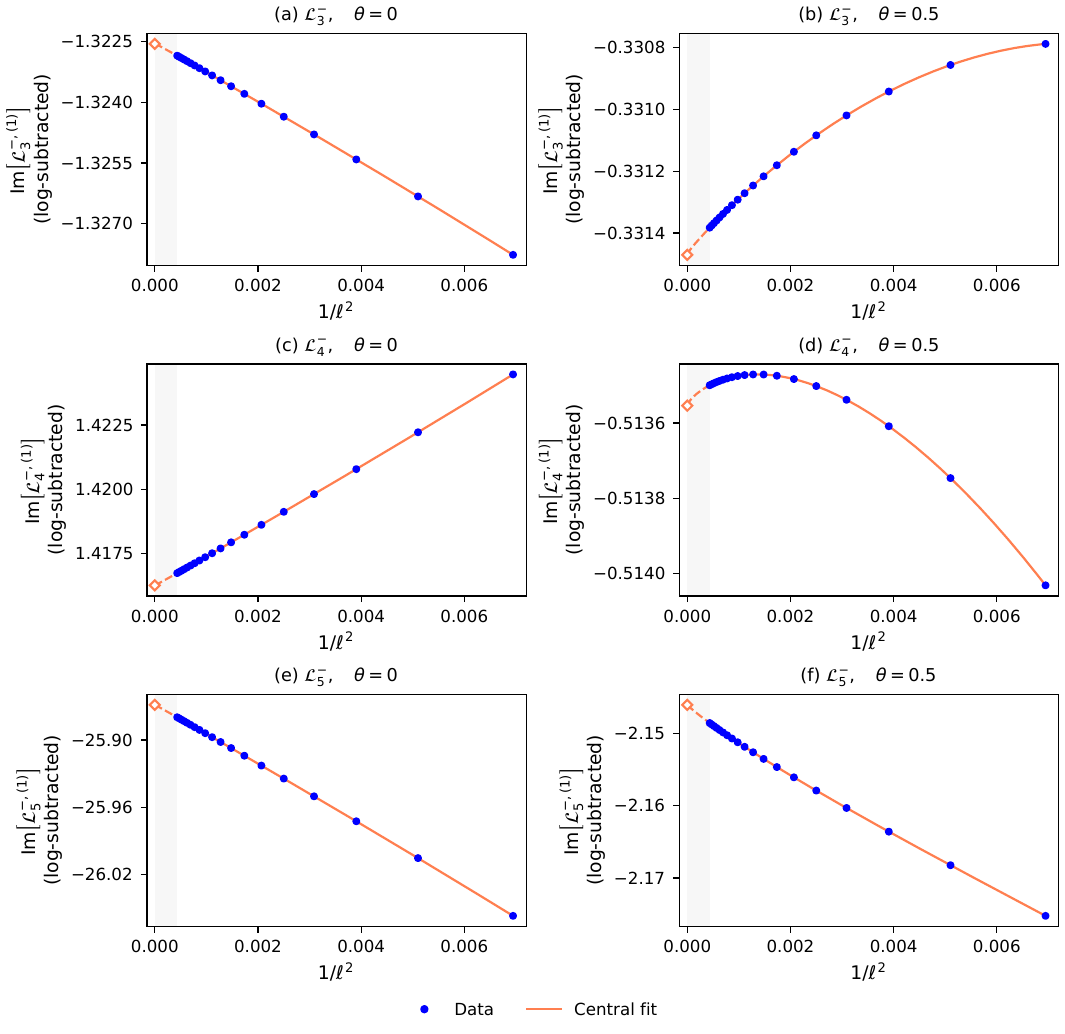}
\caption{One-loop extrapolations of $\mathcal{L}_{3}^{-}$, $\mathcal{L}_{4}^{-}$ and $\mathcal{L}_{5}^{-}$, in row order.}
\label{fig:xsf-loop-L-minus-Q345}
\end{figure}

\clearpage

\begin{figure}[!htbp]
\centering
\includegraphics[width=\textwidth,height=0.42\textheight,keepaspectratio]{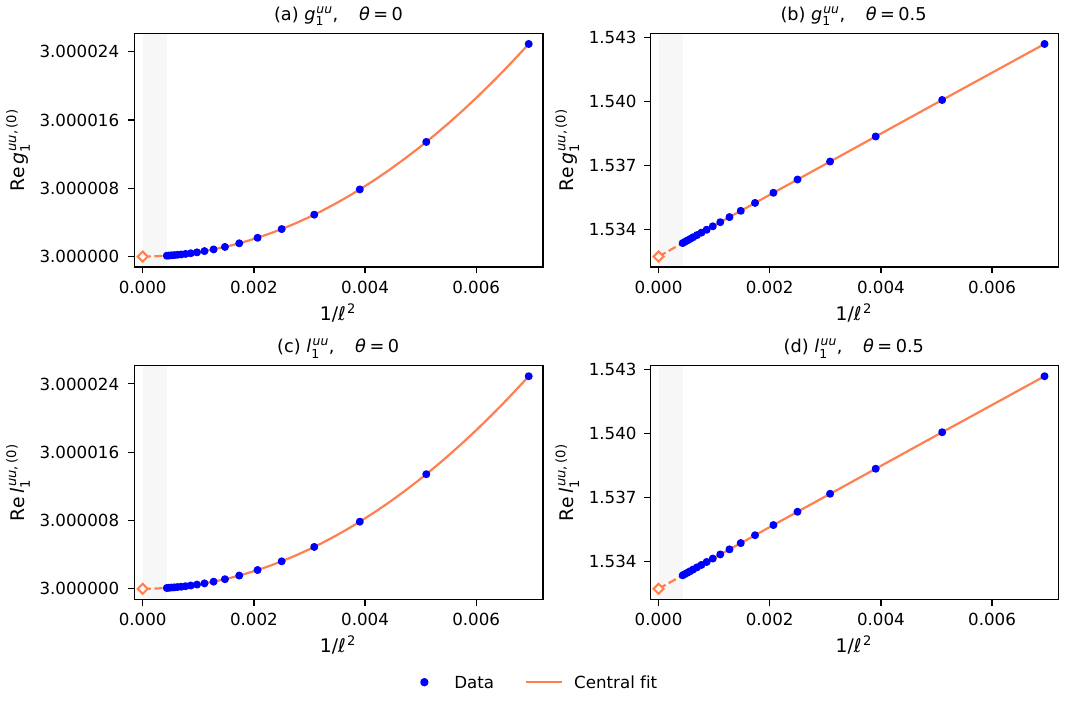}
\caption{Tree-level extrapolations of $g_1^{uu}$ and $l_1^{uu}$, in row order.}
\label{fig:xsf-tree-boundary-uu}
\end{figure}

\begin{figure}[!htbp]
\centering
\includegraphics[width=\textwidth,height=0.42\textheight,keepaspectratio]{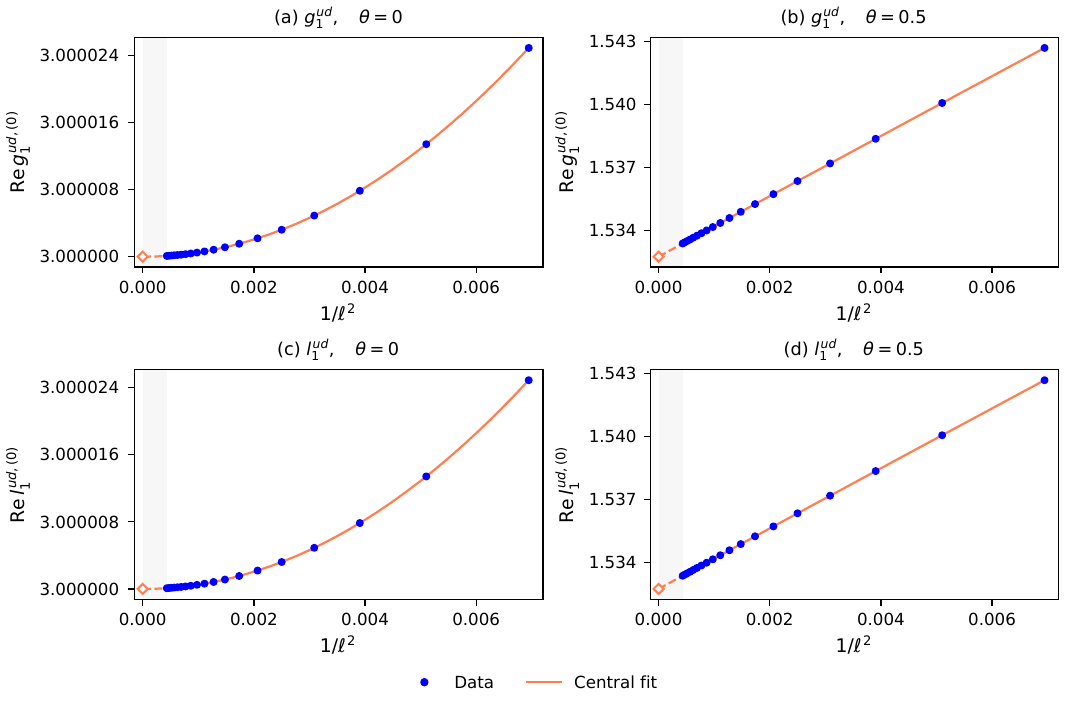}
\caption{Tree-level extrapolations of $g_1^{ud}$ and $l_1^{ud}$, in row order.}
\label{fig:xsf-tree-boundary-ud}
\end{figure}

\clearpage

\begin{figure}[!htbp]
\centering
\includegraphics[width=\textwidth,height=0.42\textheight,keepaspectratio]{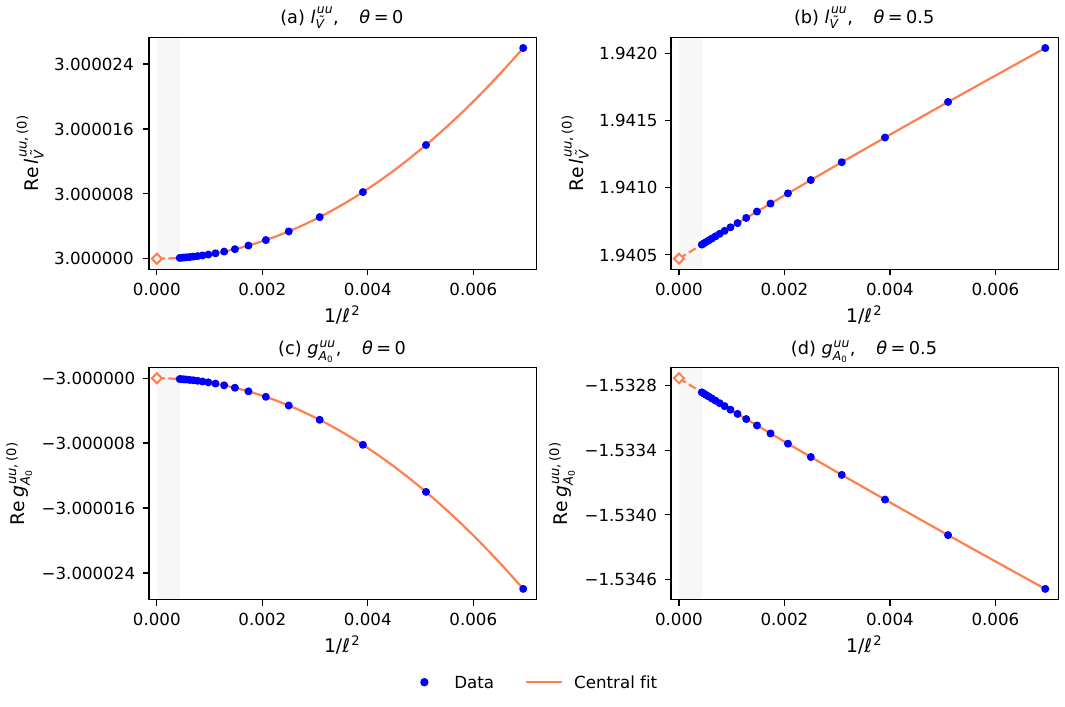}
\caption{Tree-level extrapolations of $l_{\widetilde V}^{uu}$ and $g_{A_0}^{uu}$, in row order.}
\label{fig:xsf-tree-currents-uu}
\end{figure}

\begin{figure}[!htbp]
\centering
\includegraphics[width=\textwidth,height=0.42\textheight,keepaspectratio]{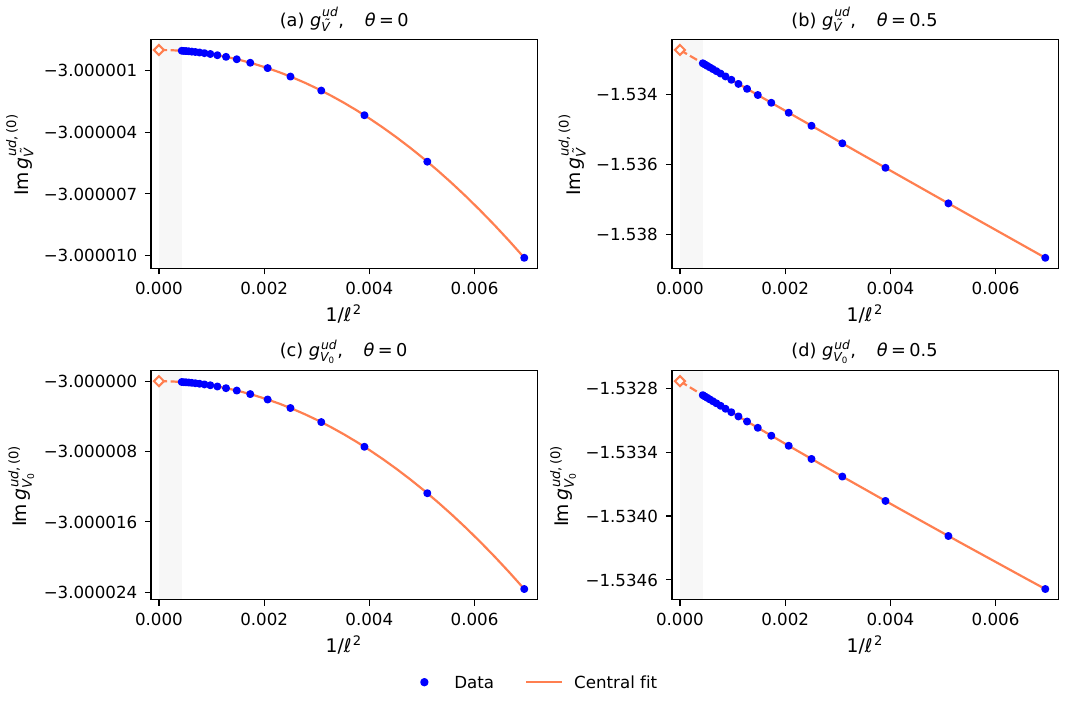}
\caption{Tree-level extrapolations of $g_{\widetilde V}^{ud}$ and $g_{V_0}^{ud}$, in row order.}
\label{fig:xsf-tree-currents-ud}
\end{figure}

\clearpage

\begin{figure}[!htbp]
\centering
\includegraphics[width=\textwidth,height=0.72\textheight,keepaspectratio]{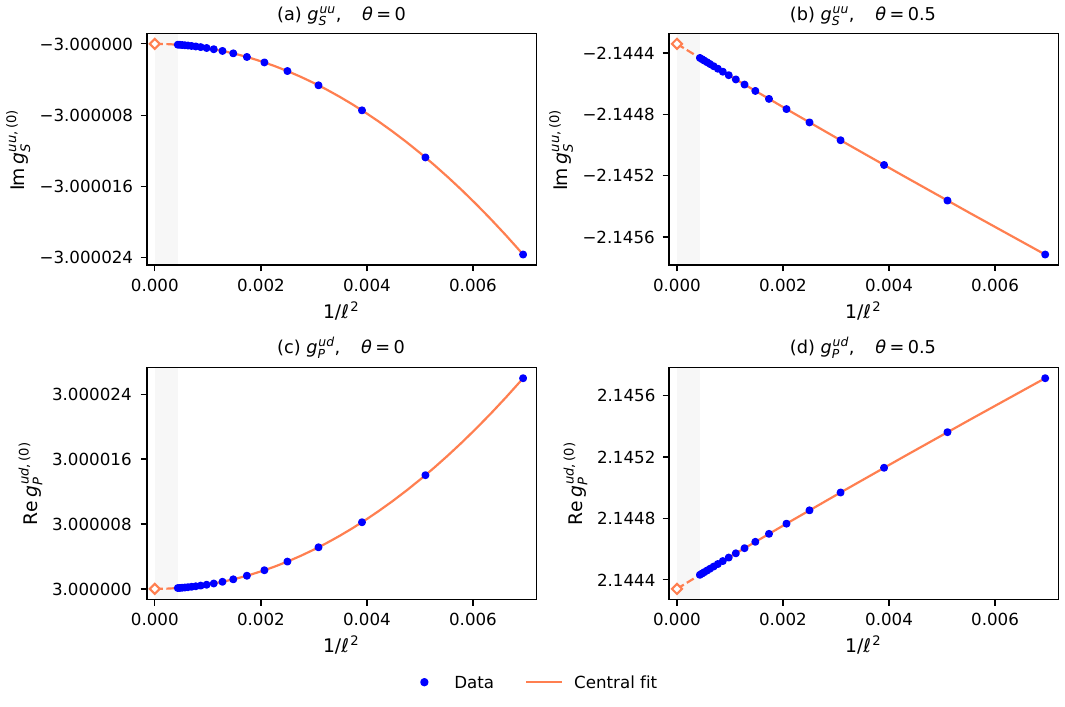}
\caption{Tree-level extrapolations of $g_S^{uu}$ and $g_P^{ud}$, in row order.}
\label{fig:xsf-tree-densities}
\end{figure}

\clearpage

\begin{figure}[!htbp]
\centering
\includegraphics[width=\textwidth,height=0.42\textheight,keepaspectratio]{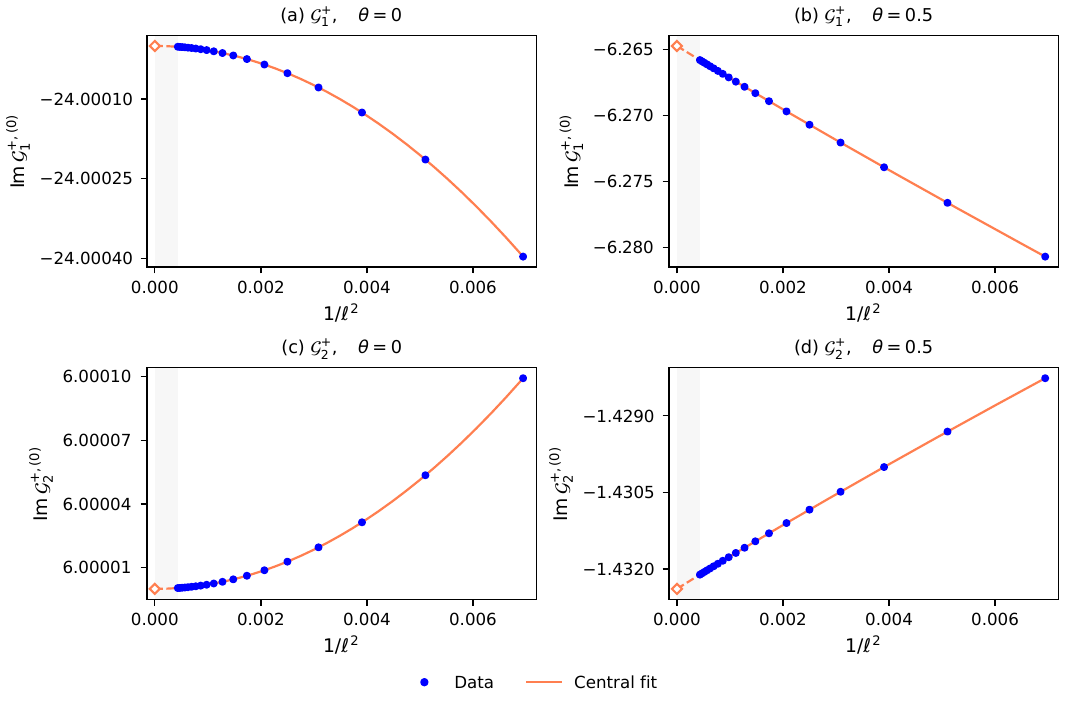}
\caption{Tree-level extrapolations of $\mathcal{G}_{1}^{+}$ and $\mathcal{G}_{2}^{+}$, in row order.}
\label{fig:xsf-tree-G-plus-Q12}
\end{figure}

\begin{figure}[!htbp]
\centering
\includegraphics[width=\textwidth,height=0.42\textheight,keepaspectratio]{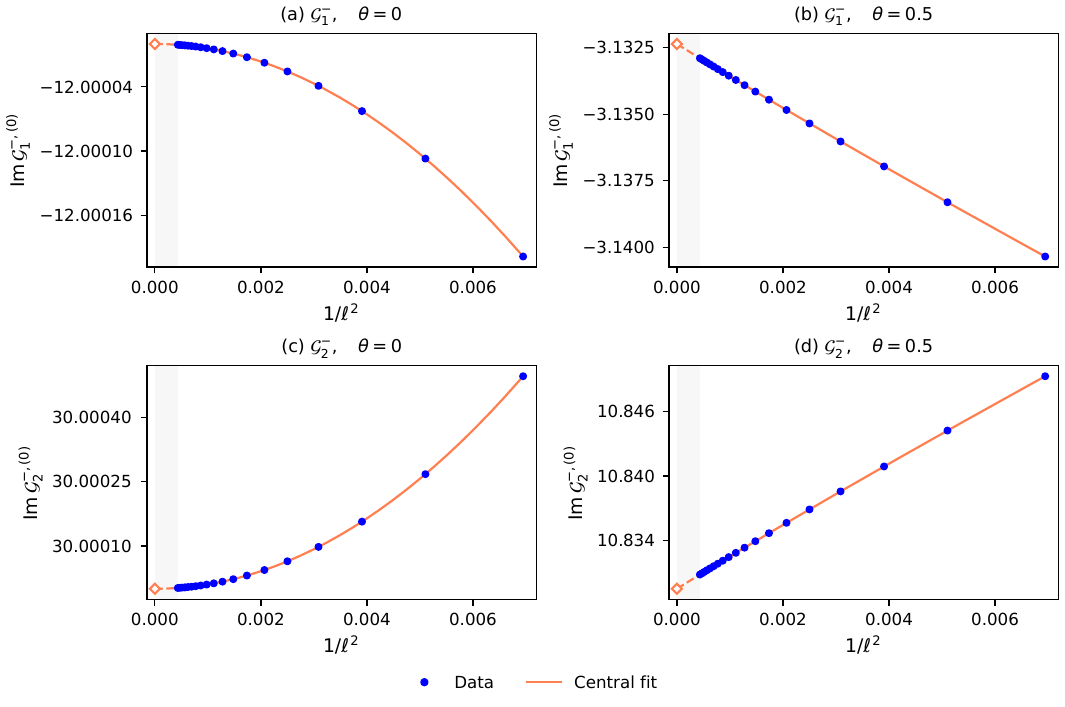}
\caption{Tree-level extrapolations of $\mathcal{G}_{1}^{-}$ and $\mathcal{G}_{2}^{-}$, in row order.}
\label{fig:xsf-tree-G-minus-Q12}
\end{figure}

\clearpage

\begin{figure}[!htbp]
\centering
\includegraphics[width=\textwidth,height=0.42\textheight,keepaspectratio]{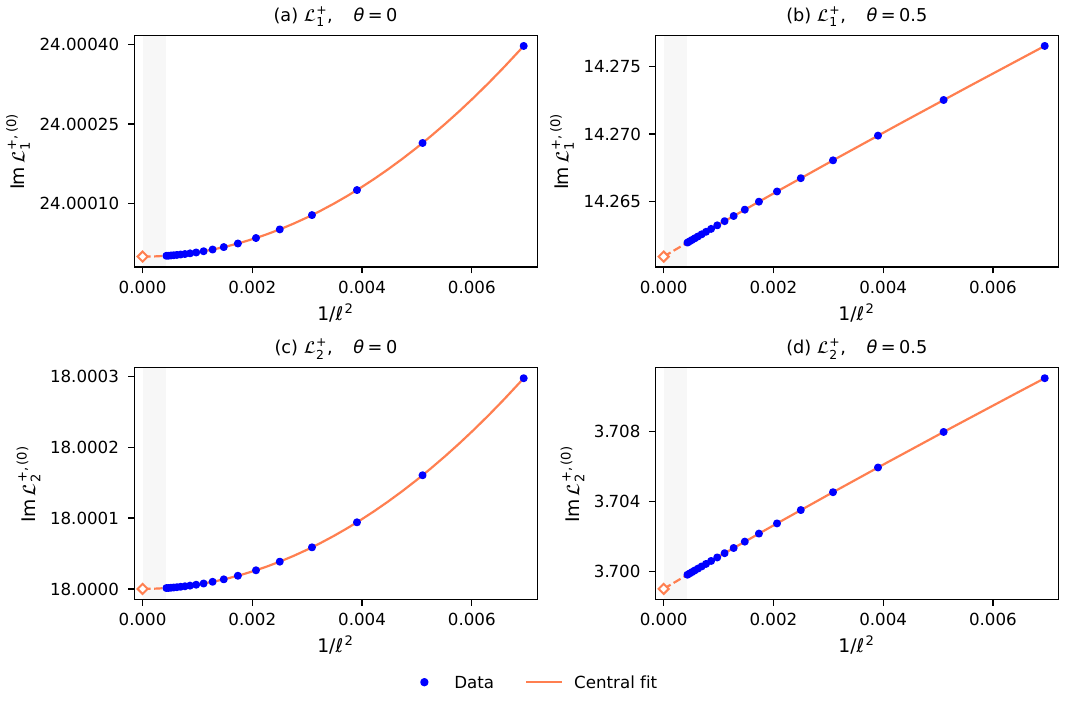}
\caption{Tree-level extrapolations of $\mathcal{L}_{1}^{+}$ and $\mathcal{L}_{2}^{+}$, in row order.}
\label{fig:xsf-tree-L-plus-Q12}
\end{figure}

\begin{figure}[!htbp]
\centering
\includegraphics[width=\textwidth,height=0.42\textheight,keepaspectratio]{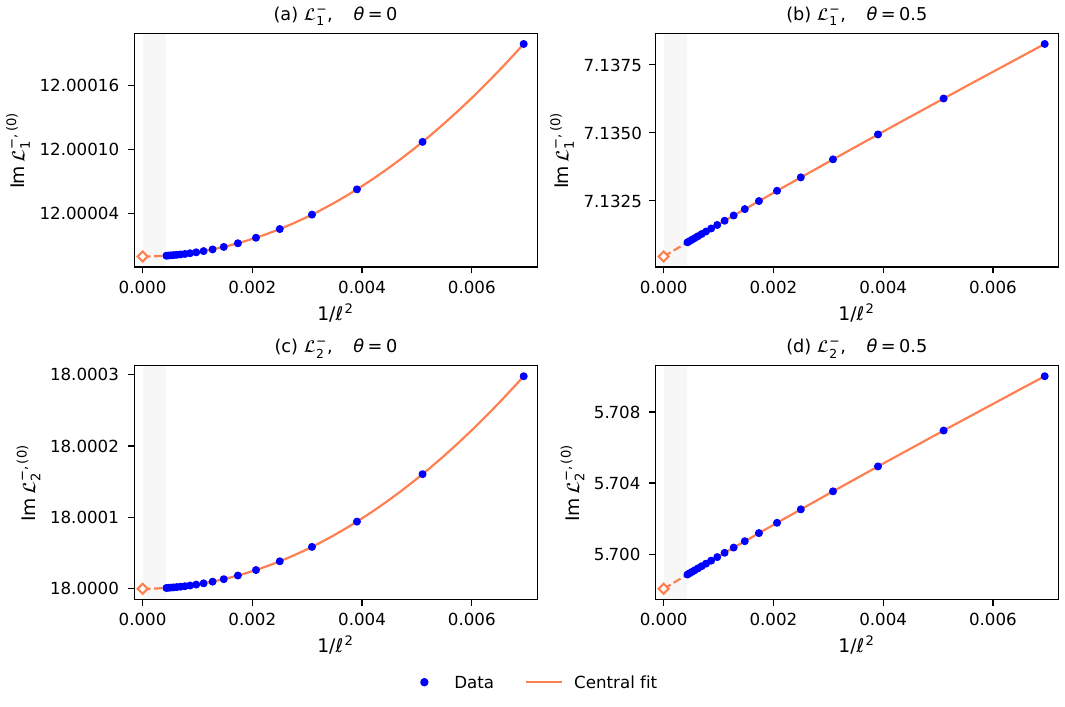}
\caption{Tree-level extrapolations of $\mathcal{L}_{1}^{-}$ and $\mathcal{L}_{2}^{-}$, in row order.}
\label{fig:xsf-tree-L-minus-Q12}
\end{figure}

\clearpage

\begin{figure}[!htbp]
\centering
\includegraphics[width=\textwidth,height=0.72\textheight,keepaspectratio]{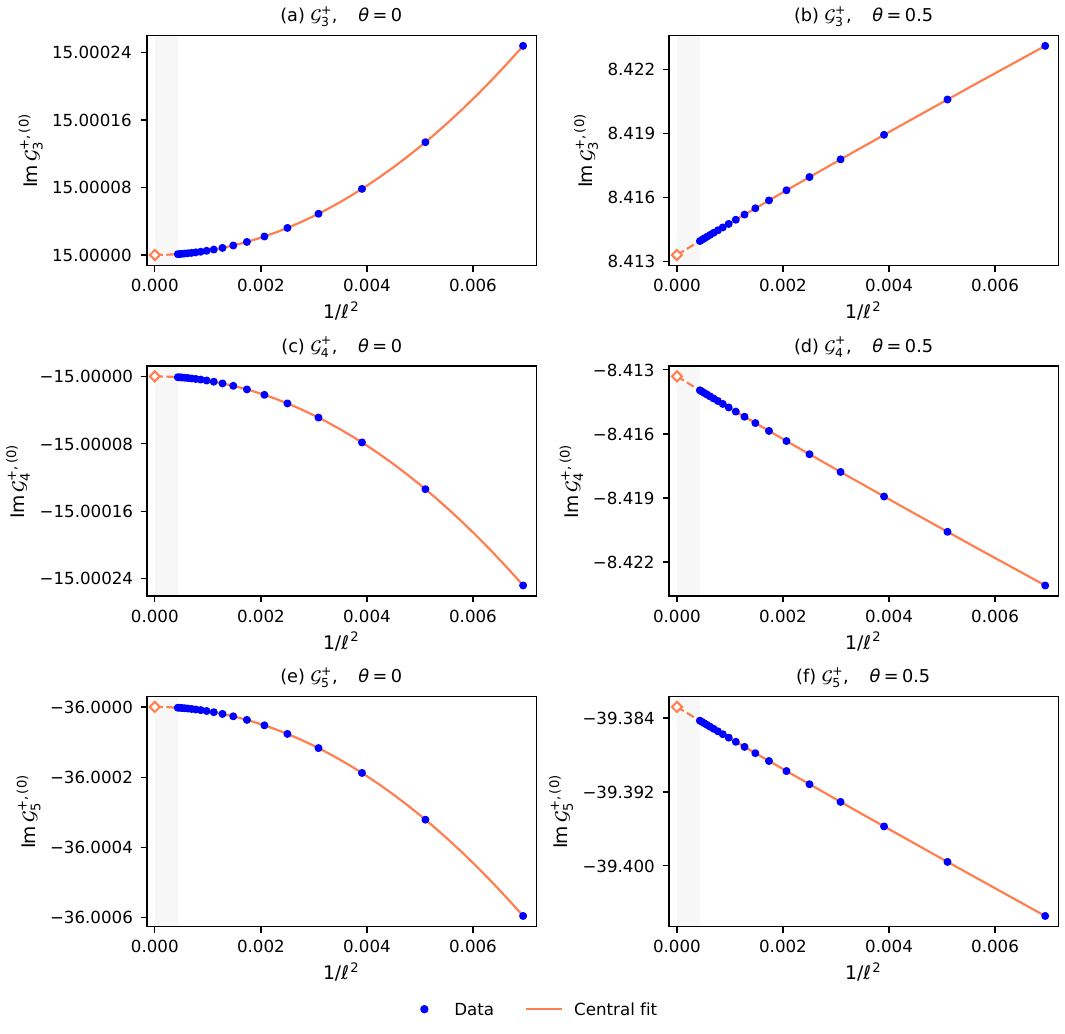}
\caption{Tree-level extrapolations of $\mathcal{G}_{3}^{+}$, $\mathcal{G}_{4}^{+}$ and $\mathcal{G}_{5}^{+}$, in row order.}
\label{fig:xsf-tree-G-plus-Q345}
\end{figure}

\clearpage

\begin{figure}[!htbp]
\centering
\includegraphics[width=\textwidth,height=0.72\textheight,keepaspectratio]{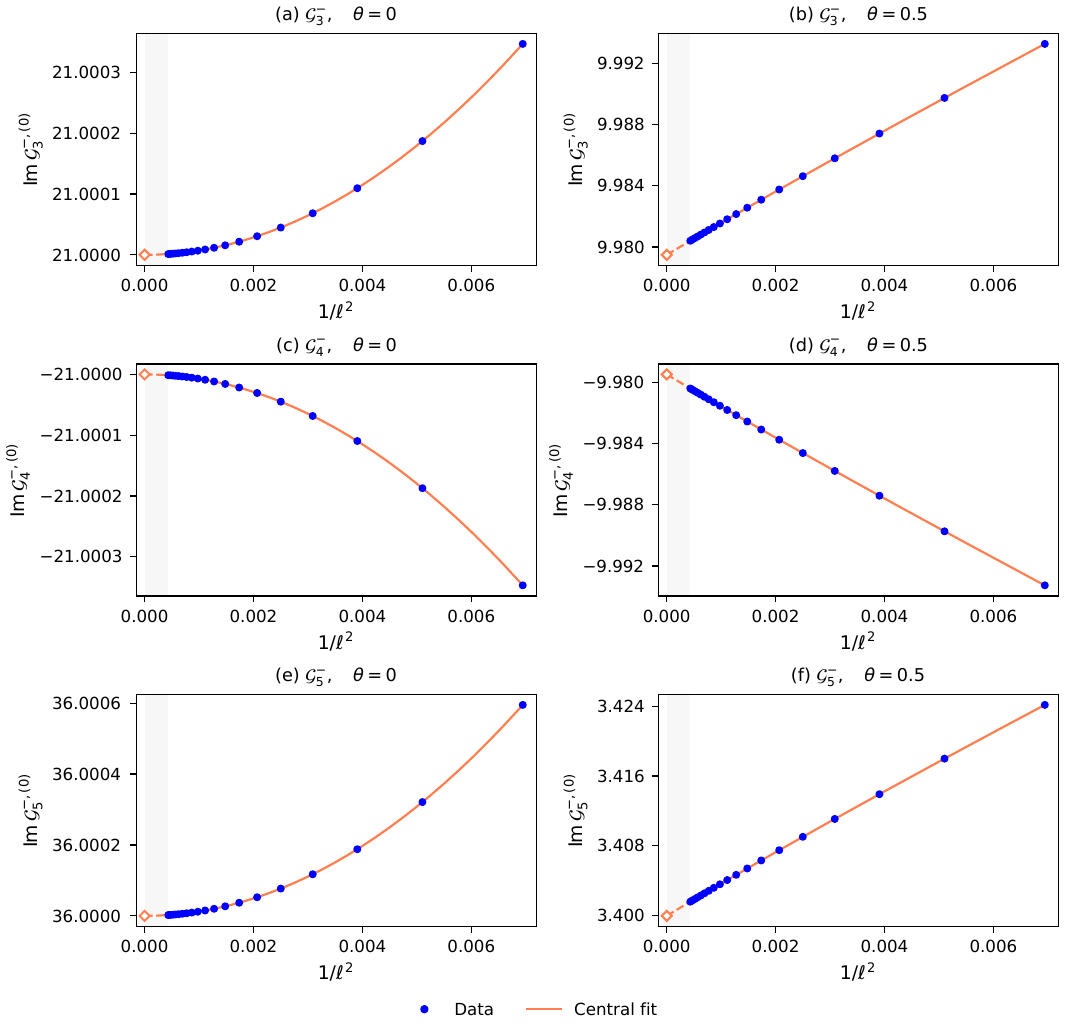}
\caption{Tree-level extrapolations of $\mathcal{G}_{3}^{-}$, $\mathcal{G}_{4}^{-}$ and $\mathcal{G}_{5}^{-}$, in row order.}
\label{fig:xsf-tree-G-minus-Q345}
\end{figure}

\clearpage

\begin{figure}[!htbp]
\centering
\includegraphics[width=\textwidth,height=0.72\textheight,keepaspectratio]{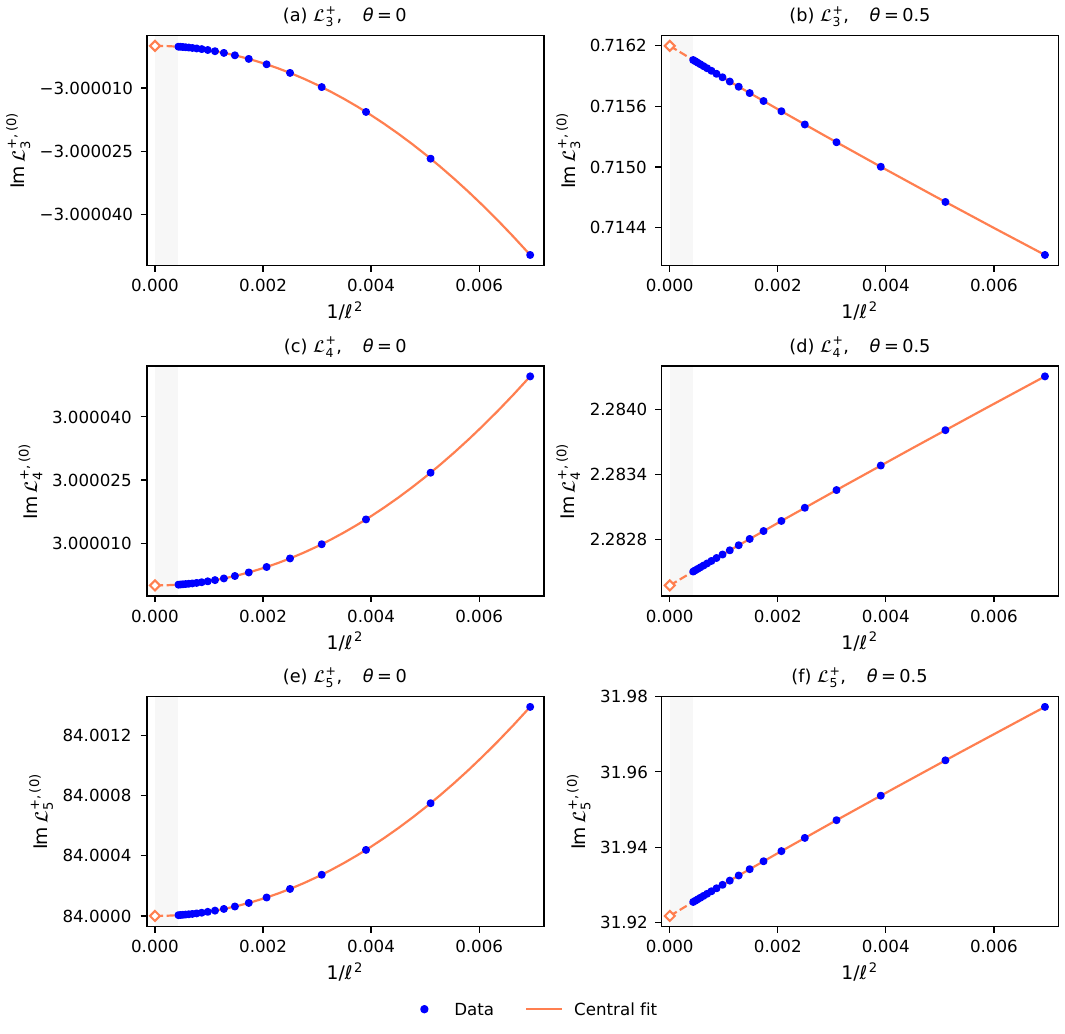}
\caption{Tree-level extrapolations of $\mathcal{L}_{3}^{+}$, $\mathcal{L}_{4}^{+}$ and $\mathcal{L}_{5}^{+}$, in row order.}
\label{fig:xsf-tree-L-plus-Q345}
\end{figure}

\clearpage

\begin{figure}[!htbp]
\centering
\includegraphics[width=\textwidth,height=0.72\textheight,keepaspectratio]{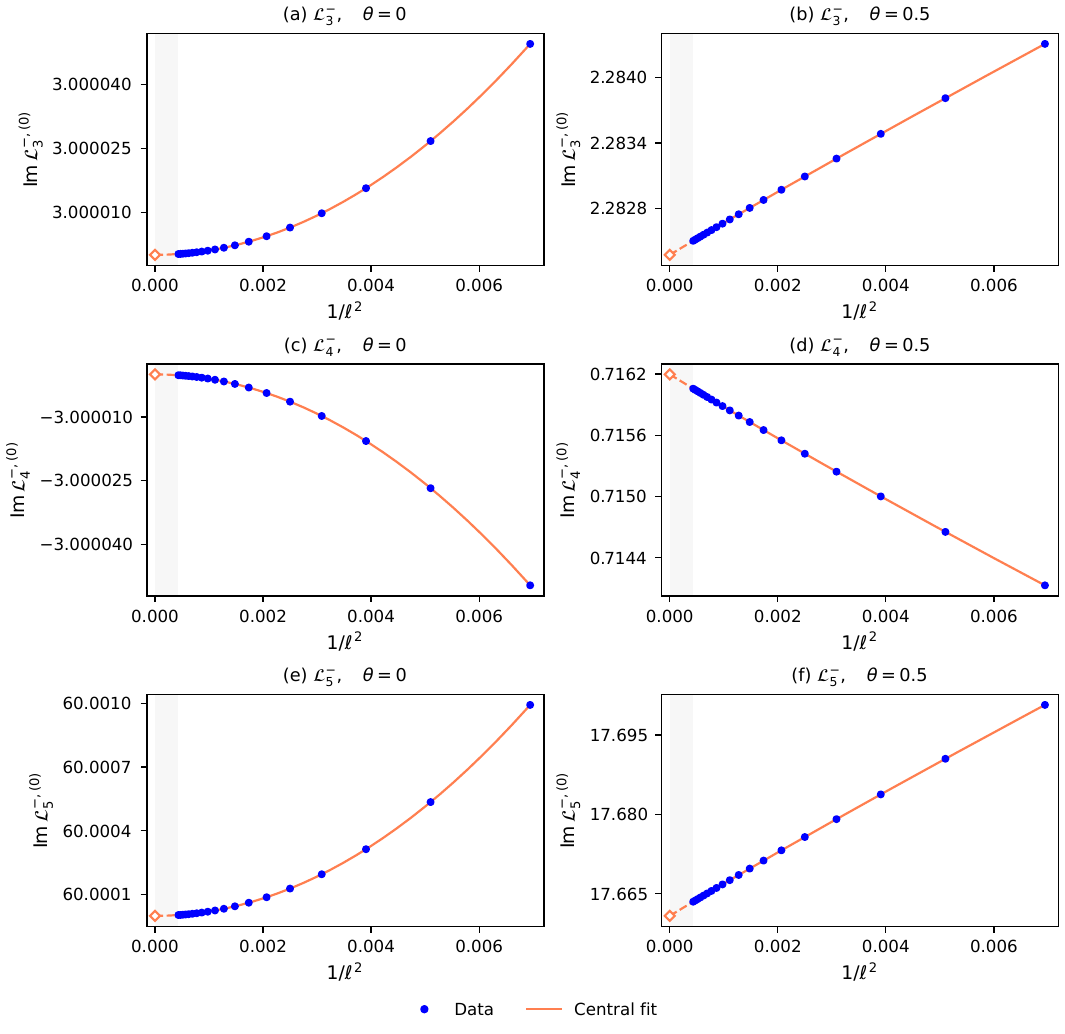}
\caption{Tree-level extrapolations of $\mathcal{L}_{3}^{-}$, $\mathcal{L}_{4}^{-}$ and $\mathcal{L}_{5}^{-}$, in row order.}
\label{fig:xsf-tree-L-minus-Q345}
\end{figure}

\clearpage

\clearpage
 \bibliographystyle{JHEP}
\bibliography{bibliography} 
\label{end:references}
\end{document}